%% file: main.tex
\pdfoutput=1
\documentclass[11pt, letterpaper]{article}
\input{macros.tex}

\usepackage[backend=biber, isbn=false, style=alphabetic, backref=true, doi=false, url=false, maxcitenames=10, mincitenames=5, maxalphanames=10, maxbibnames=10, minbibnames=5, minalphanames=5, defernumbers=true, sortlocale=en_US]{biblatex}
\title{Nested Effective Resistance Partitions and Eulerian Sparsification}
\author{Richard Peng\\ Carnegie Mellon University\\ \texttt{yangp@cs.cmu.edu}
  \and Sushant Sachdeva\\ University of Toronto\\ \texttt{sachdeva@cs.toronto.edu}
  \and Paul Zhang\\ University of Toronto\\ \texttt{pol.zhang@utoronto.ca}
  \and Yibin Zhao\\ University of Toronto\\ \texttt{ybzhao@cs.toronto.edu}}
\date{\today}

\begin{document}
\maketitle
\thispagestyle{empty}

\begin{abstract}
We resolve two main questions in Eulerian spectral sparsification,
matching the results for undirected graphs.
We show that $\varepsilon$-approximate Eulerian sparsifiers with the optimal size of $O(n\varepsilon^{-2})$ edges exist.
We also give a simple randomized edge sampling algorithm, in the spirit of
Spielman--Srivastava (2008), that constructs sparsifiers with $O(n\varepsilon^{-2}\log n)$ edges in nearly-linear time.

Central to both results is a new notion of graph partitioning, which we call nested effective resistance (ER) partitioning.
We show that nested ER partitionings of quality $O(n/m)$ exist for any weighted undirected graph and can be computed in nearly-linear time.
In developing this partitioning, we also obtain a nearly optimal trade-off
between the ER diameter and the fraction of edge weight removed in strong ER
partitioning.
\end{abstract}

\newpage
\thispagestyle{empty}
\tableofcontents

\newpage
\setcounter{page}{1}

\input{intro}
\input{overview}
\input{prelims}
\input{partition.tex}

\input{existence}
\input{fastsparsify.tex}
\input{strongcluster.tex}
\input{fastpartition.tex}

\section*{Acknowledgments}
\paragraph{AI disclosure}
We used ChatGPT (5.6 and 6) and Devin AI for research and writing.
The tools were used to design algorithms, to derive and check proofs,
and to draft and revise text.
All algorithms in this paper were designed and proposed by the authors while
interacting with the AI tools. 
The use of AI tools materially affected
\Cref{sec:partition,sec:partition_fast,sec:existence,sec:fast}.
\Cref{sec:ser_cluster} was originally developed by the authors without the use
of AI tools.
The authors verified the correctness and originality of all content,
including references.

\begingroup\sloppy\printbibliography\endgroup

\clearpage
\appendix
\input{appendix_expdecomp}

\end{document}

%% file: macros.tex
\usepackage{hyperref}
\hypersetup{
	colorlinks=true,
	linkcolor=blue!70!black,
	citecolor=blue!70!black,
	urlcolor=blue!70!black
}

\usepackage[margin=1in]{geometry}

\usepackage{amsfonts}
\usepackage{amsmath}
\usepackage{amssymb}
\usepackage{amsthm}
\usepackage{booktabs}
\usepackage{algorithm}
\usepackage[lined,boxed,ruled,norelsize,algo2e,linesnumbered,noend]{algorithm2e}
\usepackage{bbm}
\usepackage{bbold}

\usepackage{graphicx}
\graphicspath{{./figs/}}

\usepackage{cleveref}
\usepackage{thm-restate}

\usepackage{xcolor}

\newtheorem{theorem}{Theorem}[section]

\newtheorem{lemma}[theorem]{Lemma}
\newtheorem{corollary}[theorem]{Corollary}

\newtheorem{definition}[theorem]{Definition}
\newtheorem{proposition}[theorem]{Proposition}
\newtheorem{fact}[theorem]{Fact}

\newtheorem{remark}[theorem]{Remark}

\renewcommand{\epsilon}{\varepsilon}

\newcommand{\defeq}{\stackrel{\textup{\tiny def}}{=}}
\newcommand{\norm}[1]{\left\lVert#1\right\rVert}

\newcommand{\normop}[1]{\left\lVert#1\right\rVert_{\textup{op}}}
\newcommand{\normsop}[1]{\lVert#1\rVert_{\textup{op}}}
\newcommand{\normf}[1]{\left\lVert#1\right\rVert_{\textup{F}}}

\newcommand{\eps}{\epsilon}
\newcommand{\lam}{\lambda}

\newcommand{\R}{\mathbb{R}}

\newcommand{\N}{\mathbb{N}}

\newcommand{\gK}{\mathcal{K}}

\newcommand{\gC}{\mathcal{C}}

\newcommand{\gP}{\mathcal{P}}
\newcommand{\gS}{\mathcal{S}}

\newcommand{\tgK}{\widetilde{\mathcal{K}}}
\newcommand{\txx}{\widetilde{\xx}}
\newcommand{\diag}[1]{\textbf{\textup{diag}}\left(#1\right)}
\newcommand{\half}{\frac{1}{2}}

\newcommand{\E}{\mathbb{E}}

\newcommand{\var}{\textup{Var}}

\newcommand{\Nor}{\mathcal{N}}

\definecolor{burntorange}{rgb}{0.8, 0.33, 0.0}

\newcommand{\tO}{\widetilde{O}}
\newcommand{\nnz}{\textup{nnz}}

\newcommand{\Par}[1]{\left(#1\right)}
\newcommand{\Brack}[1]{\left[#1\right]}
\newcommand{\Brace}[1]{\left\{#1\right\}}
\newcommand{\Abs}[1]{\left|#1\right|}

\newcommand{\set}{\mathcal{K}}
\newcommand{\dd}{\textup{d}}
\newcommand{\Sym}{\mathbb{S}}

\newcommand{\msig}{\boldsymbol{\Sigma}}
\newcommand{\mmu}{\boldsymbol{\mu}}
\newcommand{\poly}{\textup{poly}}
\newcommand{\polylog}{\textup{polylog}}
\newcommand{\polyloglog}{\textup{polyloglog}}
\newcommand{\Ob}{\breve{O}}

\newcommand{\supp}{\textup{supp}}
\newcommand{\vol}{\textup{vol}}

\newcommand{\floor}[1]{\left\lfloor#1\right\rfloor}

\def\pleq{\preccurlyeq}
\def\pgeq{\succcurlyeq}

\DeclareMathOperator\im{im}
\DeclareMathOperator\tr{tr}
\DeclareMathOperator\rank{rank}

\renewcommand\AA{\boldsymbol{\mathrm{{A}}}}
\newcommand\BB{\boldsymbol{\mathrm{{B}}}}
\newcommand\CC{\boldsymbol{\mathrm{{C}}}}
\newcommand\DD{\boldsymbol{\mathrm{{D}}}}

\newcommand\HH{\boldsymbol{\mathrm{{H}}}}
\newcommand\II{\boldsymbol{\mathrm{{I}}}}

\newcommand\KK{\boldsymbol{\mathrm{{K}}}}
\newcommand\MM{\boldsymbol{\mathrm{{M}}}}
\newcommand\NN{\boldsymbol{\mathrm{{N}}}}
\newcommand\LL{\boldsymbol{\mathrm{{L}}}}
\newcommand\PP{\boldsymbol{\mathrm{{P}}}}
\newcommand\QQ{\boldsymbol{\mathrm{{Q}}}}
\newcommand\RR{\boldsymbol{\mathrm{{R}}}}

\newcommand\TT{\boldsymbol{\mathrm{{T}}}}

\newcommand\WW{\boldsymbol{\mathrm{{W}}}}
\newcommand\VV{\boldsymbol{\mathrm{{V}}}}
\newcommand\XX{\boldsymbol{\mathrm{{X}}}}
\newcommand\YY{\boldsymbol{\mathrm{{Y}}}}
\newcommand\ZZ{\boldsymbol{\mathrm{{Z}}}}

\newcommand\PPi{\boldsymbol{\mathrm{\Pi}}}

\newcommand\ppsi{\boldsymbol{\mathrm{\psi}}}
\newcommand\cchi{\boldsymbol{\mathrm{\chi}}}
\newcommand\ddelta{\boldsymbol{\mathrm{\delta}}}
\newcommand\xxi{\boldsymbol{\mathrm{\xi}}}

\newcommand{\Atil}{\widetilde{\AA}}
\newcommand{\Ahat}{\widehat{\AA}}
\newcommand{\Acal}{\mathcal{A}}

\DeclareMathOperator\clip{clip}

\newcommand{\tAA}{\widetilde{\AA}}

\newcommand{\hK}{\widehat{K}}
\newcommand{\hG}{\widehat{G}}
\newcommand{\hS}{\widehat{S}}
\newcommand{\hC}{\widehat{C}}

\renewcommand\aa{\boldsymbol{\mathrm{a}}}
\newcommand\bb{\boldsymbol{\mathrm{b}}}

\renewcommand\dd{\boldsymbol{\mathrm{d}}}
\newcommand\ee{\boldsymbol{\mathrm{e}}}

\renewcommand\gg{\boldsymbol{\mathrm{g}}}
\newcommand\hh{\boldsymbol{\mathrm{h}}}

\newcommand\pp{\boldsymbol{\mathrm{p}}}

\newcommand\rr{\boldsymbol{\mathrm{r}}}
\renewcommand\ss{\boldsymbol{\mathrm{s}}}

\newcommand\uu{\boldsymbol{\mathrm{u}}}
\newcommand\vv{\boldsymbol{\mathrm{v}}}
\newcommand\ww{\boldsymbol{\mathrm{w}}}
\newcommand\yy{\boldsymbol{\mathrm{y}}}
\newcommand\zz{\boldsymbol{\mathrm{z}}}
\newcommand\xx{\boldsymbol{\mathrm{x}}}

\newcommand\vone{\boldsymbol{\mathrm{1}}}
\newcommand\vzero{\boldsymbol{\mathrm{0}}}
\newcommand\vLL{\vec{\LL}}
\newcommand{\vG}{\vec{G}}
\newcommand{\vH}{\vec{H}}

\newcommand{\vK}{\vec{K}}
\newcommand{\rev}{\textup{rev}}
\newcommand{\und}{\textup{und}}

\newcommand{\ER}{\textup{ER}}

\newcommand{\hm}{\hat{m}}

\newcommand{\hE}{\hat{E}}

\newcommand{\diam}{\textup{diam}}

\renewcommand{\deg}{{\textup{deg}}}

\newcommand\ctight{c_{\textup{tight}}}
\newcommand\cset{C_{\textup{set}}}

\newcommand{\ceso}{C_{\textup{ESO}}}
\newcommand{\cfso}{C_{\textup{FSO}}}

\newcommand{\cas}{C_{\textup{AS}}}
\newcommand\cner{c_{\textup{ner}}}

\DontPrintSemicolon
\SetFuncSty{textsc}
\SetKwProg{Pro}{Procedure}{}{}
\SetKwFunction{PS}{DecompSparsify}
\SetKwFunction{ES}{ExistentialSparsify}
\SetKwFunction{ESO}{ExistentialDecompSparsify}
\SetKwFunction{ESF}{ExistentialSparsifyFractional}
\SetKwFunction{FSO}{FastSparsifyOnce}
\SetKwFunction{CS}{ClusterSparsify}
\SetKwFunction{Simplify}{Simplify}
\SetKwFunction{RO}{Rounding}
\SetKwFunction{BFS}{BasicFastSparsify}
\SetKwFunction{AER}{ApproxER}
\SetKwFunction{Coarsen}{Coarsen}
\SetKwFunction{PMRO}{ProjMinusRankOne}
\SetKwFunction{FS}{FastSparsify}
\SetKwFunction{ERP}{ERDecomp}
\SetKwFunction{DPRO}{DegreePreservingRounding}
\SetKwFunction{EP}{ExpanderDecompADK}
\SetKwFunction{BSS}{BasicSpectralSketch}
\SetKwFunction{PSS}{DecompSpectralSketch}
\SetKwFunction{ESS}{ExpanderSpectralSketch}
\SetKwFunction{SS}{SpectralSketch}
\SetKwFunction{GESO}{GeneralEulerianSparsifyOnce}
\SetKwFunction{GES}{GeneralEulerianSparsify}

\SetKwFunction{NERP}{NestedERPartition}
\SetKwFunction{AP}{ApproxPotential}

\newcommand{\ESOalgo}{\textsc{ExistentialDecompSparsify}}
\newcommand{\FSOalgo}{\textsc{FastSparsifyOnce}}
\newcommand{\ESalgo}{\textsc{ExistentialSparsify}}

\newcommand{\ERDalgo}{\textsc{ERDecomp}}

\newcommand{\FSalgo}{\textsc{FastSparsify}}

\newcommand{\NERPalgo}{\textsc{NestedERPartition}}
\newcommand{\APalgo}{\textsc{ApproxPotential}}

\newcommand{\codeInput}{\textbf{Input:} }
 \SetKwComment{Comment}{$\triangleright$\ }{}
\SetCommentSty{mycommfont}

\renewcommand{\eps}{\varepsilon}
\newcommand{\ind}{\mathbb{I}}

\usepackage{longtable}
\usepackage{tikz}
\usepackage{float}
\usepackage{array}
\crefname{fact}{Fact}{Facts}
\crefname{equation}{Equation}{Equations}
\Crefname{equation}{Equation}{Equations}
\Crefname{fact}{Fact}{Facts}

\numberwithin{equation}{section}
\makeatletter
\@addtoreset{algocf}{section}
\makeatother

%% file: intro.tex
\section{Introduction} \label{sec:intro}

There has been a rich line of work recently on extending the success of
spectral graph techniques in the design of efficient algorithms to directed
graphs.
These developments have led to fast algorithms for computing stationary
distributions, hitting times, and personalized
PageRank~\cite{CohenKPPSV16,CohenKPPRSV17,AhmadinejadJSS19}, as well as
deterministic and low-space
algorithms~\cite{MurtaghRSV17,AhmadinejadKMPS20,KyngSPG22,AhmadinejadPPSV23}.
A central primitive in many of these developments is spectral sparsification.
Despite substantial progress over the past decade, spectral
sparsification for directed graphs has remained less understood than its
undirected counterpart.

Given an undirected graph $G = (V,E,\ww)$, an $\eps$-approximate spectral sparsifier is a sparse reweighted subgraph $H$ satisfying
\begin{equation} \label{eq:undir_approx}
    (1-\eps)\LL_G \pleq \LL_H \pleq (1+\eps)\LL_G.
\end{equation}
Spielman and Srivastava~\cite{SpielmanS08} showed that such a sparsifier with
$O(n\eps^{-2}\log n)$ edges can be obtained by independently sampling edges
with probabilities proportional to their leverage scores (i.e., weighted effective
resistances).
Moreover, the algorithm runs in nearly-linear time using fast Laplacian
solvers.
Batson, Spielman, and Srivastava~\cite{BatsonSS09} subsequently showed that
sparsifiers with $O(n\eps^{-2})$ edges exist and can be computed in polynomial
time.
This sparsity bound is optimal.
These two results set natural benchmarks for spectral sparsification:
a simple and efficient sampling algorithm on the one hand, and an optimal
sparsity guarantee on the other.

In the directed setting, Cohen et al.~\cite{CohenKPPRSV17} introduced
spectral sparsification for Eulerian graphs---directed graphs in which every
vertex has equal weighted in-degree and out-degree.
Despite this restriction, Eulerian sparsification is a cornerstone in
nearly-linear time solvers for general directed Laplacian
systems~\cite{CohenKKPPRSV18,PengS22}, owing to the reductions
of~\cite{CohenKPPSV16,CohenKPPRSV17}.
We work with the following notion of Eulerian spectral approximation.

\begin{definition}[Eulerian spectral approximation]
    \label{def:eul_approx}
    For an Eulerian graph $\vG = (V,E,\ww)$, an Eulerian graph $\vH$ on $V$
    is an \emph{$\eps$-Eulerian spectral approximation} of $\vG$ if, for
    $G \defeq \und(\vG)$,
    \[
        \normop{\LL_G^{\dagger/2}
        \Par{\vLL_{\vG} - \vLL_{\vH}}
        \LL_G^{\dagger/2}} \le \eps.
    \]
\end{definition}

An \emph{$\eps$-approximate Eulerian sparsifier} is a sparse Eulerian
spectral approximation.\footnote{Throughout this paper, we require it to be a
reweighted subgraph of $\vG$.}
This notion generalizes undirected spectral approximation
in \eqref{eq:undir_approx} (\Cref{fact:dirclose_undirclose}).

Obtaining Eulerian counterparts to the results of~\cite{SpielmanS08}
and~\cite{BatsonSS09} has been a longstanding challenge.
In contrast to undirected spectral sparsification, Eulerian sparsification
requires that the exact degree balance at every vertex be preserved.
Furthermore, the asymmetry of directed edge Laplacians makes controlling
the spectral error more challenging.
A central theme in the development of Eulerian sparsification algorithms
has therefore been to identify structural properties of graphs that allow
for balance-preserving reweightings with small spectral error.

The first Eulerian sparsification algorithms were based on expander
decompositions~\cite{CohenKPPRSV17,AhmadinejadPPSV23} and incurred large
polylogarithmic factors in their sparsity bounds and running times.
An alternative approach based on short cycle decompositions was introduced
by Chu et al.~\cite{ChuGPSSW18}; subsequent improvements to the decomposition
algorithms and their sparsification
analyses~\cite{LiuSY19,ParterY19,SachdevaTZ24}
led to constructions of Eulerian sparsifiers with $O(n\eps^{-2}\log^3 n)$
edges in $m^{1+o(1)}$ time.
More recently, Jambulapati et al.~\cite{JambulapatiSSTZ25} developed a
sparsification framework based on effective resistance partitioning and
electrical routing.
Their algorithm constructs sparsifiers with $O(n\eps^{-2}\log^2 n \polyloglog n)$
edges in
$\Ob(m\log^3 n)$\footnote{We use $\Ob$ to hide $\polyloglog$ factors in running time.} time and, using tools from discrepancy theory, obtains
polynomial time constructions with
$O(n\eps^{-2}\log n + n\eps^{-4/3}\log^{5/3} n)$ edges or
$O(n\eps^{-2}\log^{3/2} n)$ edges, whichever is smaller.
Despite this progress, a logarithmic gap with the corresponding undirected
sparsification results persisted in both settings.

\paragraph{Our sparsification results.}
In this paper, we close both gaps through a new graph partitioning framework.
In particular, we show that Eulerian sparsifiers of optimal size exist.

\begin{theorem}
    \label{thm:intro_exist}
    Every Eulerian graph $\vG$ with $n = |V|$ has, for every
    $\eps \in (0,1)$, an $\eps$-approximate Eulerian sparsifier $\vH$ with
    $|E(\vH)| = O(n\eps^{-2})$.
\end{theorem}

We also give a simple randomized sparsification algorithm that matches the
sparsity guarantee of~\cite{SpielmanS08} in nearly-linear time.

\begin{theorem}
    \label{thm:intro_fast}
    There is an algorithm that, given an Eulerian graph $\vG$ with
    $n = |V|$, $m = |E|$, and a polynomially bounded edge weight ratio, and
    $\eps \in (0,1)$, constructs with high probability an
    $\eps$-approximate Eulerian sparsifier $\vH$ with
    $|E(\vH)| = O(n\eps^{-2}\log n)$ in $\tO(m)$ expected time.
\end{theorem}

The sparsity in \Cref{thm:intro_exist} is optimal, matching the bound
of~\cite{BatsonSS09}.
In addition to improving the sparsity bound, \Cref{thm:intro_fast} yields
a considerably simpler sampling procedure: each
half-sparsification step consists of a single round of independent coin flips,
followed by electrical routing to maintain degree balance.
We prove these results in \Cref{thm:existentialdetailed,thm:fast_main}.

At the heart of both of our sparsification results is a new notion of
graph partitioning, which we call \emph{nested effective resistance (ER)
partitioning}.
To motivate this notion, we first discuss two existing notions of ER
partitioning and their roles in Eulerian sparsification.

\paragraph{Effective resistance partitioning.}
A key insight of Jambulapati et al.~\cite{JambulapatiSSTZ25} is that, for
Eulerian sparsification, partitioning a graph into pieces of small ER
diameter suffices to control the matrix variances associated with random
edge reweightings.
This offers an alternative to the previously studied approaches based on
expander decompositions and short cycle decompositions, and motivates the
study of graph partitioning with respect to the ER metric.

Alev et al.~\cite{AlevALG18} studied a notion that we refer to as
\emph{strong ER clustering}.
They showed that, for any weighted undirected graph
and sufficiently large $\gamma$, one can remove at
most a $1/\gamma$ fraction of the total edge weight such that the
resulting components have ER diameter at most
$O(\gamma^3 n/\ww(E))$, where the ER diameter of each component is
measured within the component itself.
In particular, for unweighted graphs, one can obtain components of ER
diameter $O(n/m)$ by removing only a constant fraction of the edges.
What is particularly appealing about ER partitioning is that, unlike
analogous partitioning results based on expansion or shortest path
distances, this guarantee does not incur a logarithmic loss in $n$.
In this work, we nearly settle the optimal trade-off between the ER
diameter and the fraction of edge weight removed
(\Cref{thm:ser_clus_exist}).

For sparsification, however, one needs a somewhat different guarantee:
the partitioning should cut few edges by number rather than by total weight.
To this end,~\cite{JambulapatiSSTZ25} introduced a notion that we refer to
as \emph{weak ER partitioning}, which partitions edges into pieces of
comparable edge weights and measures the ER diameter of each piece in
the original graph.
They showed that a weak ER partitioning of quality $O(n\log n/m)$ can
be computed in nearly-linear time while cutting at most half of the
edges, and raised the question of whether the logarithmic factor could
be eliminated for general weighted graphs.

\paragraph{Nested effective resistance partitioning.}
While weak ER partitioning suffices for controlling the spectral error
of edge reweightings, strong ER clustering has the additional advantage
of certifying well-connected subgraphs through which degree imbalances
can be corrected easily.
Achieving such a guarantee while cutting few edges by number is
particularly challenging for weighted graphs.
Indeed, much of the connectivity among the endpoints of light edges
may be provided by heavier edges, and partitioning edges separately
according to their weights can destroy precisely this connectivity.

Our notion of nested ER partitioning combines the advantages of weak ER partitioning and strong ER clustering.
Informally, we partition a constant fraction of the edges into sets of comparable edge weights, each contained in a certifying subgraph of small internal ER diameter.
Crucially, the certifying subgraphs are allowed to overlap in a nested manner, so that heavier edges can certify the connectivity of lighter edges at multiple weight scales.
Building on the techniques developed for strong ER clustering, we establish the existence of nested ER partitionings of quality $O(n/m)$ for general weighted graphs (\Cref{prop:nest_er_exist}), eliminating the logarithmic loss in~\cite{JambulapatiSSTZ25}, and show that such partitionings can be computed in nearly-linear time for graphs with polynomially bounded edge weight ratios (\Cref{prop:nest_er_fast}).

Beyond improving the quality of ER partitioning, the nested structure
leads to a substantially simpler approach to Eulerian sparsification:
we can sample edges independently and correct the resulting degree
imbalances by routing through other edges in the same or heavier
weight buckets.
Moreover, in conjunction with tools from matrix discrepancy theory,
the same structure yields Eulerian sparsifiers of linear size.
Both our sparsification results thus follow from a common structural
framework, matching the simplicity and sparsity guarantees of their
undirected counterparts.

We provide a more detailed overview of our approach in \Cref{sec:overview}.

\subsection{Related work}
\label{subsec:related}

\paragraph{Undirected and Eulerian sparsifiers}
The notion of undirected spectral sparsification was introduced by Spielman and
Teng~\cite{SpielmanT04,SpielmanT11}.
Spielman and Srivastava~\cite{SpielmanS08} gave a simple algorithm,
sampling edges with probabilities proportional to their effective resistances,
that constructs sparsifiers with $O(n\eps^{-2}\log n)$ edges in nearly-linear time.
For sparsifiers of optimal size,
Batson, Spielman, and Srivastava~\cite{BatsonSS09} gave the first construction
with $O(n\eps^{-2})$ edges and showed that this bound is tight;
nearly-linear time constructions of this size were later given
in~\cite{LeeS17,LeeS18,JambulapatiRT23}.

The study of Eulerian Laplacians was initiated by Cohen, Kelner, Peebles,
Peng, Sidford, and Vladu~\cite{CohenKPPSV16} for solving directed Laplacian
linear systems,
to which they reduced several computational problems on Markov chains.
The notion of Eulerian sparsification was introduced by the same authors and
Rao~\cite{CohenKPPRSV17},
who constructed sparsifiers with $O(n\eps^{-2}\cdot\polylog(n))$ edges in
$O(m\cdot\polylog(n))$ time by sampling inside the pieces of an expander
decomposition and fixing the degree imbalance afterwards.
As it stands, every Eulerian sparsification algorithm relies on a graph
decomposition.
Chu, Gao, Peng, Sachdeva, Sawlani, and Wang~\cite{ChuGPSSW18} introduced short
cycle decompositions,
which allow correlated sampling along short cycles without a degree fix;
with the improved decompositions of \cite{LiuSY19,ParterY19} and the improved
analysis of Sachdeva, Thudi, and Zhao~\cite{SachdevaTZ24},
this gives $O(n\eps^{-2}\log^3 n)$ edges in time $O(m^{1+\delta})$ for any
constant $\delta>0$.
Jambulapati, Sachdeva, Sidford, Tian, and Zhao~\cite{JambulapatiSSTZ25} used
weak ER partitioning and electrical routing of the degree imbalance,
which we also adopt,
and achieved the state of the art in both regimes:
sparsifiers with $O(n\eps^{-2}\log n + n\eps^{-4/3}\log^{5/3} n)$ edges using
matrix discrepancy~\cite{BansalJM23,ReisR23},
and sparsifiers with $\Ob(n\eps^{-2}\log^2 n)$ edges in $\Ob(m\log^3 n)$ time.
Lau, Wang, and Zhou~\cite{LauWZ24} gave a deterministic polynomial time
construction of Eulerian sparsifiers using discrepancy walks.
Zhao \cite{Zhao26} extended Eulerian spectral sparsification to degree balance
preserving spectral sparsification and gave a dynamic algorithm for
maintaining a sparsifier with polylogarithmic update time.

\paragraph{Effective resistance and expander partitioning}
Effective resistance decompositions were introduced by Alev, Anari,
Lau, and Oveis Gharan~\cite{AlevALG18},
who partition a graph into clusters of small effective resistance diameter,
measured inside each cluster,
by growing level sets of electrical potentials and cutting a constant
fraction of the edge weight.
\cite{JambulapatiSSTZ25} defined the weak variant used for sparsification,
with the diameter measured in the whole graph and one partition per dyadic
weight scale,
computed it in nearly-linear time at the price of an $O(\log n)$ factor in the
diameter,
and asked whether this factor can be removed.

An expander decomposition of a graph is a partitioning in which no piece
has a sparse cut.
Expander decompositions have been studied widely,
and we review only the work most related to ours.
A particular technique for expander partitioning is based on random walks,
starting with the work of Spielman and Teng~\cite{SpielmanT04},
whose local partitioning by truncated random walks either certifies expansion
or finds a sparse cut among the level sets of the walk distribution.
Andersen, Chung, and Lang~\cite{AndersenCL06} replaced the walks by PageRank
vectors,
which can be computed locally and whose level sets give sparse cuts whenever
the diffusion is obstructed;
our cut queries follow this approach with the regularized volume.
Saranurak and Wang~\cite{SaranurakW19} gave a nearly-linear time expander
decomposition with $O(\phi m\log^3 m)$ cut edges together with expander
pruning,
which maintains an expander under edge deletions by removing a small set of
vertices after each deletion,
and which underlies the dynamic expander decompositions against adaptive
adversaries of~\cite{BernsteinvdBPGNSSS22}.
Our nearly-linear time nested ER partitioning combines a decremental,
refining expander decomposition with cut queries that use PageRank on its
expanding components.

%% file: overview.tex
\section{Overview} \label{sec:overview}

In this section, we give an overview of our approach.
Our algorithmic framework can be thought of as an extension and fundamental
refinement of the framework developed by \cite{JambulapatiSSTZ25}.

In \cite{JambulapatiSSTZ25}, the authors introduced the notion of effective
resistance partitioning, which we call the weak variant.
The effective resistance diameter of a part computed in their algorithm is
measured in the effective resistance metric of the original graph.
They gave an efficient algorithm for computing such a partitioning where, for
each part in a dyadic weight bucket of maximum weight $w$, the
weak effective resistance diameter satisfies $w \cdot \ER_G(u,v) \le O(n \log n /
m)$.
The authors conjectured that a quality of $O(n/m)$ should exist and should give
a potential path to Eulerian sparsifiers of linear size.

The conjecture is not unfounded:
for strong effective resistance, \cite{AlevALG18} give an algorithm that
computes a partitioning of the vertices (which we call clustering) cutting half
of the total edge weight with $\max_{u,v \in U} \ER_{G[U]}(u,v) = O(n/W)$ for
every part $U$, where $W$ is the total edge weight.
In the case of an unweighted graph this gives $O(n/m)$ exactly.

Extending such a result to general weighted graphs is challenging.
Separating edge weights is fundamentally detrimental.
Repeatedly applying such a decomposition to each weight bucket would yield a
dependency on the edge weight ratio, giving an extra factor of $\log W$ in the
diameter.
Concretely, in the worst case, the edges can be spread evenly across all weight
buckets, causing a loss of an $O(\log W)$ factor in the quality when cutting at
most half of the edges.

\paragraph{Nested effective resistance partitioning}
An edge with larger weight, and equivalently larger edge conductance in the
electrical network, should intuitively have more routing capacity.
In the setting of weak ER diameter, it suffices to find a certification
that the effective resistance between all vertices in a connected cluster is
small.
One would be tempted to use the entire graph as the certificate, as was used in
\cite{JambulapatiSSTZ25}.
This certification loses a factor of $\log n$ due to ER metric embedding.

Informally, suppose now that we split each edge with weight $w$ into $O(\log w)$
copies with geometric ratio and include each such copy into lower weighted
buckets.
Then, for the lower $\frac{3}{4}$ of the weight buckets measured in total volume,
each bucket would contain at least $m/10$ edges including these newly added
ones.
A strong ER clustering of these buckets would then allow for $\rho = O(n/m)$
while cutting at most half of the edges in the extended bucket.
This might appear to be too many edges being cut.
However, for the certification, an edge that is added to a bucket from above
does not count towards the cut size and only cut edges within the bucket count.
Then, if the number of cut edges in the two categories scaled with the
number of such edges, only a constant fraction of all edges in the lower weight
buckets would be cut.
This then gives a constant fraction total edge cut for the partitioning.

Instead of splitting edges, our definition of nested effective resistance
partitioning allows for repeated usage of higher weighted edges.
For a fixed weight bucket, the effect of the edge weight distribution can be
simply simulated by flattening all edge weights in the graph to unit edge weight.
An ER diameter bound in an unweighted graph suffices to certify the ER diameter
in a weighted graph given a lower bound on the edge weights.
Indeed, increasing an edge weight above the lower bound only further decreases
the ER diameter.
This leads to the central definition of this paper,
for a weighted graph $G = (V, E, \ww)$ with $m = |E|$ and minimum edge weight
$\ww_{\min}$.

\begin{restatable}[Nested ER partitioning]{definition}{restatedefner}
  \label{def:ner}
    We call $\{K_i,F_i,b_i\}_{i \in [I]}$ a $\rho$-nested effective resistance (ER)
    partitioning if $K_i$ are subgraphs of $G$ with $F_i \subseteq E_i = E(K_i)$
    and satisfy the following:
    \begin{enumerate}
        \item $F_i$'s are disjoint and $|\bigcup_{i \in [I]} F_i| \ge \frac{1}{2}m$
        \item Let $\hK_i$ be $K_i$ without weight,
        $\diam_{\ER}(\hK_i) \le \rho$.
        \item Each $b_i = 2^j \cdot \ww_{\min}$ for some $j$
        \item Let $I_j = \{i \in [I]: b_i = 2^j \cdot \ww_{\min}\}$,
        $\{K_i\}_{I_j}$
            is disjoint.
        \item for each $e \in E_i$, $\ww_e \ge b_i$ and if $e \in F_i$, $\ww_e <
            2b_i$.
        \item for $b_i < b_j$, either $E_i \cap E_j = \emptyset$ or
            $E_j \subseteq E_i$.
    \end{enumerate}
\end{restatable}

Each $K_i$ lives in one dyadic weight bucket $b_i$:
it owns the edges $F_i$ of weight in $[b_i, 2b_i)$,
and may use every edge of weight at least $b_i$ for routing.
The $F_i$ sets have a constant fraction of all edges, which gives a sufficiently
large circulation subspace that permits partial colouring.
The subgraphs of different buckets are nested,
so that a heavier edge is used by a chain of subgraphs of decreasing weight
thresholds.
The quality $\rho$ is the ER diameter of the unweighted copy $\hK_i$;
since every edge of $K_i$ has weight at least $b_i$,
this certifies $b_i \cdot \ER_{K_i}(u,v) \le \rho$ for all $u, v \in K_i$,
without any loss from the weights above $b_i$.

This definition is indeed stronger than that of a weak ER partitioning,
and having $\rho = O(n/m)$ gives a weak ER partitioning of the same quality,
which suffices for Eulerian sparsifiers of linear size when combined with the
latest matrix discrepancy result of \cite{AkbasS26}.
The definition has distinct benefits in computing fast sparsifiers,
which we discuss below.

\paragraph{Existence of nested ER partitioning with $\rho = O(n/m)$}
For showing the existence, our algorithm hinges on the technique of electrical
sweeps given by \cite{AlevALG18}.
We first prove a strong improvement of their result, with a nearly linear
tradeoff between diameter and cut size in strong ER clustering.
To do so, we introduce a regularization on the vertex mass.
The algorithm of \cite{AlevALG18} picks two vertices $s, t$ of
maximum effective resistance, computes the electrical potentials of a unit
$s$-$t$ flow, and grows the level set of the potentials from $s$ until its
conductance becomes low.
The algorithm cuts at this level set and recurses.

In this approach vertices of low degree are an obstacle:
the volume of a level set may stay small even with many such low degree vertices
in the set.
The algorithm in \cite{AlevALG18} deletes the low degree vertices,
and the diameter bound pays a logarithmic factor for the deleted vertices.
We instead measure the conductance of a level set $S$ against the regularized
volume $\vol_\beta(S) = \vol(S) + \beta |S|$,
which is the volume of $S$ after adding a self-loop of weight $\beta$ to every
vertex.
Every vertex of a level set now contributes at least $\beta$ to its volume.
The level set is then encouraged to include vertices of low degree instead of
deleting them,
and the current leaving a level set of $k$ vertices is charged against
$\beta k$ instead of its possibly much smaller volume.
The analysis of the electrical sweep then gives an effective resistance of
$O(1/\beta)$ between $s$ and $t$ when there are no small cuts violating mild
expansion (i.e., expanding with respect to a sublinear factor of the volume).
For $\beta = m/n$ this diameter is $O(n/m)$ while the total regularized volume
is only $3m$.
The tradeoff is linear in the sense that a set with boundary of size
$\eta\, \vol_\beta(S)^{p}$ for $p$ close to $1$ costs only an $O(1/\eta)$
factor in the diameter, whereas the analysis of \cite{AlevALG18} loses $1/\eta^2$.

Our nested ER partitioning allows for reusing edges.
The hoped-for distribution of the cut edges does not hold in general,
and naively cutting at each weight scale could mean a large cut size relative to
the diameter.
Here, we leverage the electrical sweep technique from strong ER clustering and
apply a potential argument to bound the number of cut edges.
The further a graph is partitioned, the higher the potential and
correspondingly more edges are cut.
With mild expansion (cut size sublinear in the volume), the growth of the edge
cut can be controlled more effectively, allowing for a nearly linear tradeoff
in quality and cut size instead.

Concretely, we process the weight buckets from the lightest to the
heaviest.
In the bucket of threshold $b$,
every remaining edge of weight at least $b$ is flattened to unit weight,
and the electrical sweep partitions the remaining graph into parts of
ER diameter $O(n/m)$, cutting only along boundaries of size sublinear in the
regularized volume of the smaller side.
The edges of weight in $[b, 2b)$ inside each part become the set of $F_i$ edges
of the part, and are removed together with the cut edges before processing the
next bucket.
The number of cut edges is charged to the increase of the potential
$\sum_U \vol_\beta(U)^{p}$ over the current parts $U$.
For $p < 1$, this potential only grows when parts are further refined and is at
most $O(m)$ in total.
Hence the number of cut edges over all buckets is a small constant fraction of $m$,
independently of the number of buckets.

\paragraph{Efficient edge sampling using nested ER partitioning}
The strong routing properties associated with nested ER partitioning allow us
to sparsify Eulerian graphs more efficiently.
Our result can be thought of as an equally powerful counterpart of the
Spielman--Srivastava algorithm \cite{SpielmanS08}.
In particular, our algorithm is significantly simpler than the one given by
\cite{JambulapatiSSTZ25} and is more akin to the simple sampling algorithm by
\cite{SpielmanS08}.

In \cite{JambulapatiSSTZ25}, each half-sparsification step consists of
an expected $\sim\log^2 n$ rounds of sparsification, assuming
polynomially bounded weights and inverse accuracy and failure parameters.
Within each round, the algorithm has to scale the weight changes by a
$\sim\frac{1}{\sqrt{\log n}}$ factor so that it does not give any negative weight.
This leads to a problem: edge weights only change by a small relative amount,
but no edge is removed within a round.
They resorted to a rather involved analysis using a potential argument to show
that the edge weights are drifting towards $0$.
Repeating this argument then gives a constant fraction of edges where the weights
are sufficiently small to be rounded down to $0$.

In this work, we instead show that a half-sparsification step can be achieved
using a single round of sampling.
The first key observation is that, with a good routing certificate,
the congestion of each edge can be controlled such that the demand generated by
random sampling does not incur a congestion higher than $1$.
This alone, however, is not sufficient to guarantee that a large set of edges
has edge weight $0$ or sufficiently close to $0$.
If we do sign toggling on a set of edges $F$,
and route using the same set of edges, the routing changes the updates on $F$,
so a sign of $-1$ no longer guarantees an edge weight of $0$.
Our second key observation is that one can use a separate set of edges for sign
toggling while routing along another set of edges.

Consider a very simple example for an unweighted simple undirected graph
$G=(V,E)$ with $m \ge 2^{23} n \log n$ and effective resistance diameter at most
$\frac{100 n}{m}$.
We include each edge independently in a set $C$ of toggled edges with
probability $\frac{7}{8}$,
and route along the remaining edges $S = E \setminus C$.
The resulting set of edges $S$ satisfies $\frac{1}{16} \LL_G
\pleq \LL_S \pleq \LL_G$ with high probability, by \Cref{lem:undir_subsample}.
In particular, this means $G[S]$ has ER diameter at most $\frac{1600 n}{m}$ as well.
Now, for each edge in $C$ we independently flip a coin
$\ss_e \in \{\pm 1\}$ to determine
whether to remove or double its edge weight, and route the degree imbalance in
$S$.
In expectation, this removes a $\frac{7}{16}$ fraction of the edges by
two-level sampling.

Condition on such a set $C$.
The electrical projection
$\PP = \II_C - \BB_S \LL_S^{\dag} \BB_C^\top$
maps the Rademacher vector $\ss$ on $C$ to the weight update
$\xx = \PP\ss$,
which equals $\ss$ on $C$ and gives the congestion
$\xx_e = -\bb_e^\top \LL_S^{\dag} \BB_C^\top \ss$ for $e \in S$.
The random variable $\xx_e$ is an unbiased sub-Gaussian random variable with
variance
\[
    \begin{aligned}
    &\bb_e^\top \LL_S^\dag \BB_C^{\top}
    \BB_C \LL_S^\dag \bb_e =
    \bb_e^\top \LL_S^\dag \LL_{C} \LL_S^\dag \bb_e \le
    16\bb_e^\top\LL_S^\dag\bb_e\\
    &\qquad\le \frac{2^{15}n}{m} \le \frac{1}{256\log n},
    \end{aligned}
\]
where we used $\LL_{C}\pleq\LL_G\pleq16\LL_S$.
Hoeffding's inequality gives
$\Pr(|\xx_e|>\frac{1}{4}\mid C)\le2n^{-8}$.
Thus, a union bound over at most $n^2$ edges gives with high probability
that for all $e \in S$, $|\xx_e| \le \frac{1}{4}$,
i.e., all edges in $S$ retain at least $\frac{3}{4}$ of their weights
under the update $\ww' = \ww \circ (\vone_E + \xx)$.
For a general weighted graph,
the nested ER partitioning provides the two sets of edges of each bucket:
the edges in $C_i = F_i \cap C$ are toggled, and the imbalance is routed electrically in
$S_i = E(K_i) \setminus C$, whose edges are at least as heavy as the toggled ones
so that the same calculation bounds the congestion of each routing edge by a
small constant $< 1$.

\paragraph{Efficient construction of nested ER partitioning}
The final piece for computing an Eulerian sparsifier with
$O(n\eps^{-2}\log n)$ edges is a nearly linear time algorithm for constructing
nested ER partitionings.

At a conceptual level, effective resistance is a quantification of
random walks.
Random walk based approaches were originally used for computing expander
partitionings.
If a random walk spends a long time within a set of vertices, it is likely that
this set of vertices induces an expanding subgraph while its boundary is sparse.
This allows one to find sparse cuts.
With regularization on the vertices, the same technique allows us to find cuts
that violate the mild expansion condition as well:
the self-loops of weight $\beta$ slow the walk down at every vertex.
A level set of the walk distribution whose boundary is sublinear in its
regularized volume traps the walk, exactly as a sparse cut does in the
unregularized setting.

Our algorithm adapts the PageRank based graph clustering algorithm by
\cite{AndersenCL06}.
If the PageRank vector is even, the graph is well expanding; otherwise a
bottleneck exists that prevents the walk from diffusing.
We show in our case that the PageRank vector plays the role of the electrical
potentials in the electrical sweep.
An even PageRank vector certifies the ER diameter of the component; otherwise
there is a level set of the PageRank vector that gives the cut we are looking for.

This is not enough.
The algorithm has to recursively compute such cuts until there are no more.
This requires repeated computation of such PageRank vectors, which could be bad
for unbalanced cuts.
If a graph is expanding, computing such PageRank vectors is efficient.
Furthermore, under the expansion property, updating random walks or PageRank
vectors under edge deletions is efficient \cite{ZhangLG16}.
We therefore maintain a dynamic expander decomposition of the graph,
similar to the one in \cite{SaranurakW19}, and only ever query PageRank vectors
on each expanding component.

Two problems arise.
First, an ER partitioning is always refining,
whereas a dynamic expander decomposition is not:
when a component is rebuilt,
a previously pruned set may be added back,
and the cut size of the rebuilds can be too large compared to the required
sublinear dependency on the volume.
We give a decremental expander decomposition that only refines.
Its pruning step is a more refined version of expander pruning with explicit
cut control.
The algorithm is based on a diffusion similar to that of \cite{SaranurakW19} but
measured against the regularized volume,
so that every pruned set has a boundary sublinear in its regularized volume
and can be charged to the same potential as the ER cuts.
Second, the dynamic expander decomposition and the PageRank cut queries
interact with each other and cause adaptive updates to both.
We therefore give deterministic algorithms for both.
The dynamic PageRank vectors are maintained via reverse push,
which permits a simple update rule on decremental graphs,
and the cut queries sweep the maintained vectors.

%% file: prelims.tex
\section{Preliminaries} \label{sec:prelim}

\paragraph{General notation} 
All logarithms are base $e$ unless otherwise specified. 
We use the $\tO$ and $\Ob$ notation to hide $\polylog(nU)$ and $\polyloglog(nU)$
factors respectively for brevity, where $U$ is an upper bound on the edge weight
ratio in a weighted graph.
We let $[n] \defeq \{i \in \N \mid 1 \le i \le n\}$. 
Let $\clip_p(x)$ be the function $\clip_p(x) = \min(p,\max(0,x))$.

\paragraph{Distributions} 
$\Nor(\mmu, \msig)$ denotes the multivariate normal distribution with mean $\mmu$ and covariance $\msig$.
We use $\gamma_d$ to denote the Gaussian measure in dimension $d$, i.e., for
$\set \subseteq \R^d$, $\gamma_d(\set) \defeq \Pr_{g \sim
\Nor(\vzero_d, \II_d)}[g \in \set]$; when $\gS$ is a linear subspace of
$\R^d$, we define $\gamma_{\gS}(\set) \defeq \Pr_{g \sim \Nor(\vzero_d,
\PP_{\gS})}[g \in \set]$.

\paragraph{Linear algebra}
Vectors are denoted in lower-case boldface.
$\vzero_d$ and $\vone_d$ are the all-zeros and all-ones vectors of dimension
$d$, respectively.
$\ee_i$ denotes the $i^{\text{th}}$ basis vector.
For $\uu,\vv$ of equal dimension, we denote by $\uu \circ \vv$ their entrywise
product.

Matrices are denoted in upper-case boldface.
We refer to the $i^{\text{th}}$ row and $j^{\text{th}}$ column of matrix $\MM$
by $\MM_{i:}$ and $\MM_{:j}$ respectively.
We use $[\vv]_i$ to index the $i^{\text{th}}$ coordinate of vector $\vv$,
and let $[\MM]_{i:} \defeq \MM_{i:}$, $[\MM]_{:j} \defeq \MM_{:j}$, and
$[\MM]_{ij} \defeq \MM_{ij}$ in contexts where $\vv$, $\MM$ have subscripts.

$\II_d$ is the $d \times d$ identity matrix.
For $\vv \in \R^d$, $\diag{\vv}$ denotes the associated diagonal $d \times d$
matrix.
For a linear subspace $S$ of $\R^d$, $\dim(S)$ is its dimension and $\PP_S$ is the
orthogonal projection matrix onto $S$.
We let $\ker(\MM)$, $\im(\MM)$, and $\MM^{\dagger}$ denote the kernel, image and
pseudoinverse of $\MM$.
We denote the operator norm (largest singular value) of a matrix $\MM$ by
$\normop{\MM}$ and the Frobenius norm (entrywise $\ell_2$ norm) of $\MM$ by
$\normf{\MM}$.
The number of nonzero entries of a matrix $\MM$ (resp.\ vector $\vv$) is denoted
$\nnz(\MM)$ (resp.\ $\nnz(\vv)$), and the subset of indices with nonzero entries
is $\supp(\MM)$ (resp.\ $\supp(\vv)$).

We use $\preceq$ to denote the Loewner partial order on $\Sym^d$, the symmetric
$d \times d$ matrices.
For $\MM \in \Sym^d$ and $i \in [d]$, we let $\lam_i(\MM)$ denote the
$i^{\text{th}}$ smallest eigenvalue of $\MM$, so $\lam_1(\MM) \le \lam_2(\MM)
\le \ldots \le \lam_d(\MM)$.
For positive semidefinite (PSD) $\MM \in \Sym^d$, we define the seminorm induced
by $\MM$ by $\|\xx\|_{\MM}^2 \defeq \xx^\top \MM \xx$.

We say that $\NN \in \Sym^d$ is an $\eps$-\emph{spectral approximation} of $\MM \in
\Sym^d$, written $\NN \approx_\eps \MM$ if 
$e^{-\epsilon}\MM \pleq \NN \pleq e^{\epsilon} \MM$. 
This relation is symmetric. Moreover,
if $\AA \approx_\epsilon \BB$ and $\BB \approx_\delta \CC$, then
$\AA \approx_{\epsilon+\delta} \CC$.

\paragraph{Matrix concentration}
Matrix concentration bounds are key tools for analyzing randomized sparsification algorithms.
\begin{theorem}[Matrix Bernstein, \cite{Tropp15}] \label{thm:bernstein}
    Let $\MM_1, \ldots, \MM_m \in \R^{n_1 \times n_2}$ be independent
    random matrices that satisfy for any $i$,
    $\E \MM_i = 0$ and 
    $\normsop{ \MM_i } \leq R$.
    Let the matrix variance be $\sigma^2 = 
    \max \Brace{ \norm{ \sum_{i=1}^m \E \MM_i^\top \MM_i }, 
    \norm{ \sum_{i=1}^m\E \MM_i \MM_i^\top } }$.
    Then, for all $\epsilon > 0$,
    \[
        \Pr\left( \normop{ \sum_{i=1}^m \MM_i } \geq \epsilon \right) 
        \leq (n_1 + n_2) \cdot
        \exp\left( \frac{-\epsilon^2/2}{\sigma^2+R\epsilon/3} \right).
    \]
\end{theorem}

\paragraph{Graphs}
We denote undirected weighted graphs without an arrow and directed weighted
graphs with an arrow, i.e., $G = (V, E, \ww)$ is an undirected graph with
vertices $V$, edges $E$, and weights $\ww \in \R_{\ge 0}^E$, and $\vec{G}$ is a
directed graph.
We refer to the vertex set and edge set of a graph $G$ (resp.\ $\vec{G}$) by $V(G)$ and $E(G)$ (resp.\ $V(\vec{G})$ and $E(\vec{G})$).
We associate an undirected edge $e$ incident to $u$ and $v$ with $(u, v)$ and
$(v, u)$ interchangeably.
For a directed graph $\vG$, we associate a directed edge $e \in E(\vG)$ from
$u$ to $v$ with the tuple $(u,v)$. We use $h(e)=u$ for the head (source) and
$t(e)=v$ for the tail (target) of a directed edge $e=(u,v)$.
\footnote{Our definition of head and tail is different from the convention.}
Throughout, we assume that the input Eulerian graph $\vG$ is strongly
connected;
otherwise we apply our results to each strongly connected component
separately.

We say $H$ is a subgraph of $G$ if the edges and vertices of $H$ are subsets of
the edges and vertices of $G$ (with the same weights), denoting $H = G_{F}$ if
$E(H) = F$. %
Similarly, we say $\vH$ is a subgraph of $\vG$ if its edges and vertices are
subsets of those of $\vG$ with the same weights, and write $\vH=\vG_F$ if
$E(\vH)=F$. We let $\rev(\vG)$ denote the directed graph with all edge
orientations reversed from $\vG$, and $\und(\vG)$ the undirected graph
corresponding to the union of $\vG$ and $\rev(\vG)$.
For $U \subseteq V$, we let $G[U]$ denote the induced subgraph of $G$ on $U$
(i.e., keeping all of the edges within $U$).
When $V$ is a set of vertices, we say $\{V_i\}_{i \in [I]}$ is a partition of
$V$ if $\bigcup_{i \in [I]} V_i = V$, and all $V_i$ are disjoint.
We say $\{G_j\}_{j \in [J]}$ is a family of edge-disjoint subgraphs of $G = (V,
E, \ww)$ if all $E(G_j)$ are disjoint, and for all $j \in [J]$, $V(G_j)
\subseteq V$, $E(G_j) \subseteq E$, and every edge weight in $G_j$ is the same
as its weight in $G$.

\paragraph{Cut, conductance and expanders}
Given an undirected graph $G = (V,E,\ww)$, for a subset $S \subseteq V$ of
vertices, the volume of $S$ is defined as $\vol_G(S) \defeq \sum_{v \in S}
\sum_{e \in E(G) : e \ni v} \ww(e)$.
For another subset $T \subseteq V$ disjoint from $S$, we let $E(S,T)$ be the set
of edges incident to both $S$ and $T$.
We denote by $\ww(S,T) \defeq \sum_{e \in E(S,T)} \ww(e)$ the total weight of
these edges.
We say that a subgraph $C$, identified with its edge set, is a cut of
$G$ if there exists some subset $S \subseteq V$ satisfying $S,V \setminus S \ne
\emptyset$ such that $E(C) = E(S,V\setminus S)$.

We say that the conductance of subset $S$ in $G$ is
\[
    \phi_{G}(S) = \frac{\ww_G(S,V\setminus S)}{\min\Brace{\vol(S),\vol(V
    \setminus S)}}.
\]
The conductance of an undirected graph $G$, denoted by $\phi(G)$, is the minimum
conductance $\phi_{G}(S)$ of any cut $(S,V\setminus S)$.
We say that an undirected graph $G$ is a $\phi$-expander if $\phi \le \phi(G)$.

We state Cheeger's inequality, which gives a spectral property of expanders.
\begin{lemma}[Cheeger's inequality]
  \label{lem:cheeger}
If $G$ is a $\phi$-expander with Laplacian $\LL_G$ and degrees $\DD_G$, then
\[
    \frac{1}{2} \lambda_2\Par{\DD_G^{\frac \dagger 2} \LL_G \DD_G^{\frac \dagger 2}}
    \le
    \phi(G) \le \sqrt{2\lambda_2\Par{\DD_G^{\frac \dagger 2} \LL_G \DD_G^{\frac \dagger 2}}}.
\]
\end{lemma}

\paragraph{Regularized degrees and volumes}
For $v\in V$,
the weighted degree of $v$ is $\deg_G(v)\defeq\sum_{e\ni v}\ww_e$,
so that $\vol_G(S)=\sum_{v\in S}\deg_G(v)$,
and $\DD_G$ is the diagonal matrix of the degrees.
For a regularization parameter $\beta>0$,
we define the $\beta$-regularized degrees and volumes
\[
    \deg_{\beta}(v) \defeq \deg_{G}(v) + \beta, \quad
    \vol_\beta(S) \defeq \sum_{v \in S} \deg_\beta(v) = \sum_{v \in S}
    \deg_{G}(v) + \beta|S|.
\]
Both are always measured in the input graph $G$,
also when an algorithm works on a subgraph of $G$.
Spectral statements,
in particular \Cref{lem:cheeger},
hold with $\DD_\beta$ and $\phi_\beta$ in place of $\DD_G$ and $\phi$:
adding a self-loop of weight $\beta$ at every vertex changes the degrees
but neither the Laplacian nor the cuts.

\paragraph{Graph matrices}
For a graph with edges $E$ and vertices $V$, we let $\BB \in \{-1, 0, 1\}^{E
\times V}$ be its edge-vertex incidence (or transfer) matrix, so that when $\vG$ is directed
and $e = (u, v)$, $\BB_{e:}$ is $2$-sparse with $\BB_{eu} = 1$, $\BB_{ev} = -1$
(for undirected graphs, we fix an arbitrary consistent orientation).
For $u, v \in V$, we define $\bb_{(u, v)} \defeq \ee_u - \ee_v$.
When $\BB$ is the incidence matrix associated with graph $G=(V,E,\ww)$
(resp.\ $\vG$), we say $\xx$ is a circulation in $G$ (resp.\ $\vG$) if
$\BB^\top\xx=\vzero_V$; when the graph is clear, we simply say $\xx$ is a
circulation. We let $\HH,\TT\in\{0,1\}^{E\times V}$ indicate the heads and
tails of each edge. Thus, each has one nonzero entry per row indicating the
source or destination vertex, respectively, and $\BB=\HH-\TT$.
When clear from context that $\ww$ are edge weights, we let $\WW \defeq
\diag{\ww}$.
For undirected $G = (V, E, \ww)$ with transfer matrix $\BB$, the Laplacian
 matrix of $G$ is $\LL \defeq \BB^\top \WW \BB$.
For directed $\vG=(V,E,\ww)$, its directed Laplacian is
$\vLL\defeq\BB^\top\WW\HH$.
To disambiguate, we use $\LL_G$, $\BB_G$, etc.\ to denote
matrices associated with a graph $G$ when convenient.

Every undirected Laplacian $\LL$ satisfies $\LL \vone_V = \vzero_V$.
Also, $\vLL^\top\vone_V=\vzero_V$ for every directed Laplacian $\vLL$. If
$\vG$ is Eulerian, then $\vLL\vone_V=\vzero_V$ and $\ww$ is a circulation in
$\vG$, i.e., $\BB^\top\ww=\vzero_V$. For $G\defeq\und(\vG)$, we have
$\LL_G=\BB^\top\WW\BB$ and
$\vLL_{\rev(\vG)}=-\BB^\top\WW\TT$.

We let $\PPi_V$ denote the Laplacian of the unweighted complete graph on $V$,
i.e., $\PPi_V \defeq \II_V - \frac 1 {|V|} \vone_V\vone_V^\top$.
Note that $\PPi_V$ is the orthogonal projection on the subspace spanned by
the vector that is $1$ in the coordinates of $V$ and $0$ elsewhere.

\begin{fact}\label{fact:opnorm_precondition}
Suppose $G, H$ are connected graphs on the same vertex set $V$, and
\[
    \normsop{\LL_{G}^{\dagger/ 2}\Par{\LL_G - \LL_H}\LL_{G}^{\dagger/ 2}} \le \eps.
\]
Then for any $\MM \in \R^{V \times V}$, we have
\[
    \normsop{\LL_{G}^{\dagger/ 2} \MM \LL_{G}^{\dagger/ 2}} \le (1 + \eps) \normsop{\LL_{H}^{\dagger/ 2} \MM \LL_{H}^{\dagger/ 2}}.
\]
\end{fact}

\begin{fact} \label{fact:dirclose_undirclose}
Suppose $\vG=(V,E,\ww_{\vG}), \vH=(V,F,\ww_{\vH})$ share the same vertex set and $G \defeq \und(\vG)$,
$H \defeq \und(\vH)$.
If $\BB_{\vG}^\top \ww_{\vG} = \BB_{\vH}^\top \ww_{\vH}$, then
$\normsop{\LL_{G}^{\frac \dagger 2}(\LL_G - \LL_H)\LL_{G}^{\frac \dagger 2}} \le 2 \normsop{\LL_{G}^{\frac \dagger 2} (\vLL_{\vG} - \vLL_{\vH})\LL_{G}^{\frac \dagger 2}}$.
\end{fact}

\paragraph{Effective resistance}
For an undirected graph $G$, recall that the effective resistance (ER) of $u, v
\in V$ is $\ER_G(u, v) \defeq \bb_{(u, v)}^\top \LL_G^\dagger \bb_{(u, v)}$.
We also define $\ER_G(e)$ for $e = (u, v) \in E$ by $\ER_G(e) \defeq \ER_G(u, v)$. 
It is well known that ER is a metric on graphs.

\begin{definition}[Weak ER partitioning]\label{def:wer_partition}
We call $\{G_i\}_{i \in [I]}$ a \emph{$(\rho, r, J)$-weak effective resistance
(ER) partitioning} if $\{G_i\}_{i \in [I]}$ are edge-disjoint subgraphs of $G =
(V, E, \ww)$, and the following hold.
\begin{enumerate}
    \item \label{item:weakerpar:weight} \emph{Bounded weight ratio}: For all $i \in [I]$,
    $\frac{\max_{e \in E(G_i)}\ww_e}{\min_{e \in E(G_i)}\ww_e} \le r$.
    \item \label{item:weakerpar:diameter} \emph{Weak effective resistance diameter}: For all $i \in [I]$,
    \[
        \Par{\max_{e \in E(G_i)}\ww_e} \cdot \Par{\max_{u, v \in V(G_i)} \ER_G(u, v)} \le \rho.
    \]
    \item \label{item:weakerpar:cut} \emph{Edges cut}: $|E(G) \setminus ( \bigcup_{i \in [I]} E(G_i) )| \leq \frac m 2$.
    \item \label{item:weakerpar:vertex} \emph{Vertex coverage}: Every vertex $v \in V(G)$ appears in at most $J$ of the subgraphs.
\end{enumerate}
\end{definition}

Given a graph $G$, we let $\diam_{\ER}(G) = \max_{u,v \in V(G)} \ER_G(u,v)$.
We define the strong effective resistance clustering of a graph by a vertex
partitioning of the following form.
\begin{definition}[Strong ER clustering]\label{def:ser_cluster}
We call $\{U_i\}_{i \in [I]}$ a $(\rho,\gamma)$-strong effective resistance
clustering if $\{U_i\}_{i \in [I]}$ are disjoint and the following hold.
\begin{enumerate}
    \item \label{item:er:clus:diameter} \emph{Strong effective
        resistance diameter}: For all $i \in [I]$, $\diam_{\ER}(G[U_i]) \le \rho$.
    \item \label{item:er:clus:cut} \emph{Edge weights cut}: $\ww(E(G) \setminus
        ( \bigcup_{i \in [I]} E(G[U_i]) )) \leq \frac{\ww(E)}{\gamma}$, for $\gamma >
        1$.
\end{enumerate}

\end{definition}

\paragraph{Laplacian linear system solvers}
For solving a linear system of equations $\MM\xx = \bb$, it is important to pick
a useful notion of approximation.
For a linear system with a positive semidefinite matrix $\MM$, a notion of
approximate solution to $\MM\xx = \bb$ is sometimes defined with respect
to the induced norm $\MM$.
We say that $\txx$ is an $\eps$-approximate solution to the system $\MM\xx =
\bb$ if
\[
\norm{\txx - \MM^\dag\bb}_{\MM} \leq \eps \norm{\MM^\dag\bb}_{\MM}.
\]

In the sequential setting, the state-of-the-art Laplacian solver is given in the
work of Jambulapati and Sidford \cite{JambulapatiS21}.
\begin{proposition}[Theorem 1.6, \cite{JambulapatiS21}]\label{prop:js21}
	Let $\LL_G$ be the Laplacian of $G = (V, E, \ww)$. 
    There is an algorithm which takes $\LL_G$,
    $\bb \in \R^V$, and $\delta, \xi
    \in (0, 1)$, and outputs $\xx$ such that with probability $\ge 1 - \delta$,
    $\xx$ is an $\xi$-approximate solution to $\LL_G \xx = \bb$ %
	in time $\Ob(|E| \cdot \log \frac{1}{\delta\xi})$. 
    Moreover, the algorithm returns $\xx = \MM \bb$ where $\MM$ is a random
    linear operator constructed independently of $\bb$,
    such that the above
    guarantee holds with $1 - \delta$ for all $\bb$.
\end{proposition}

\paragraph{Matrix partial colouring}
We use the matrix small ball theorem from \cite[Theorem~1.4]{AkbasS26} to derive a nearly optimal
matrix partial colouring lemma.

\begin{proposition}[\cite{AkbasS26}, Theorem~1.4 with $d=n$] \label{prop:as_measure}
There is a constant $\cas > 0$ such that
for any $\{ \AA_i \}_{i \in [m]} \subset
\Sym^n$ satisfying $\sum_{i=1}^m \AA_i^2 \pleq \sigma^2 \II$, the set
\[
\gK \defeq \Brace{ \xx \in \R^m \Bigg| \norm{\sum_{i=1}^m \xx_i \AA_i } \le 4 \sigma }
\]
satisfies $\gamma_{m}(\gK) \ge \exp(-\cas n)$.
\end{proposition}

Roughly speaking,
\Cref{prop:as_measure} shows that the convex body of signings $\xx$ with a
small operator norm of $\sum_i \xx_i \AA_i$ has large Gaussian measure.
The following proposition then produces a ``partially coloured'' point of
$[-1,1]^m$ inside this body with many tight coordinates $|\xx_i| = 1$.
We use a variant of \cite[Theorem~6]{ReisR23} from \cite{JambulapatiSSTZ25}
that only requires a Gaussian measure lower bound on the body restricted to
the subspace $\gS$.

\begin{proposition}[\cite{ReisR23,JambulapatiSSTZ25}] \label{prop:partialcolour_variance}
Let $\ctight \in (0, \frac 1 2)$ be a constant,
let $\gS \subseteq \R^m$ be a subspace
with $\dim(\gS) \ge 2\ctight m$, and let $\gK \subseteq \R^m$ be symmetric and
convex.
Suppose $\gamma_{\gS}(\gK) \ge \exp(-Cm)$ for a constant $C$. 
There is $\cset > 0$ depending only on $\ctight, C$ such that if
$\gg \sim \Nor(\vzero_m, \II_m)$, and 
\[\xx \defeq \arg\min_{\xx \in \cset \gK \cap [-1,1]^m \cap \gS} \|\xx - \gg\|_2,\]
then $|\{i \in [m] \mid |\xx_i| = 1\}| \ge \ctight m$
with probability $1 - \exp(-\Omega(m))$.
\end{proposition}

%% file: partition.tex
\section{Nested Effective Resistance Partitioning}\label{sec:partition}

In this section, we define nested ER partitioning and show that every
weighted graph has one of quality $O(n/m)$.
We first state two decomposition results.
The first is a strong ER clustering whose diameter depends nearly linearly on
the fraction of edges cut, improving the results by \cite{AlevALG18}.
\begin{theorem}\label{thm:ser_clus_exist}
    There is an algorithm that, given any $G = (V,E,\ww)$ with $n = |V|$
    and $\gamma\ge100$,
    computes a $(\rho,\gamma)$-strong ER clustering, where 
    \[
        \rho = O\Par{\frac{n}{\ww(E)} \gamma \log^2 \gamma}.
    \]
\end{theorem}

The second is the one-level partitioning step of an unweighted graph behind
our nested ER partitioning algorithm.
Its cut size is measured against the increase of a potential of the
regularized volumes of the parts,
which lets us charge the cuts made at all weight scales to a single potential.
\begin{lemma} \label{lem:ner_cut}
    There is a polynomial time algorithm that, given any unweighted graph
    $G=(V,E)$ with $n = |V|$ and $m = |E|$
    and parameters $\beta>0$, $p \in
    (1/2,1)$ and $\eta \in (0,1)$, computes a partitioning $\{U_i\}_{i \in [I]}$
    of the vertices such that
    \begin{enumerate}
        \item ER diameter: $\diam_{\ER}(G[U_i]) \le O_{p,\eta}(1/\beta)$
        \item Cut size: 
        \[
            |E \setminus \bigcup_{i \in [I]} E(G[U_i])| \le 
            \eta \beta^{1-p} \Brack{\sum_{i \in [I]} (\beta|U_i| + \vol_G(U_i))^p
            - (\beta|V| + \vol(G))^p}
        \]
    \end{enumerate}
\end{lemma}

We prove \Cref{thm:ser_clus_exist} and \Cref{lem:ner_cut} in
\Cref{sec:ser_cluster} by the electrical level set argument.

Our definition of nested ER partitioning is a strictly stronger notion compared
to weak ER partitioning.
Having concrete certifications for each weak ER cluster allows one to describe
a good circulation subspace within the graph more discretely.
This benefit is particularly useful in designing a fast sparsification algorithm.
In particular, this allows us to get a $\log$-free edge congestion bound for the
random demands resulting from edge toggling.

\restatedefner*

\subsection{Existence of optimal nested ER partitioning}
\begin{algorithm2e}
    \caption{$\NERPalgo(G)$}
    \label{alg:nerp_exist}

    \DontPrintSemicolon

    $\beta \gets \frac{m}{n}$,\;
    Let $\hG = (V,E,\vone_E)$ be a unit weight copy of $G = (V,E,\ww)$\;
    Let $b_0 = \ww_{\min}$ and set $b_i = 2^i \cdot \ww_{\min}$ for $i \le
    \floor{\log_2 W} + 1 =: L$\;
    \For{$i = 0, \ldots, L-1$}{
        Compute a vertex partition $\{U_j\}_j$ of $\hG$ with
        $p=\frac{3}{4},\eta=\frac{1}{20},\beta = \frac{m}{n}$ using
        \Cref{lem:ner_cut}\;
        Remove every edge of $\hG$ not contained in any $\hG[U_j]$ from
        $\hG$\;
        For each $U_j$, let $F_{U_j} = \{e \in E(G[U_j]) : b_i \le \ww_e <
        2b_i\}$ and insert $(U_j,F_{U_j},b_i)$ into the nested ER partitioning\;
        Remove each $F_{U_j}$ from $\hG$\;
    }
\end{algorithm2e}

Algorithm~\ref{alg:nerp_exist} processes the dyadic weight buckets from the
lightest to the heaviest,
and in each round applies \Cref{lem:ner_cut} to the remaining unit weight copy of the
edges.
We now state and analyze its guarantee.
\begin{proposition}\label{prop:nest_er_exist}
    There is an algorithm that, given any weighted graph $G=(V,E,\ww)$ with $n =
    |V|, m=|E|$, computes in polynomial time a $\cner \cdot \frac n m$-nested ER
    partitioning for a universal constant $\cner$.
\end{proposition}
\begin{proof}
    We prove the resulting partitioning $\{K_i,F_i,b_i\}_{i \in [I]}$
    is a $\rho$-nested ER partitioning.

    By our algorithm, it is clear that each weight bucket lower bound is of the
    form $b_i = 2^j \cdot \ww_{\min}$.
    Since each time the edges $F_i$ are removed from the graph $\hG$,
    we also get that the
    $F_i$'s are disjoint and that each edge $f \in F_i$ has weight $\ww_f \in
    [b_i, 2b_i)$.

    At iteration $j$, since all remaining edges in the weight bucket of
    $[2^{j-1}\ww_{\min},2^j\ww_{\min})$ are removed,
    the remaining
    graph $\hG_j$ must satisfy that $\ww_e \ge 2^j \ww_{\min}$ for all $e \in
    E(\hG_j)$.
    Thus, we get $\ww_e \ge b_i$ for each $e \in E_i$ as required.

    \Cref{lem:ner_cut} also gives that for $i \in I_j$,
    the subgraphs $K_i$ are vertex disjoint.
    For the nesting,
    let $i \in I_j$ and $i' \in I_{j'}$ with $j < j'$ and $E_i \cap E_{i'} \ne
    \emptyset$.
    Since the edges crossing the partition of iteration $j$ are removed from
    $\hG$,
    every edge of $K_{i'}$ lies inside some part $U$ of iteration $j$,
    and $\hK_{i'}$ is connected as $\diam_{\ER}(\hK_{i'}) \le \rho$,
    so $K_{i'}$ lies inside the part $U$ with $K_i = \hG[U]$ at iteration $j$,
    and $E_{i'} \subseteq E_i$ as every edge of $K_{i'}$ is still present at
    iteration $j$.

    Consider the ER diameter of $\hK_i$'s.
    Given constant $p,\eta$, we get by \Cref{lem:ner_cut} that the ER diameter
    of any $\hK_i$ is at most
    \[
        \diam_{\ER}(\hK_i) \le O(1/\beta) = O\Par{\frac n m}.
    \]

    We now bound the total cut size.
    Note that all non-cut edges must be included in $\bigcup_i F_i$.
    More generally, after iteration $j$ of the algorithm,
    the remaining graph
    $\hG_j$ satisfies that $E(\hG_j) \cup \bigcup_{i \in I_{j-1}} F_i =
    E(\hG_{j-1})$ for the $F_i$'s returned in iteration $j$.
    Let $\{V_{j,k}\}_k$ be a vertex partition that corresponds to the components of
    $\hG_j$.

    In light of the cut size in \Cref{lem:ner_cut},
    we define the potential on a
    partitioning of the vertices $\gP$ by 
    \[
        \Phi_{j}(\gP) = \beta^{1/4} \sum_{U_i \in \gP}
        \vol_\beta(U_i)^{3/4},
    \]
    where we used $p = \frac{3}{4} < 1$ which is taken as an arbitrary constant,
    and in $\Phi_j$ the regularized volume $\vol_\beta(U_i) = \beta|U_i| +
    \vol_{\hG_j}(U_i)$ is measured in the graph $\hG_j$ after iteration $j$,
    which is the volume that \Cref{lem:ner_cut} refers to when applied in
    iteration $j+1$.

    Let $\hG'_j$ be the graph after cutting edges given by \Cref{lem:ner_cut} in
    iteration $j$ and before $\{F_i\}_{i \in I_{j-1}}$ are removed from the
    graph.
    Since the vertex partitioning $\gP_j$ by $\hG_j$ is a refinement of
    $\gP_j'$, the partitioning by $\hG'_j$,
    the condition that $p < 1$ gives
    \[
        \Phi_{j-1}(\gP_{\hG_j}) \ge \Phi_{j-1}(\gP_{\hG'_j}),
    \]
    which is potential growth, but without additional cut edges.
    By \Cref{lem:ner_cut}, the edge cut going from $\hG_{j-1}$ to $\hG'_j$ has
    size bounded by
    \[
        c_j \defeq |E(\hG_{j-1})| - |E(\hG_j')| \le \eta \cdot (\Phi_{j-1}(\gP_j') -
        \Phi_{j-1}(\gP_{j-1})).
    \]
    Note that when deriving the potential changes above, we apply
    \Cref{lem:ner_cut} to each of the components in $\hG_{j-1}$.
    Removing the $c_j$ cut edges and the sets $F_i$ of iteration $j$,
    of total size $f_j$,
    from $\hG_{j-1}$ lowers the volumes of the parts of $\gP_j$ by $2(c_j +
    f_j)$ in total.
    Since $x^{3/4} - (x')^{3/4} \le \frac{3}{4}(x - x')(x')^{-1/4}$ for $0 <
    x' \le x$ and $\vol_\beta(U_i) \ge \beta$,
    \[
        \Phi_{j-1}(\gP_j) - \Phi_j(\gP_j)
        \le \beta^{1/4} \cdot \frac{3}{4} \beta^{-1/4} \cdot 2(c_j + f_j)
        = \frac{3}{2}(c_j + f_j).
    \]
    Thus, the total edge cut $C \defeq \sum_j c_j$ is at most
    \[
        \eta \cdot (\Phi_{J}(\gP_J) - \Phi_{0}(\gP_0))
        + \frac{3}{2} \eta \sum_j (c_j + f_j)
        \le \eta \cdot \Phi_{J}(\gP_J) + \frac{3}{2} \eta (C + m),
    \]
    where $\sum_j f_j \le m$ since the $F_i$ are disjoint.
    It suffices to give an upper bound on $\Phi$ over all vertex partitions.
    This is simply given by 
    \[
        \max_{\gP} \Phi_{J}(\gP) \le \beta^{1/4} \sum_{v \in V} (\beta +
        \deg_G(v))^{3/4}
        \le \beta^{1/4} n^{1/4} \Par{\sum_{v \in V} (\beta + \deg_G(v))}^{3/4}
        = m^{1/4} (3m)^{3/4} \le 3m
    \]
    for $\beta = \frac{m}{n}$, by H\"older's inequality.
    Given that $\eta = \frac{1}{20}$, the total number of edges cut by the
    algorithm is $C \le \frac{1}{20}(\frac{9}{2} m + \frac{3}{2} C)$,
    so $C \le \frac{0.225}{0.925} m \le$ $\frac{1}{2}m$, giving that $|\bigcup_i F_i| \ge \frac{1}{2}m$
    as required.
\end{proof}

\subsection{Properties of nested ER partitioning}

We give a few useful properties of nested ER partitioning in this subsection.
In the following lemma, we show that the edge overlap from weight buckets with
small edge weight stays bounded.

\begin{lemma} \label{lem:ner_weight}
    For a nested ER partitioning $\{K_i, F_i, b_i\}_{i \in [I]}$ of $G$, the
    edge weight satisfies that for any $e \in E$,
    \begin{equation} \label{eq:ner_w}
        \sum_{i: e \in E_i} b_i \le 2 \ww_e, \quad
        \sum_{i: e \in E_i} b_i^2  \le \frac{4}{3}\ww_e^2.
    \end{equation}
\end{lemma}
\begin{proof}
For simplicity, assume w.l.o.g. $\ww_{\min} = 1$.
Suppose $\ww_e \in [2^k, 2^{k+1})$.
Then, by the disjointness of $K_i$'s at each weight bucket $[2^j, 2^{j+1})$, we
have that for each $j \le k$, there is at most one $i \in I_j$ such that $e \in
E_i$.
Thus, we obtain the first inequality
\[
    \sum_{i: e \in E_i} b_i \le \sum_{j = 0}^k 2^j \le 2^{k+1} \le 2\ww_e.
\]
By the same argument, the second inequality follows by
\[
    \sum_{i : e \in E_i} b_i^2 \le \sum_{j = 0}^k 2^{2j} \le \frac{4}{3} \cdot
    2^{2k} \le \frac{4}{3} \ww_e^2.
\]
\end{proof}

The next lemma shows that the edges owned by each $K_i$ indeed have small
weighted ER diameter,
both inside $K_i$ and in the whole graph $G$;
the second bound is the weak ER guarantee of \cite{JambulapatiSSTZ25}.
\begin{lemma} \label{lem:ner_diam}
    For a $\rho$-nested ER partitioning $\{K_i, F_i, b_i\}_{i \in [I]}$ of $G$,
    it satisfies that
    \begin{equation} \label{eq:ner_diam}
        \max_{f \in F_i} \ww_f \cdot \diam_{\ER}(K_i) \le 
        2\rho.
    \end{equation}
    In particular, this implies that for each connected component $C_j$ of $G[F_i]$,
    \begin{equation} \label{eq:ner_diam_weak}
        \max_{f \in E(C_j)} \ww_f \cdot \max_{u,v\in C_j} \ER_{G}(u,v) \le 2\rho.
    \end{equation}
\end{lemma}
\begin{proof}
    Since each edge in $K_i$ has weight at least $b_i$,
    by monotonicity of
    effective resistance on edge weight, it satisfies that $\diam_{ER}(K_i) \le
    \rho b_i^{-1}$.
    Since each $\ww_f < 2 b_i$ for each $f \in F_i$,
    the first inequality
    \eqref{eq:ner_diam} follows.

    For the second, it follows directly by the observation that $\ER_{K_i}(u,v)
    \ge \ER_G(u,v)$ for any pair of vertices in $K_i$.
\end{proof}

As a corollary, we prove the conjectured asymptotically optimal weak effective
resistance partitioning from \cite{JambulapatiSSTZ25}.
We remark that, with a slight modification to the framework of
\cite{JambulapatiSSTZ25}, the optimal matrix discrepancy result of \cite{AkbasS26}
and this corollary suffice to give Eulerian sparsifiers of linear size.
\begin{corollary} \label{cor:weak_er_partition}
There is a polynomial time algorithm that, given a graph $G$ with bounded edge
weight ratio $W$, computes a $(O(\frac{n}{m}), 2, O(\log W))$-weak ER
partitioning of a graph $G$.
\end{corollary}
\begin{proof}
    Let $\{K_i, F_i, b_i\}_{i \in [I]}$ be a $O(n/m)$-nested ER partition
    computed in polynomial time by Algorithm~\ref{alg:nerp_exist} guaranteed by
    \Cref{prop:nest_er_exist}.
    For each $F_i$, let $C_{i,j}$ be its connected components on the induced
    subgraph $G[F_i]$.
    Then, each $C_{i,j}$ satisfies by \eqref{eq:ner_diam_weak}
    \[
        \max_{f \in E(C_{i,j})} \ww_f \cdot \max_{u,v\in C_{i,j}} \ER_{G}(u,v) \le
        O(n/m).
    \]
    For a fixed $i$, $C_{i,j}$'s are disjoint by construction.
    Furthermore, since $F_i$'s are disjoint,
    we have that all $C_{i,j}$'s are
    edge disjoint as required.
    It remains to prove the vertex overlap bound.
    Since the nested ER partitioning uses dyadic buckets,
    each $C_{i,j}$ must
    belong entirely in a single bucket.
    By disjointness, we also have that a vertex can be covered at most once in each
    bucket.
    Thus, over $O(\log W)$ buckets, a vertex can ever be covered $O(\log W)$
    many times.
    This completes the proof.
\end{proof}

%% file: existence.tex
\section{Eulerian Sparsifiers of Linear Size}
\label{sec:existence}

In this section, we prove the existence of Eulerian sparsifiers of linear size
using the latest asymptotically optimal matrix discrepancy results of
\cite{AkbasS26} with our nested ER partitioning from \Cref{sec:partition}.
Our approach follows the recursive half-sparsification framework developed in
\cite{SachdevaTZ24,JambulapatiSSTZ25}.

\input{variance.tex}

\subsection{Eulerian sparsification via partial colouring}

Our algorithm follows a half-sparsification framework similar to the one used
in \cite{ChuGPSSW18,SachdevaTZ24,JambulapatiSSTZ25}.
In particular, it closely resembles the algorithm of \cite{JambulapatiSSTZ25}, which uses
partial colouring from a subspace.

In \ESO (Algorithm~\ref{alg:eps}), we give a simple half-sparsification step
that reduces the number of edges in the graph by a constant factor while
ensuring that the spectral error incurred by this step scales as
$\sqrt{\frac{n}{m}}$, given an $O(n/m)$-nested ER partitioning.
\Cref{lem:eps} gives the formal guarantees.
We remark in particular that, since the quality of our nested ER partitioning
does not depend on the edge weight ratio,
our algorithm allows us to use the
subspace $\gS$ from \Cref{lem:ner_subspace} freely without additional edge weight
rounding through a spanning tree, as opposed to the algorithm given by
Jambulapati et al.~\cite{JambulapatiSSTZ25}.

\begin{algorithm2e}[ht!]
\caption{$\ESOalgo(\{K_i,F_i,b_i\}_{i \in [I]}, \vG, \eps)$}
\label{alg:eps}
\DontPrintSemicolon
\codeInput a simple $\vG = (V, E, \ww)$ and $\{K_i,F_i,b_i\}_{i \in [I]}$ is a
$\rho$-nested ER partitioning of $(V, \supp(\ww), \ww_{\supp(\ww)})$, $\eps \in (0, 1)$ \;\label{line:input_eps}
$\hm \gets \nnz(\ww)$, $\hE \gets \supp(\ww)$, $G \defeq \und(\vG)$, $n \gets |V|$ \;
\If{$\hm \ge \max\{64, 2\cner\} n$}{\label{line:ifdense}
Let $\gS$ be the subspace of \Cref{lem:ner_subspace}\;
$\xx \gets $ point in $[-1, 1]^{\hE} \cap \gS$ such that for universal constants
$\ceso$, $\ctight$,
\begin{equation}
\label{eq:eso_bounds}
\begin{gathered}
    \normop{\LL_{G}^{\frac \dagger 2}\Par{\sum_{e \in \hE} \xx_e \ww_e \bb_e \ee_{h(e)}^\top } \LL_{G}^{\frac \dagger 2}} \le \ceso \rho^{\frac 1 2},\\
\Abs{\Brace{e \in \hE \mid \xx_e = -1}} \ge \ctight \hm
\end{gathered}
\end{equation}\;
\label{line:xexist}
\Comment*{The existence of $\xx$, $\ceso$, and $\ctight$ follows from
\Cref{lem:mat_var_col_standard}, \Cref{prop:as_measure}, and \Cref{prop:partialcolour_variance}, see \Cref{lem:eps}.}
$\xx' \gets $ extension of $\xx$ to $\R^E$ with $\xx'_e = \xx_e$ if $e \in \hE$ and $\xx'_e = 0$ otherwise \;\label{line:xextend}
$\ww' \gets \ww \circ (\vone_E + \xx')$\;
}
\Else{
    $\ww' \gets \ww$\;
}
\Return{$\vG' \gets (V,E,\ww')$}\;
\end{algorithm2e}

\begin{lemma} \label{lem:eps}
Suppose that $\ESO$ (Algorithm~\ref{alg:eps}) is run on inputs as specified in
Line~\ref{line:input_eps}.
Then, it returns $\vG' = (V,E,\ww')$ satisfying the following properties, 
with high probability for some universal constants $\ceso,\ctight$.
\begin{enumerate}
\item $\BB_{\vG}^\top \ww' = \BB_{\vG}^\top \ww$.
    \label{item:eso_2}
\item $\nnz(\ww') \le \max((1-\ctight)\nnz(\ww), \max\{64, 2\cner\} n)$.
    \label{item:eso_3}
\item 
    \[ \normsop{\LL_G^{\dagger/ 2} \BB_{\vG}^\top (\WW' - \WW)\HH_{\vG} \LL_G^{\dagger/ 2}} \le 
            \ceso \rho^{\frac 1 2}.  
        \]
    \label{item:eso_4}
\end{enumerate}
Moreover, $\ESOalgo$ is implementable in $\poly(n, \log U)$ time.
\end{lemma}

\begin{proof}
If \Cref{line:ifdense} does not pass, then \Cref{item:eso_2,item:eso_3,item:eso_4}
trivially hold.
We then assume it does pass for the remainder of the proof,
i.e., $\hm \ge \max\{64, 2\cner\} n$.
We defer proving the existence of $\xx, \ceso, \ctight$ in \eqref{eq:eso_bounds} until the end.

Since $\gS \subset \ker(\BB^\top \WW)$ by \Cref{lem:ner_subspace},
the vector $\ww \circ \xx = \WW \xx$ is a circulation on $G$,
which implies
\Cref{item:eso_2}.
Since any $e \in \hE$ with $\xx_e = -1$ necessarily has $\ww_e (1+\xx_e) = 0$,
\Cref{item:eso_3} holds.
\Cref{item:eso_4} follows directly from the definitions of $\ww'$ and
\eqref{eq:eso_bounds}.

It remains to prove $\xx, \ceso, \ctight$ exist when \Cref{line:ifdense} passes.
For each $e \in \hE$, define $\AA_e \defeq \LL_G^{\dag/2} \ww_e
\bb_e \ee_{h(e)}^\top \LL_G^{\dag/2}$ and $\tAA_e$ as in the proof of
\Cref{lem:mat_var_col_standard},
so that $\tAA_e = \sum_{f \in \hE} [\PP_{\gS}]_{fe} \AA_f$ and
$\sum_{e \in \hE} \xx_e \tAA_e = \sum_{e \in \hE} \xx_e \AA_e$ for every $\xx
\in \gS$. %
The bound in \Cref{lem:mat_var_col_standard} under the condition that $\hm \ge
\max\{64, 2\cner\} n$ gives $\sigma^2 = 512\rho$ in \Cref{prop:as_measure}, where we overload 
\[
\tAA_e \gets \begin{pmatrix} & \tAA_e \\ \tAA_e^\top & \end{pmatrix} 
\]
in its use (padding with zeroes as necessary).
Correctness follows from the observations
\[
\begin{pmatrix} 
    & \AA \\ 
    \AA^\top & 
\end{pmatrix}^2 = 
\begin{pmatrix} \AA \AA^\top &  \\  
& \AA^\top \AA \end{pmatrix},\; 
\normop{\begin{pmatrix}
& \AA \\ 
\AA^\top & 
\end{pmatrix}} = \normop{\AA}. 
\]
This gives a Gaussian measure lower bound on $\tgK$ restricted to a subspace
$\gS$ as follows.
Let $\VV \in \R^{\hE \times d}$ have orthonormal columns spanning $\gS$,
where $d = \dim(\gS)$,
and let $\AA'_k \defeq \sum_{e \in \hE} \VV_{ek} \tAA_e$ for $k \in [d]$.
Since $\VV\VV^\top = \PP_{\gS}$ and $\PP_{\gS}^2 = \PP_{\gS}$,
we have $\sum_{k \in [d]} (\AA'_k)^2 = \sum_{e \in \hE} \tAA_e^2 \pleq 512\rho \cdot \II$. 
Thus, \Cref{prop:as_measure} applied to $\{\AA'_k\}_{k \in [d]}$ gives
$\gamma_d(\{\yy \in \R^d : \normop{\sum_k \yy_k \AA'_k} \le 4\sigma\}) \ge
\exp(-2\cas n)$.
For $\yy \in \R^d$ and $\xx = \VV\yy \in \gS$ we have $\sum_k \yy_k \AA'_k =
\sum_{e \in \hE} \xx_e \tAA_e = \sum_{e \in \hE} \xx_e \AA_e$,
and that $\gamma_{\gS}(\tgK) \ge \exp(-2\cas n) \ge \exp(-\frac{\cas}{32} \hm)$ by $\hm \ge 64n$.

The condition on \Cref{line:ifdense} also guarantees the subspace $\gS$ has
sufficient dimension $\dim(\gS) \ge \frac{1}{32}\hm$ to apply
\Cref{prop:partialcolour_variance} with $\ctight = \frac{1}{64}$ and
$C = \frac{\cas}{32}$.
Finally, \Cref{prop:partialcolour_variance} guarantees existence of $\xx,
\ctight, \ceso$ satisfying the guarantees in \eqref{eq:eso_bounds} (we may
negate $\xx$ if it has more $1$s than $-1$s,
and halve $\ctight$).

All steps are deterministic except for the use of
\Cref{prop:partialcolour_variance} in line~\ref{line:xexist}. 
This line succeeds with probability $\ge \half$ for a random draw.
Finally, we can boost this line to have high probability of success by running
$O(\log n)$ independent trials.
\end{proof}

\begin{algorithm2e}[t!]
\caption{$\ESalgo(\vG, \epsilon)$}
\label{alg:existsparse}
\DontPrintSemicolon
\codeInput Eulerian $\vG = (V, E, \ww)$, $\eps \in (0, 1)$\;
$n \gets |V|$, $m \gets |E|$\;
$t \gets 0$, $\vG_0 \gets \vG$\;
\While{$\nnz([\ww_t]) > \frac{2^{12} \ceso^2 \cner}{\ctight^2} \cdot n\eps^{-2} $}{\label{line:while_es_start}
    $G_t \gets \und(\vG_t)$\;
    $P \gets$ a $\cner \frac{n}{\nnz(\ww_t)}$-nested ER partitioning of
    $(V, \supp(\ww_t), [\ww_t]_{\supp(\ww_t)})$ using \Cref{prop:nest_er_exist}\;
    $\vG_{t+1} \defeq (V,E,\ww_{t+1}) \gets \ESOalgo(P,\vG_t,\eps)$\;
    $t \gets t+1$\;\label{line:while_es_end}
}
\Return{$\vH \gets (V,\supp(\ww_t),\ww_t)$}\;
\end{algorithm2e}

We are now ready to state and analyze $\ESalgo$ (Algorithm~\ref{alg:existsparse}),
our overall sparsification algorithm.
It calls $\ESOalgo$ repeatedly until at most $O(n\eps^{-2})$ edges remain.
Since the number of edges decreases geometrically,
the spectral errors of the rounds form a geometric series dominated by the
last round.
\begin{restatable}{theorem}{restateexistentialdetailed}\label{thm:existentialdetailed}
    Given Eulerian $\vec{G} = (V,E,\ww)$ with $|V| = n$,
    $|E| = m$, and $\eps \in (0,1)$, 
    \ES (Algorithm~\ref{alg:existsparse})
    returns Eulerian $\vec{H}$ such that $\vH$ is an $\eps$-approximate Eulerian
    sparsifier of $\vG$, and $|E(\vH)| = O(n\eps^{-2})$.
    \ES succeeds with high probability. %
\end{restatable}
\begin{proof}
Recall that we assume without loss of generality that $G$ is connected.
Throughout, condition on the event that all of the at most 
$R= \floor{\log_{1 - \ctight} \frac 1 n} + 1$
calls to \ESO succeed, which happens with high probability.
Under the given lower bound on $\nnz(\ww_t) \ge \frac{2^{12}\ceso^2 \cner}{\ctight^2} n \eps^{-2}$
in an iteration,
which is at least $\max\{64, 2\cner\} n$ as $\ctight \le \frac{1}{64}$ and
$\ceso \ge 1$ without loss of generality,
so that \Cref{line:ifdense} of $\ESO$ passes,
the sparsity progress guarantee in \Cref{item:eso_3} of
\Cref{lem:eps} shows that the number of edges in each iteration is decreasing by
at least a $1-\ctight$ factor until termination.
Since $m \le n^2$ and the algorithm terminates before reaching $n$ edges, $R$ is
a valid upper bound on the number of iterations.
This also gives the sparsity claim of the theorem.

Let $m_i \defeq \nnz(\ww_i)$.
For the spectral error bound, we show by induction that until the algorithm
terminates, the following conditions hold,
where we use $t$ to denote the number
of times the while loop runs in total:
\begin{enumerate}
    \item $\BB^\top \ww_i = \BB^\top \ww_0$ \label{item:es_2}
    \item for $C' = \ceso \sqrt{\cner}$,
    \[
    \normsop{\LL^{\frac{\dagger}{2}} \BB^\top(\WW_i - \WW_0) \HH \LL^{\frac{\dagger}{2}}} 
    \leq 
    2C' \sum_{j=0}^{i-1} \Par{\frac{n}{m_j}}^{1/2}
    \]
    \label{item:es_4}
\end{enumerate}
Note that both hold trivially for $i=0$. 
Suppose inductively all conditions above hold for all iterations $k \leq i < t$.
By our stopping condition, $n \le m_i \le (1-\ctight)^{i-1}m_0$
and hence $i \leq 1 + \frac{\log n}{-\log(1-\ctight)} \le R$.
\Cref{item:eso_2} of \Cref{lem:eps} then implies \Cref{item:es_2} is satisfied for iteration $i+1$.
We also have by \Cref{item:eso_4} of \Cref{lem:eps} that
\[
    \normop{\LL_{G_i}^{\frac \dagger 2} \BB^\top (\WW_{i+1} - \WW_i) \HH \LL_{G_i}^{\frac \dagger 2}}
    \leq
    C' \sqrt{\frac n m_i}
\]
where we define $\vG_i \defeq (V,E,\ww_i)$ and $G_i \defeq \und(\vG_i)$ for any
$0 \le i \le t$.
Note that $\vG_0 = (V,E,\ww_0) = \vG$ is the original input Eulerian graph.
Moreover, $\LL_{\vG_i} - \LL_{\vG_0} = \BB^\top (\WW_i - \WW_0) \HH$.
Then, by our stopping condition and \Cref{lem:eps},
\[
    2C' \sum_{j=0}^{i-1} \sqrt{\frac{n}{m_j}}
    \le 
    2C' \sum_{j = 0}^{i - 1} \Par{1 - \frac{\ctight}{2}}^{i - 1 - j}
    \cdot \sqrt{\frac{n}{m_{i-1}}}
    \le
    \frac{4C'}{\ctight} \sqrt{\frac{n}{m_{i-1}}} \le \frac{\eps}{8} \le
    \frac{1}{8}
\]
Then,
\Cref{fact:dirclose_undirclose} gives $\half \LL \preceq \LL_{G_i} \preceq \frac 3 2 \LL$. 
Hence, \Cref{fact:opnorm_precondition} implies that
\[
    \normop{\LL^{\frac \dagger 2} \BB^\top (\WW_{i+1} - \WW_i) \HH \LL^{\frac \dagger 2}}
    \leq
    2 \cdot \normop{\LL_{G_i}^{\frac \dagger 2} \BB^\top (\WW_{i+1} - \WW_i) \HH \LL_{G_i}^{\frac \dagger 2}}
    \leq
    2C' \sqrt{\frac{n}{m_i}}.
\]
This proves \Cref{item:es_4} in the inductive hypothesis,
as desired. 
Hence, after the $t^{\text{th}}$ loop,
\begin{equation}\label{eq:before_round_opnorm}
\normop{\LL^{\frac \dagger 2}\BB^\top\Par{\WW_t - \WW_0}\HH\LL^{\frac \dagger 2}} \le \eps.
\end{equation}
The sparsity bound follows by explicitly removing any $e \in E$ where $[\ww_t]_e
= 0$ from $\vH$.
\end{proof}

%% file: variance.tex
\subsection{Matrix variance from nested effective resistance partitioning}
\label{sec:variance}
In this subsection, we use an $O(n/m)$-nested ER partitioning of
$G = \und(\vG)$ to construct a subspace of dimension $\Omega(m)$ that lies within the
circulation subspace.
We show that the matrix variance on this subspace is $O(n/m)$.

\subsubsection{Circulation subspace from nested ER partitioning}
Given a subset of edges $F \subseteq E$, we define the circulation subspace by
\[
\gC(F) \defeq \{ \xx \in \R^E: \supp(\xx) \subseteq F, \BB^\top \xx = \vzero\}.
\]
Its orthogonal projection is
\[
\PP_F = \PP_{\gC(F)} = \II_F - \BB_F \LL_{\hG_F}^\dag \BB_F^\top,
\]
where $\hG_F \defeq (V,F)$ is the corresponding unweighted graph of
$F$.

For a $\rho$-nested ER partitioning $\{K_i,F_i,b_i\}_{i \in [I]}$,
we define for each
$i \in [I]$ the following orthogonal projection
\[
    \QQ_i = \PP_{E_i} - \PP_{E_i \setminus F_i}
\]
where we denote $E_i = E(K_i)$.
This projection $\QQ_i$ projects onto the circulations supported on
$E_i$ that are orthogonal to all circulations supported on $E_i\setminus F_i$.
We prove in \Cref{lem:proj_q} that these projections are orthogonal across $i
\in [I]$.
This allows us to combine them into a routing matrix whose
contributions to the variance can be bounded separately.

Note that for the existential result,
it suffices to use the weak ER guarantees of \Cref{cor:weak_er_partition} instead and repeat the same analysis from \cite{JambulapatiSSTZ25}\footnote{It requires a minor modification to the algorithm and its analysis of \cite{JambulapatiSSTZ25} to obtain sparsifiers of linear size.}.
We present a principled analysis using properties of nested ER partitions.
A similar analysis appears in the fast algorithm of \Cref{sec:fast}, where
demands are routed through each part.
We first verify the claimed properties of the $\QQ_i$.

\begin{lemma} \label{lem:proj_q}
    Let $\{K_i,F_i,b_i\}_{i \in [I]}$ be a $\rho$-nested ER partition of $G$.
    Then, each $\QQ_i$ is an orthogonal projection with $\im(\QQ_i) \subseteq
    \gC(E_i)$ and the
    projections are orthogonal to each other,
    i.e., for each $i \ne j \in [I]$, $\QQ_i \QQ_j
    = \vzero$.
    Moreover, for all $f \in F_i$, it satisfies that $[\QQ_i]_{ff} \ge 1 - \rho$.
\end{lemma}
\begin{proof}
    Since $E_i \setminus F_i \subseteq E_i$,
    we have $\QQ_i \pgeq \vzero$ and
    \[
        \QQ_i^2 = \PP_{E_i} - \PP_{E_i} \PP_{E_i \setminus F_i} - 
        \PP_{E_i \setminus F_i} \PP_{E_i} + \PP_{E_i \setminus F_i} 
        = \PP_{E_i} - 2\PP_{E_i \setminus F_i} + \PP_{E_i \setminus F_i}
        = \QQ_i,
    \]
    which implies that $\QQ_i$ is an orthogonal projection supported on $E_i$.

    Consider the orthogonality between the projections.
    If $K_i$ and $K_j$ are edge-disjoint,
    then $\QQ_i\QQ_j = 0$.
    Otherwise, suppose $b_i < b_j$, so that $E_j \subseteq E_i$ by
    \Cref{def:ner}.
    Since every $e \in E_j$ has $\ww_e \ge b_j \ge 2b_i$ and every $f
    \in F_i$ has $\ww_f < 2b_i$,
    we get $E_j \subseteq E_i \setminus F_i$.
    Since $E_i \setminus F_i \subseteq E_i$,
    it follows that $\gC(E_i) \supseteq
    \gC(E_i \setminus F_i) \supseteq \gC(E_j)$ and $\QQ_i = \QQ_i \PP_{E_i}$.
    Then, for any vector $\xx \in \im(\QQ_j)$,
    it follows that $\PP_{E_i} \xx = \xx = \PP_{E_i \setminus F_i} \xx$.
    Thus, $\QQ_i \xx = \vzero$ and $\QQ_i\QQ_j = \vzero$.
    If instead $b_j < b_i$,
    the same argument gives
    $\QQ_j\QQ_i = \vzero$ and taking a transpose gives the correct identity.
    
    For an edge $f \in F_i$, $\PP_{E_i \setminus F_i} \vone_f = 0$.
    Then,
    \[
        [\QQ_i]_{ff} = \vone_f^\top \PP_{E_i} \vone_f = 
        1 - \bb_f^\top \LL_{\hK_i}^\dag \bb_f = 1 - \ER_{\hK_i}(f) \ge 1 - \rho,
    \]
    where the last inequality follows from \Cref{def:ner}.
\end{proof}

We define the routing matrix by combining the $\QQ_i$ with the bucket
weights
\begin{equation}\label{eq:route_def}
    \RR \defeq \WW^{-1} \sum_{i \in [I]} b_i \QQ_i.
\end{equation}
Each summand projects onto a circulation on $K_i$ and then scales
the entry on each edge $e$ by $b_i/\ww_e$.
We show next that $\WW\xx$ is a circulation for every $\xx$ in the image of
$\RR$.
\begin{lemma} \label{lem:route_cir}
    For any $\xx \in \im \RR$, we have $\BB^\top \WW \xx = \vzero$.
\end{lemma}
\begin{proof}
    For each $\QQ_i$, \Cref{lem:proj_q} gives that $\BB^\top \yy = \vzero$ for
    all $\yy \in \im(\QQ_i)$.
    Then, for any $\xx \in \im(\RR)$, there exist vectors $\yy_i$ for $i \in [I]$
    such that $\xx = \sum_{i \in [I]} b_i \cdot \WW^{-1} \yy_i$.
    Then, 
    \[
        \BB^\top \WW \xx = \BB^\top \WW \sum_{i \in [I]} b_i \cdot \WW^{-1} \yy_i
        = \sum_{i \in [I]} b_i \BB^\top \yy_i = \vzero,
    \]
    which completes the proof.
\end{proof}

We show later that one can derive a sufficiently large subspace using $\RR$
where a partial colouring exists with small matrix discrepancy.
The following lemma gives the necessary ingredients:
$\RR$ has bounded operator norm,
and its trace is a constant fraction of $m$.
\begin{lemma} \label{lem:route_norm}
    For $\rho \le \frac{1}{2}$, the matrix $\RR$ of a $\rho$-nested ER
    partitioning satisfies
    \begin{equation} \label{eq:route}
        \RR\RR^\top = \WW^{-1} (\sum_{i \in [I]} b_i^2 \QQ_i) \WW^{-1} \pleq
        \frac{4}{3}\II, \quad 
        \tr(\RR) \ge \frac{m}{8}.
    \end{equation}
\end{lemma}
\begin{proof}
    For the first spectral inequality, we have
    \[
        \RR\RR^\top = \WW^{-1} \Par{\sum_{i \in [I]} b_i \QQ_i}^2 \WW^{-1}
        =
        \WW^{-1} (\sum_{i \in [I]} b_i^2 \QQ_i) \WW^{-1}
        \pleq
        \WW^{-1} (\sum_{i \in [I]} b_i^2 \II_{E_i}) \WW^{-1}
        \pleq
        \frac{4}{3} \II,
    \]
    where we used the orthogonality of $\QQ_i$'s by
    \Cref{lem:proj_q} in the second equality and
    \eqref{eq:ner_w} in the last inequality.

    For the trace bound,
    $\QQ_i \pgeq \vzero$ gives $[\QQ_i]_{ee} \ge 0$ for all $e \in E$,
    and each $f \in F_i$ has $[\QQ_i]_{ff} \ge 1 - \rho$ by \Cref{lem:proj_q}
    and $\ww_f < 2b_i$ by \Cref{def:ner}.
    Thus,
    \[
        \tr(\RR) = \sum_{e \in E} \frac{1}{\ww_e} \sum_{i : e \in E_i} b_i
        [\QQ_i]_{ee}
        \ge \sum_{i \in [I]} \sum_{f \in F_i} \frac{(1-\rho) b_i}{\ww_f}
        \ge \frac{1-\rho}{2} \Abs{\bigcup_{i \in [I]} F_i}
        \ge \frac{m}{8},
    \]
    where we used $|\bigcup_{i \in [I]} F_i| \ge \frac{1}{2} m$ from
    \Cref{def:ner} and $\rho \le \frac{1}{2}$.
\end{proof}

Bounded norm together with a large trace forces $\RR$ to have $\Omega(m)$
singular values of constant size.
The span of the corresponding singular vectors defines the subspace on which we
apply the partial colouring.
\begin{lemma} \label{lem:ner_subspace}
    Given a $\rho$-nested ER partitioning of $G$,
    where $\rho \le \frac{1}{2}$
    and $m \ge 64 n$, there is a subspace $\gS \subset \R^E$ such that
    \[
        \dim(\gS) \ge \frac{m}{32}, \quad \gS \subset \ker(\BB^\top \WW), \quad
        \PP_{\gS} \pleq 256 \cdot \RR\RR^\top    
    \]
\end{lemma}
\begin{proof}
    The proof follows similarly to \cite{BansalJM23,JambulapatiSSTZ25}.
    By \eqref{eq:route}, the matrix $\RR^\top\RR$ has at least $\frac{m}{32}$
    eigenvalues that are at least $\frac{1}{256}$ by Markov's inequality:
    the singular values $\sigma_k(\RR)$ satisfy $\sum_k \sigma_k(\RR) \ge
    \tr(\RR) \ge \frac{m}{8}$ and $\sigma_k(\RR) \le \frac{2}{\sqrt 3}$,
    so fewer than $\frac{m}{32}$ of them being at least $\frac{1}{16}$ would
    give $\sum_k \sigma_k(\RR) < \frac{m}{32} \cdot \frac{2}{\sqrt 3} +
    \frac{m}{16} < \frac{m}{8}$.
    Then, there is a matrix $\YY$ consisting of orthogonal eigenvectors such
    that $\YY^\top \RR^\top\RR \YY \pgeq \frac{1}{256} \YY^\top \YY \pgeq
    \vzero$ and $\rank(\YY) \ge \frac{m}{32}$.

    We define $\gS$ to be $\gS = \im(\RR\YY)$.
    Then, $\dim(\gS) = \rank(\YY) \ge \frac{m}{32}$ and
    \[
        \PP_\gS = \RR\YY(\YY^\top\RR^\top\RR\YY)^{-1}\YY^\top \RR^\top
        \pleq 256 \RR\YY(\YY^\top \YY)^{-1}\YY^\top \RR^\top
        \pleq 256 \RR\RR^\top.
    \]
    Since $\im(\RR) \subseteq \ker(\BB^\top \WW)$,
    $\gS \subseteq \ker(\BB^\top
    \WW)$ as well.
    This completes the proof.
\end{proof}

\subsubsection{Matrix variance bounds}

We derive matrix variance bounds here for Eulerian spectral
sparsification.
Before we do so, we recall a few useful linear algebraic facts from
\cite{JambulapatiSSTZ25}.

We use the following circulation identity to bound both matrix variance
terms.
\begin{lemma}[\cite{JambulapatiSSTZ25}] \label{lem:circeq}
Let $\BB = \HH - \TT$ be the edge-vertex incidence matrix of a graph,
let $\xx$ be a circulation in the graph (i.e.\ $\BB^\top \xx = \vzero$),
and let $\XX \defeq \diag{\xx}$. Then $\HH^\top \XX \HH = \TT^\top \XX\TT$ and $\BB^\top \XX \HH = -\TT^\top \XX \BB$.
\end{lemma}

We also use a helpful result which upper bounds matrix variances after a
projection operation by the corresponding variance before the projection.
Note that the statement is slightly more general than the one given in
\cite{JambulapatiSSTZ25}.
\begin{lemma} \label{lem:varianceproj}
    Let $\{\AA_i\}_{i \in [m]} \in \R^{n \times n}$ and let $\PP, \QQ \in \R^{m \times m}$ be matrices such that 
    $\PP\PP^\top \pleq \QQ\QQ^\top$.
    For each $i \in [m]$, let $\tAA_i \defeq \sum_{j \in [m]} \PP_{ji} \AA_j$ and $\Ahat_i \defeq \sum_{j \in [m]} \QQ_{ji} \AA_j$. Then, 
    \[
        \sum_{i \in [m]} \Atil_i \Atil_i^\top \preceq \sum_{i \in [m]} \Ahat_i \Ahat_i^\top.
    \] 
\end{lemma}
\begin{proof}
Throughout this proof, we denote the Kronecker product of matrices $\AA$ and $\BB$ by $\AA \otimes \BB$.  
Define the $n \times mn$ block-partitioned matrices
\[
\Acal \defeq \begin{pmatrix}
\AA_1 & \AA_2 & \cdots & \AA_m
\end{pmatrix},\; 
\widetilde{\Acal} \defeq \begin{pmatrix}
\Atil_1 & \Atil_2 & \cdots & \Atil_m
\end{pmatrix},\;
\widehat{\Acal} \defeq \begin{pmatrix}
\Ahat_1 & \Ahat_2 & \cdots & \Ahat_m
\end{pmatrix}.
\]
Since $\widetilde{\Acal} = \Acal(\PP \otimes \II_n)$ and $\widehat{\Acal} = \Acal(\QQ \otimes \II_n)$ it now suffices to prove $\widetilde{\Acal}\widetilde{\Acal}^\top \preceq \widehat{\Acal}\widehat{\Acal}^\top$. Note that
\[
(\PP\otimes \II_n)(\PP \otimes \II_n)^\top = \PP\PP^\top \otimes (\II_n)^2 =
\PP\PP^\top \otimes \II_n
\preceq
\QQ\QQ^\top \otimes \II_n = (\QQ \otimes \II_n)(\QQ \otimes \II_n)^\top,
\]
where we used $\PP\PP^\top \preceq \QQ\QQ^\top.$
Using the fact that $\AA \preceq \BB$ implies
$\CC \AA \CC^\top \preceq \CC \BB \CC^\top$ for any matrix $\CC$ of
compatible dimension, we get
\[
\widetilde{\Acal}\widetilde{\Acal}^\top = 
\Acal(\PP \otimes \II_n)(\PP \otimes \II_n)^\top\Acal^\top 
\preceq
\Acal( \QQ \otimes \II_n)( \QQ \otimes \II_n)^\top\Acal^\top 
= \widehat{\Acal}\widehat{\Acal}^\top.
\]
\end{proof}

We also show composition of matrix variance under projections onto orthogonal
subspaces.
\begin{lemma} \label{lem:varianceproj_sum}
    Let $\{\AA_i\}_{i \in [m]} \in \R^{n \times n}$ and let $\PP, \QQ \in \R^{m
    \times m}$ be orthogonal projection matrices such that $\PP\QQ = \vzero$.
    For each $i \in [m]$, let $\tAA_i \defeq \sum_{j \in [m]} \PP_{ji} \AA_j$
    and $\Ahat_i \defeq \sum_{j \in [m]} \QQ_{ji} \AA_j$.
    Then, for any $c_p,c_q \ge 0$,
    \[
        c_p^2 \sum_{i \in [m]} \Atil_i \Atil_i^\top + c_q^2 \sum_{i \in [m]}
        \Ahat_i \Ahat_i^\top
        =
        \sum_{i \in [m]} (c_p \Atil_i + c_q \Ahat_i) (c_p \Atil_i + c_q
        \Ahat_i)^\top.
    \] 
\end{lemma}
\begin{proof}
    Define $\Acal$, $\widetilde{\Acal}$ and $\widehat{\Acal}$ as in the proof
    of \Cref{lem:varianceproj}.
    Then, since $\PP\QQ = \vzero$,
    \[
        (\PP \otimes \II_n) (\QQ \otimes \II_n)
        = (\PP\QQ) \otimes \II_n = \vzero.
    \]
    We then get the desired equality from
    \[
        (c_p \widetilde{\Acal}+ c_q\widehat{\Acal}) 
        (c_p \widetilde{\Acal}+ c_q\widehat{\Acal})^\top
        =
        \Acal[(c_p \PP + c_q \QQ) \otimes \II_n]^2 \Acal^\top
        = \Acal [(c_p^2 \PP + c_q^2 \QQ) \otimes \II_n] \Acal^\top
        = c_p^2 \widetilde{\Acal}\widetilde{\Acal}^\top + 
        c_q^2 \widehat{\Acal}\widehat{\Acal}^\top.
    \]
\end{proof}
Applying \Cref{lem:varianceproj_sum} repeatedly,
the identity extends to any number of pairwise orthogonal projections.

We now combine \Cref{lem:circeq,lem:varianceproj,lem:varianceproj_sum} with the routing matrix $\RR$ to obtain the
matrix variance bound for standard Eulerian spectral sparsification.
The bound $O(\rho)$ uses the ER diameter bound for each unweighted subgraph
$\hK_i$ and the weight overlap bound of \Cref{lem:ner_weight}.

\begin{lemma} \label{lem:mat_var_standard}
    For $\vG=(V,E,\ww)$, let $\{K_i,F_i,b_i\}_{i \in [I]}$ be a $\rho$-nested ER
    partitioning of $G \defeq \und(\vG)$ for $\rho > 0$.
    Let $\RR$ be the corresponding routing matrix defined in
    \eqref{eq:route_def}.
    Define for all $e \in E$
    \[
        \tAA_e \defeq \LL_G^{\dag/2} \Par{\sum_{f \in E} [\RR]_{fe} \ww_f \bb_f
        \ee_{h(f)}^\top} \LL_G^{\dag/2}.
    \]
    Then,
    \[
        \sum_{e \in E} \tAA_e \tAA_e^\top 
        \pleq 2\rho \cdot \PPi_V,
        \sum_{e \in E} \tAA_e^\top \tAA_e \pleq 2\rho \cdot \PPi_V.
    \]
\end{lemma}
\begin{proof}%
    The orthogonality of the $\QQ_i$ in \Cref{lem:proj_q} gives
    \[
        \RR\RR^\top =
        \sum_{i \in [I]} b_i^2 \WW^{-1} \QQ_i \WW^{-1}.
    \]

    Then, in light of \Cref{lem:varianceproj_sum},
    we define the following
    matrices for each $i \in [I]$,
    \[
        \tAA_{i,e} \defeq \LL_G^{\dag/2} \Par{\sum_{f \in E_i} [\QQ_i]_{fe}
        \bb_f \ee_{h(f)}^\top} \LL_G^{\dag/2}.
    \]
    Note that for $e \notin E_i$, $\tAA_{i,e} = \vzero$.
    The following identities then follow from \Cref{lem:varianceproj_sum}
    \[
        \tAA_e = \sum_{i \in [I]} b_i \tAA_{i,e}, \quad
        \sum_{e \in E} \tAA_e \tAA_e^\top = \sum_{i \in [I]} b_i^2 \sum_{e \in
        E_i} \tAA_{i,e}\tAA_{i,e}^\top.
    \]
    It then suffices to bound each $\sum_{e \in E_i} \tAA_{i,e}
    \tAA_{i,e}^\top$.
    Let $\xx_e \defeq \QQ_i\vone_e$ and $\XX_e \defeq \diag{\xx_e}$, so
    \[
        \tAA_{i,e} = \LL_G^{\dag/2} \BB_{E_i}^\top \XX_e \HH_{E_i}
        \LL_G^{\dag/2}.
    \]
    By \Cref{lem:proj_q}, since $\xx_e \in \im(\QQ_i)$,
    $\BB_{E_i}^{\top}\xx_e =
    \vzero_V$ for all $e \in E_i$, which means that $\xx_e$ is a circulation on
    $\vK_i$, the corresponding directed graph of $K_i$.
    Then, since $\BB_{E_i}^\top \XX_e \HH_{E_i} \vone_U = \BB^\top \xx_e =
    \vzero_U$, where $\PPi_U$ is the orthogonal projection onto the coordinates
    of $U \defeq V(K_i) = \supp(E_i)$ orthogonal to $\vone_U$,
    we further have
    \[
        \BB_{E_i}^\top \XX_e \HH_{E_i} = \BB_{E_i}^\top
        \XX_e \HH_{E_i} \PPi_U
        \implies
        \tAA_{i,e} = \LL_G^{\dag/2} \BB_{E_i}^\top \XX_e \HH_{E_i}
        \PPi_U \LL_G^{\dag/2}.
    \]
    Applying \Cref{lem:varianceproj} and using the equivalence of $\tAA_{i,e}$
    above,
    \begin{align*}
        \sum_{e \in E_i} \tAA_{i,e} \tAA_{i,e}^\top
        \pleq
        \LL_G^{\dag/2} \Par{ \sum_{e \in E_i} \bb_e \ee_{h(e)}^\top \PPi_U
        \LL_G^{\dag} \PPi_U \ee_{h(e)}\bb_e^\top } \LL_G^{\dag/2}
    \end{align*}
    By the requirement that for $e \in E_i$,
    $\ww_e \ge b_i$,
    \[
        \PPi_U \LL_G^\dag \PPi_U 
        \pleq \LL_{K_i}^\dag
        \pleq \frac{1}{b_i} \LL_{\hK_i}^{\dag}.
    \]
    Moreover, for $v \in U$,
    since $\LL_{\hK_i}^\dag \vone_U = \vzero$,
    \[
        [\LL_{\hK_i}^\dag]_{vv}
        = \frac{1}{|U|} \sum_{u \in U} \ER_{\hK_i}(u,v) -
        \frac{\tr(\LL_{\hK_i}^\dag)}{|U|}
        \le \diam_{\ER}(\hK_i) \le \rho.
    \]
    Then,
    \begin{align*}
        \sum_{e \in E_i} \tAA_{i,e} \tAA_{i,e}^\top
        &\pleq
        \frac{1}{b_i} \LL_G^{\dag/2} \Par{ \sum_{e \in E_i} \bb_e
        \ee_{h(e)}^\top \LL_{\hK_i}^{\dag} \ee_{h(e)}\bb_e^\top }
        \LL_G^{\dag/2}
        \\
        &\pleq 
        \frac{\rho}{b_i} 
        \LL_G^{\dag/2} \Par{ \sum_{e \in E_i} \bb_e \bb_e^\top } \LL_G^{\dag/2}
        =
        \frac{\rho}{b_i} 
        \LL_G^{\dag/2} \LL_{\hK_i} \LL_G^{\dag/2}
    \end{align*}

    Combining over all $i\in[I]$ using the decomposition above,
    one side of the
    matrix variance is bounded by
    \[
        \sum_{e \in E} \tAA_e \tAA_e^\top
        \pleq \sum_{i \in [I]} b_i^2 \frac{\rho}{b_i} \LL_G^{\dag/2} \LL_{\hK_i}
        \LL_G^{\dag/2} 
        = \rho \LL_G^{\dag/2} \Par{\sum_{i \in [I]} b_i \LL_{\hK_i}} \LL_G^{\dag/2}.
    \]
    By \eqref{eq:ner_w}, 
    \[
        \sum_{i \in [I]} b_i \LL_{\hK_i}
        = \sum_{e \in E} \sum_{i : e \in E_i} b_i \bb_e \bb_e^\top
        \pleq \sum_{e \in E} 2\ww_e \bb_e \bb_e^\top
        = 2 \LL_G,
    \]
    which gives the desired matrix variance bound of
    \[
        \sum_{e \in E} \tAA_e \tAA_e^\top \pleq 2\rho \PPi_V.
    \]
    Finally, \Cref{lem:circeq} and the same argument above give the other side
    of the matrix variance bound, which then completes the proof.
\end{proof}

The partial colouring is applied on the subspace $\gS$ of
\Cref{lem:ner_subspace} rather than on the image of $\RR$.
Since $\PP_{\gS} \pleq 256\RR\RR^\top$,
\Cref{lem:varianceproj} transfers the variance bound to $\PP_{\gS}$ at the
price of a constant factor.
\begin{lemma} \label{lem:mat_var_col_standard}
    For $\vG=(V,E,\ww)$, let $\{K_i,F_i,b_i\}_{i \in [I]}$ be a $\rho$-nested ER
    partitioning of $G \defeq \und(\vG)$ for $\rho > 0$.
    Let $\gS$ be a subspace that satisfies the conditions in
    \Cref{lem:ner_subspace} and $\PP_{\gS}$ be its orthogonal projection.
    Define for all $e \in E$
    \[
        \tAA_e \defeq \LL_G^{\dag/2} \Par{\sum_{f \in E} [\PP_{\gS}]_{fe} \ww_f
        \bb_f \ee_{h(f)}^\top} \LL_G^{\dag/2}.
    \]
    Then,
    \[
        \sum_{e \in E} \tAA_e \tAA_e^\top 
        \pleq 512 \rho \cdot \PPi_V,
        \sum_{e \in E} \tAA_e^\top \tAA_e \pleq 512 \rho \cdot \PPi_V.
    \]
\end{lemma}
\begin{proof}
    By the condition that $\PP_{\gS} \pleq 256\RR\RR^\top$ in
    \Cref{lem:ner_subspace}, \Cref{lem:varianceproj} (applied with
    $\PP_{\gS}$ and $16\RR$) gives
    \[
        \sum_{e \in E} \tAA_e \tAA_e^\top \pleq 256 \cdot 2 \rho \PPi_V = 512
        \rho \PPi_V.
    \]
    The inequality uses the matrix variance bound in \Cref{lem:mat_var_standard}.
    \Cref{lem:circeq} then gives the other side of the matrix variance bound,
    which then completes the proof.
    Note that $\gS$ is a subspace of the entire circulation subspace in $\vG$.
\end{proof}

%% file: fastsparsify.tex
\section{Eulerian Sparsifiers with
  \texorpdfstring{$O(n\eps^{-2}\log n)$}{O(n log n / epsilon squared)} Edges in
  Nearly-Linear Time}
\label{sec:fast}

In this section we give a simple nearly-linear algorithm that uses our
nearly-linear time nested ER partitioning subroutine to compute Eulerian
sparsifiers with $O(\eps^{-2} n\log n)$ edges.

\subsection{Eulerian half-sparsification}

In this subsection, we give our Eulerian half-sparsification step.
Given a $O(\frac{n}{m})$-nested ER partitioning,
we show how to sparsify the graph by a
constant fraction in nearly-linear time while incurring a spectral error of
$O\left(\sqrt{\frac{n \log\frac{n}{\delta}}{m}}\right)$.

\begin{algorithm2e}[t!]
\caption{$\FSOalgo(\{K_i,F_i,b_i\}_{i \in [I]}, \vG, T, \delta, \eps, W)$}
\label{alg:fso}
\DontPrintSemicolon
\codeInput $\vG = (V, E, \ww)$ with $\min_{e \in \supp(\ww)} \ww_e = 1$ and
$\max_{e \in \supp(\ww)} \ww_e \le W$,
and $\{K_i,F_i,b_i\}_{i \in [I]}$ is a $\rho$-nested ER partitioning of $G
\setminus T$ for $G \defeq \und(\vG)$ and
$T$ a spanning tree subgraph of $G$ with $\min_{e \in E(T)} \ww_e \ge 1$,
$\delta, \eps \in (0, \frac 1 {100})$; \label{line:input_fso}
$m \gets \nnz(\ww)$, $n \gets |V(\vG)|$, $\hm \gets m - |T|$\;
$\xi \gets \frac{\min\{\eps,\sqrt{\rho}\}}{100nm^2W}$\;
For $F = \bigcup_{i \in [I]} F_i$, include each edge in $C$ w.p. $\frac{7}{8}$\;
Set $C_i = F_i \cap C$ and let $S_i = E(K_i) \setminus C$\;
\If{$\hm \ge 64n\log\frac{10n}{\delta}$}{ \label{line:ifdense_fso}
    If any $\hS_i$ is disconnected, return $\vG$\;
    $\ss \gets$ random vector in $\{-1,0,1\}^E$ where $\ss_e$ is an independent
    $\pm 1$ random variable for all $e \in C$ and $\ss_e = 0$ for all $e \in E \setminus
    C$\;
    \For{$i \in [I]$}{
        set $\PP_i = \II_{C_i} - \BB_{S_i} \LL_{\hS_{i}}^\dag \BB_{C_i}^\top$\;\label{line:fso_p_def}
        $\xx_i^* = \WW_{E_i}^{-1} \PP_i \WW_{E_i} \ss_{E_i}$ and let $\xx_i
        \approx \xx_i^*$ be the computed approximation by
        \Cref{prop:js21} with solver error $\xi$
        and probability $\ge 1-\frac{\delta}{5I}$\;
    }
    $\xx \gets \sum_i \xx_i$. If $\xx$ has more $1$'s than $-1$'s
    on $C$, $\xx \gets -\xx$\;
    $\dd \gets \BB^\top_{\vG} (\ww \circ \xx)$\;
    $\yy \gets$ unique vector in $\R^E$ with $\supp(\yy) \subseteq E(T)$ and
    $\BB_{\vG}^\top \yy = \dd$\;
    $\ww' \gets \ww \circ(\vone_E + \xx) - \yy$\;
}
\Else{
    $\ww' \gets \ww$\;
}
\Return{$\vG' \gets (V,E,\ww')$}\;
\end{algorithm2e}

The following is our main half-sparsification lemma.
Compared with \Cref{lem:eps},
the spectral error carries an extra $\sqrt{\log\frac{n}{\delta}}$ factor,
since the random signing is a single round of independent coin flips instead
of a partial colouring,
and the algorithm runs in nearly-linear time.
\begin{lemma}\label{lem:fso_guarantee}
There is a universal constant $\cfso$ such that if
$\cfso \cdot \rho \cdot \log\frac{10nm}{\delta} \le 1$,
given input
as specified in line~\ref{line:input_fso},
\FSO (Algorithm~\ref{alg:fso})
returns $\vG' = (V, E, \ww')$ satisfying,
with probability $\ge 1 - \delta$,
\begin{enumerate}
\item for all $e \in \supp(\ww)$, $\ww'_e \in \{0\} \cup [\frac{1}{2},2W]$.
    \label{item:fso_1}
\item $\BB_{\vG}^\top \ww' = \BB_{\vG}^\top \ww$.
    \label{item:fso_2}
\item $\nnz(\ww') \le \max(\frac{15}{16} \nnz(\ww),
    65n\log\frac{10n}{\delta})$.
    \label{item:fso_3}
\item
    \[ \normsop{\LL_G^{\dagger/ 2} \BB_{\vG}^\top (\WW' - \WW)\HH_{\vG} \LL_G^{\dagger/ 2}} \le
            \cfso \sqrt{\rho\log\frac{10n}{\delta}}.
        \]
    \label{item:fso_4}
\end{enumerate}
The expected runtime of $\FSOalgo$ is
$\Ob \Par{|E| \log(2W)\log\frac{nmW}{\delta\min\{\eps,\sqrt{\rho}\}}}$.
\end{lemma}

We state a guarantee on a degree-rounding step from
\cite{JambulapatiSSTZ25}.
Algorithm~\ref{alg:fso} uses this step to deal with small
degree imbalances induced by approximation errors in projection operations.
The rounding step follows a standard approach of
rerouting the vertex imbalances $\BB_{\vG}^\top \zz$ through a spanning tree.
We bound the incurred discrepancy in the directed Laplacian by the size of $\zz$.

\begin{restatable}{lemma}{restaterounding}
  \label{lemma:rounding}
Given $\vG = (V,E,\ww)$, a spanning tree subgraph $T$ of
$G \defeq \und(\vG)$ with $\min_{e \in E(T)} \ww_e \ge 1,$
and a demand $\dd \in \R^V$ with $\vone_V^\top \dd = 0$,
there is an algorithm that computes in $O(n)$ time 
$\yy \in \R^{E}$ with $\supp(\yy) \subseteq E(T)$ satisfying:
\begin{enumerate}
    \item $\BB_{\vG}^\top \yy = \dd.$
    \item $\norm{\yy}_{\infty} \le \frac{1}{2}\norm{\dd}_1.$
    \item For any $\zz \in \R^{E}$ satisfying $\BB_{\vG}^\top \zz = \dd,$ we have
    $\normsop{\LL^{\frac{\dagger}{2}}_G \BB^{\top}_{\vG}(\YY - \ZZ)\HH_{\vG} \LL^{\frac{\dagger}{2}}_G} \leq n \norm{\zz}_1$.
    \item $\normsop{\LL^{\frac{\dagger}{2}}_G \BB^{\top}_{\vG}\YY\HH_{\vG} \LL_G^{\frac{\dagger}{2}}} \le n\norm{\yy}_1$.
\end{enumerate}
\end{restatable}

We first show that removing a random subset of the edges of a graph with
small ER diameter changes its Laplacian by at most a constant factor,
so that the edges of each $K_i$ that are not toggled still certify the ER
diameter.
\begin{lemma} \label{lem:undir_subsample}
    Let $G=(V,E)$ be an unweighted connected graph with $\diam_{\ER}(G) \le
    \rho < 1$.
    Suppose we sample each edge from a subset $F \subseteq E$ of $G$
    independently with probability $p$ into $C$ and let $S = E \setminus C$.
    Then, with probability at least $1-2|V|\exp(-\frac{1-p}{10\rho})$, we have
    \[
        \frac{1-p}{2} \cdot \LL_G \pleq \LL_S \pleq \LL_G.
    \]
\end{lemma}
\begin{proof}

For each $e\in F$, let
$\XX_e=(\ind_{e\in C}-p)\LL_G^{\dag/2}\bb_e\bb_e^\top\LL_G^{\dag/2}$.
Then, $\E\XX_e=\vzero$ and
\[
    \normop{\XX_e}\le\ER_G(e)\le\rho,
    \qquad
    \sum_{e\in F}\E\XX_e^2
    \pleq p(1-p)\rho\LL_G^{\dag/2}\LL_F\LL_G^{\dag/2}
    \pleq p(1-p)\rho\PPi_V.
\]
Matrix Bernstein (\Cref{thm:bernstein}) gives
\[
    \Pr\Par{\normop{\sum_{e\in F}\XX_e}>\frac{1-p}{2}}
    \le 2|V|\exp\Par{-\frac{1-p}{8\rho(p+\frac{1}{6})}}
    \le 2|V|\exp\Par{-\frac{1-p}{10\rho}}.
\]
Since $\E\LL_S=\LL_{E\setminus F}+(1-p)\LL_F\pgeq(1-p)\LL_G$,
outside this event
we have $\LL_S\pgeq\frac{1-p}{2}\LL_G$.
The upper bound follows directly from $S\subseteq E$.
This completes the proof.

\end{proof}

Suppose that after sampling, $\frac{1}{16} \LL_{\hK_i} \pleq
\LL_{\hS_i} \pleq \LL_{\hK_i}$ for all $i$.
We show that the matrix variance with our projection is small.

\begin{lemma} \label{lem:fso_p_circ}
    For $\PP_i$ as defined in line~\ref{line:fso_p_def} of \FSO
    (Algorithm~\ref{alg:fso}),
    suppose $S_i$ is connected in $V(K_i)$,
    then it satisfies
    $\im(\WW^{-1}\PP_i) \subseteq \ker(\BB_{E_i}^\top \WW)$.
\end{lemma}
\begin{proof}
    For any non-trivial $\xx \in \R^E$ with $\supp(\xx) \subseteq E_i$
    \[
        \BB_{E_i}^\top \WW \WW^{-1} \PP_i \xx =
        \BB_{C_i}^\top \xx_{C_i} - \LL_{\hS_i} \LL_{\hS_i}^\dag
        \BB_{C_i}^{\top}\xx_{C_i}
        = \BB_{C_i}^\top \xx_{C_i} - \BB_{C_i}^\top \xx_{C_i} = \vzero.
    \]
    Note that since $S_i$ is connected, $\ker^{\perp}(\LL_{\hS_i}) \supseteq
    \im(\BB_{C_i}^\top)$.
\end{proof}

Next, we bound the matrix variance of the routing matrix built from the
sampled subgraphs.
The proof follows that of \Cref{lem:mat_var_standard},
with the constant $256$ coming from the factor $16$ in the sampling
guarantee.
\begin{lemma} \label{lem:mat_var_fso}
    For $\vG=(V,E,\ww)$, let $\{K_i,F_i,b_i\}_{i \in [I]}$ be a $\rho$-nested ER
    partitioning of $G \defeq \und(\vG)$ for $\rho > 0$.
    Suppose for all $i \in [I]$, $C_i \subseteq F_i$ and
    $S_i = E_i \setminus C$, where $C=\bigcup_i C_i$,
    satisfy that $\frac{1}{16} \LL_{\hK_i} \pleq \LL_{\hS_i} \pleq \LL_{\hK_i}$.
    Let $\RR = \WW^{-1}\Par{\sum_{i \in [I]} \PP_i}\WW$ be the routing
    matrix.
    Define for all $e \in E$
    \[
        \tAA_e \defeq \LL_G^{\dag/2} \Par{\sum_{f \in E} [\RR]_{fe} \ww_f \bb_f
        \ee_{h(f)}^\top} \LL_G^{\dag/2}.
    \]
    Then,
    \[
        \sum_{e \in E} \tAA_e \tAA_e^\top
        \pleq 256 \rho \cdot \PPi_V,
        \quad
        \sum_{e \in E} \tAA_e^\top \tAA_e \pleq 256 \rho \cdot \PPi_V.
    \]
\end{lemma}

In light of \Cref{lem:varianceproj}, we prove the following key lemma on
quadratic bounds for $\RR$ and $\PP_i$.
\begin{lemma} \label{lem:fso_r_sq}
    Under the assumptions of \Cref{lem:mat_var_fso},
    the matrix $\RR$ satisfies
    \[
        \RR\RR^\top \pleq 256 \II_E, \quad
        \RR^\top\RR \pleq 256 \II_E.
    \]
    Moreover, for each $i\in[I]$,
    \[
        \PP_i\WW_{C_i}^2\PP_i^\top\pleq128b_i^2\II_{E_i}.
    \]
\end{lemma}
\begin{proof}
We first consider bounding $\RR\RR^\top$.
Since each $\im(\PP_i^{\top}) \subseteq \R^{C_i}$ and $C_i$'s are disjoint,
\[
    \RR\RR^\top = \sum_{i \in [I]} \WW_{E_i}^{-1} \PP_i
    \WW_{C_i}^2 \PP_i^{\top}\WW_{E_i}^{-1}.
\]
For each $i \in [I]$, we decompose into two parts

\[
    \PP_i\WW_{C_i}^2\PP_i^\top
    \pleq8b_i^2\II_{C_i}+8b_i^2\BB_{S_i}\LL_{\hS_i}^\dag\LL_{\hC_i}
    \LL_{\hS_i}^\dag\BB_{S_i}^\top,
\]
where we used the fact that each edge $e \in C_i$ has edge weight in $[b_i,
2b_i)$, and $\WW_{C_i} \pleq 2b_i \II_{C_i}$.
Also, as each edge $e \in E_i$ has weight $\ww_e \ge b_i$,
$\WW_{E_i} \pgeq b_i
\II_{E_i}$.
For the $S_i$ part, by our assumption that $\LL_{\hS_i} \pgeq \frac{1}{16}
\LL_{\hK_i}$,
\[
    \BB_{S_i} \LL_{\hS_i}^\dag \LL_{\hC_i} \LL_{\hS_i}^{\dag} \BB_{S_i}^\top
    \pleq
    \BB_{S_i} \LL_{\hS_i}^\dag \LL_{\hK_i} \LL_{\hS_i}^\dag \BB_{S_i}^\top
    \pleq
    16 \BB_{S_i} \LL_{\hS_i}^\dag \BB_{S_i}^\top
    \pleq
    16 \II_{S_i}.
\]
Hence,

\[
    \PP_i\WW_{C_i}^2\PP_i^\top
    \pleq8b_i^2\II_{C_i}+128b_i^2\II_{S_i}
    \pleq128b_i^2\II_{E_i},
    \quad \text{for each }i\in[I],
\]
where we used $C_i\cap S_i=\emptyset$.
Then, the second inequality in \eqref{eq:ner_w} gives,
after summing over all $i \in [I]$,

\[
    \RR\RR^\top
    \pleq128\sum_{i\in[I]}b_i^2\WW_{E_i}^{-2}
    \pleq256\II_E
    \quad\implies\quad\RR^\top\RR\pleq256\II_E,
\]
where the second bound follows since $\RR^\top\RR$ and $\RR\RR^\top$
have the same operator norm.
\end{proof}

\Cref{lem:mat_var_fso} follows straightforwardly from \Cref{lem:fso_r_sq}.
\begin{proof}[Proof of \Cref{lem:mat_var_fso}]
Let $V_i=V(K_i)$, and let $\PPi_{V_i}$ be the orthogonal projection
onto vectors supported on $V_i$ and orthogonal to $\vone_{V_i}$.
By \Cref{lem:fso_p_circ}, the columns of $\PP_i\WW_{C_i}$ are circulations
on $K_i$, so for each $e\in C_i$,
\[
    \sum_{f\in E_i}[\PP_i\WW_{C_i}]_{fe}\bb_f=\vzero.
\]
Thus, subtracting $\frac{1}{|V_i|}\vone_{V_i}$ from every head vector leaves
$\tAA_e$ unchanged. We may therefore replace $\ee_{h(f)}$ by
$\PPi_{V_i}\ee_{h(f)}$.
As in the proof of \Cref{lem:mat_var_standard},
for $v\in V_i$,
\[
    \ee_v^\top\PPi_{V_i}\LL_G^\dag\PPi_{V_i}\ee_v
    \le\max_{u\in V_i}\ER_G(u,v)\le\frac{\rho}{b_i}.
\]
\Cref{lem:varianceproj,lem:fso_r_sq}, applied separately on each $E_i$, give
\begin{align*}
    \sum_{e \in E} \tAA_e \tAA_e^\top
    &\pleq
    128 \sum_{i \in [I]} b_i^2 \sum_{f \in E_i}
    (\ee_{h(f)}^\top\PPi_{V_i}\LL_G^\dag\PPi_{V_i}\ee_{h(f)})
    \LL_G^{\dag/2}\bb_f\bb_f^\top\LL_G^{\dag/2}\\
    &\pleq
    128\rho\LL_G^{\dag/2}\Par{\sum_{i \in [I]}b_i\LL_{\hK_i}}
    \LL_G^{\dag/2}
    \pleq
    256 \rho \PPi_V.
\end{align*}
Here, we used that the $C_i$'s are disjoint and $\tAA_e=\vzero$ for
$e\notin C$, and the last inequality follows from \eqref{eq:ner_w}.
Finally, \Cref{lem:circeq} and \Cref{lem:fso_p_circ} give the other side of the
matrix variance bound.
This completes the proof.
\end{proof}

The following lemma is the key to removing edges in a single round:
the toggled edges $C$ receive exactly their random signs,
while every routing edge receives congestion at most $\frac{1}{4}$ with high
probability.
Therefore, no edge weight becomes negative and every edge with sign $-1$ is removed.

\begin{lemma} \label{lem:fso_cong}
    Under the same assumptions of \Cref{lem:mat_var_fso},
    let $\ss \in
    \{-1,0,1\}^E$ be a random vector where $\ss_e$ is an independent $\pm 1$
    random variable for $e \in C = \bigcup_i C_i$ and $\ss_e = 0$ otherwise.
    Then, the random variable $\xx = \RR\ss$ satisfies
    \begin{enumerate}
        \item $\xx_e = \pm 1$ for $e \in C$.
        \item for $m = |E|$ and $\rho$ satisfying
            $2^{16}\rho\log\frac{2m}{\delta}\le1$,
            where $\delta \in
            (0,\frac{1}{2})$,
            \[
            \Pr\Par{\max_{e \notin C} |\xx_e| > \frac{1}{4} \Bigg| C} \le
            \delta.
        \]
    \end{enumerate}
\end{lemma}
\begin{proof}
    For $e \in C$, $\xx_e = \ss_e \in \{\pm 1\}$,
    since $S_i\cap C=\emptyset$ for all $i$.

    We show that for all $e \notin C$, the random variable $\xx_e$ has a small
    tail probability.
    In expectation $\E[\xx_e\mid C]=0$ since $\E[\ss\mid C]=\vzero$.
    We can bound the variance by
    
    \begin{align*}
        \var(\xx_e\mid C)
        &=\frac{1}{\ww_e^2}\sum_{i:e\in S_i}
        \bb_e^\top\LL_{\hS_i}^\dag\BB_{C_i}^\top\WW_{C_i}^2
        \BB_{C_i}\LL_{\hS_i}^\dag\bb_e\\
        &\le\frac{64}{\ww_e^2}\sum_{i:e\in S_i}b_i^2
        \bb_e^\top\LL_{\hS_i}^\dag\bb_e\\
        &\le\frac{2^{10}\rho}{\ww_e^2}\sum_{i:e\in E_i}b_i^2
        \le2^{11}\rho.
    \end{align*}
    Here, we used $\WW_{C_i}^2\pleq4b_i^2\II_{C_i}$,
    $\LL_{\hC_i}\pleq16\LL_{\hS_i}$, and
    $\ER_{\hS_i}(e)\le16\ER_{\hK_i}(e)\le16\rho$,
    followed by
    \eqref{eq:ner_w}.
    
    Since $\xx_e = \sum_{f \in C} \yy_{e,f} =
    \sum_{f \in C} \vone_e^\top \RR \vone_f\ss_f$ where each
    $\yy_{e,f}$ is an independent mean-zero random variable with
    $|\yy_{e,f}| \le |[\RR]_{ef}|$, Hoeffding's inequality
    (\cite{Vershynin18}, Theorem~2.2.5) gives
    
    \[
        \Pr\Par{|\xx_e|>\frac14\Bigm|C}
        \le2\exp\Par{-\frac{1}{2^{16}\rho}}\le\frac{\delta}{m},
    \]
    
    given that $\rho \le \frac{1}{2^{16}\log\frac{2m}{\delta}}$ as given by our assumption.
    Then, a union bound gives with probability at most $\delta$ that there
    exists an $e \in E \setminus C$ where $|\xx_e| > \frac{1}{4}$ as required.
\end{proof}

We have all the ingredients to prove \Cref{lem:fso_guarantee}.
\begin{proof}[Proof of \Cref{lem:fso_guarantee}]
If \Cref{line:ifdense_fso} does not pass, then
\Cref{item:fso_1,item:fso_2,item:fso_3,item:fso_4} trivially hold.
Indeed, $m=\hm+|T|<65n\log\frac{10n}{\delta}$ in this case.
We then assume it does pass for the remainder of the proof, i.e.,
$\hm\ge64n\log\frac{10n}{\delta}$.

We take $\cfso=2^{20}$, which suffices for all bounds below.
We omit pieces with $F_i=\emptyset$, so $I\le m$.
We defer the analysis of approximate Laplacian solving until the end of the
proof and assume that each $\xx_i = \xx_i^* := \WW_{E_i}^{-1} \PP_i \WW_{E_i}
\ss_{E_i}$.

Since each $\im(\PP_i)$ is in the circulation subspace by \Cref{lem:fso_p_circ},
it follows that $\BB^\top (\ww \circ \xx_i) = \vzero$ for each $i \in [I]$.
Then, summing over all $i$'s, $\BB^\top (\ww \circ \xx) = \vzero$, giving us
\Cref{item:fso_2}.

Assuming that no edge in $E \setminus C$ gets negative weight, which we
prove to hold with good probability, the sign flip guarantees that
the rounding removes at least half of the edges in $C$.
A Chernoff bound using the sampling probability of $\frac78$ and
$|F|\ge\frac12\hm$ gives

\[
    \Pr\Par{|C|<\frac{|F|}{2}}
    \le\exp\Par{-\frac{|F|}{16}}
    \le\exp\Par{-\frac{\hm}{32}}\le\frac{\delta}{5}.
\]
Thus, the round removes at least $\frac18\hm\ge\frac1{16}m$ edges,
where the last
inequality uses $\hm\ge n\ge|T|$.
This gives \Cref{item:fso_3}.

The rest of the analysis depends on the quality of the $C_i$ we sampled.
By \Cref{lem:undir_subsample}, applied to $F\cap E_i$ in each
$\hK_i$, a union bound gives with probability at least
\[
    1-2nI\exp\Par{-\frac{1}{80\rho}}\ge1-\frac{\delta}{5}
\]
that for all $i \in [I]$,
$\frac{1}{16} \LL_{\hK_i} \pleq \LL_{\hS_i} \pleq \LL_{\hK_i}$.
In the remaining analysis, we condition on these spectral approximations.
In particular, all $\hS_i$ are connected.
Although the partitioning is of $G\setminus T$,
all the preceding variance
bounds still hold with normalization by $\LL_G$,
since adding $T$ can only
decrease effective resistances.

Next, we consider the spectral error bound.
Before the final sign flip,
$\xx = \sum_i \xx_i = \RR \ss$ for $\RR = \WW^{-1} \Par{\sum_i \PP_i} \WW$ as
defined in \Cref{lem:mat_var_fso}.
The error matrix $\LL_G^{\dag/2} \BB^\top (\WW'-\WW) \HH \LL_G^{\dag/2} =
\LL_G^{\dag/2} \BB^\top \WW \XX \HH \LL_G^{\dag/2}$ for $\XX = \diag{\xx}$ is
then exactly
\[
    \LL_G^{\dag/2} \BB^\top \WW \XX \HH \LL_G^{\dag/2} =
    \sum_e \ss_e \tAA_e,
\]
for $\tAA_e$ defined in \Cref{lem:mat_var_fso}.
The sign flip only negates this matrix, so it does not affect its norm.

For each $e \in C_i$, let $V_i=V(K_i)$.
As in the proof of \Cref{lem:mat_var_fso},
we may replace each head vector
$\ee_{h(f)}$ by $\PPi_{V_i}\ee_{h(f)}$.
Expanding $\PP_i$ into its two terms and applying Cauchy-Schwarz gives
\begin{align*}
    \normop{\tAA_e \tAA_e^\top}
    &\leq 2\ww_e^2
    \Par{\ER_G(e)+\frac{\ER_{\hS_i}(e)}{b_i}}
    \max_{v\in V_i}\ee_v^\top\PPi_{V_i}\LL_G^\dag\PPi_{V_i}\ee_v\\
    &\le 2\ww_e^2\Par{\frac{\rho}{b_i}+\frac{16\rho}{b_i}}
    \frac{\rho}{b_i} \le 512 \rho^2,
\end{align*}
where we used $\LL_G\pgeq b_i\LL_{\hS_i}$ and
$\LL_{\hS_i}^\dag\pleq16\LL_{\hK_i}^\dag$,
and the effective resistance diameter of
$\hK_i$ and the edge weight bound $\ww_e < 2b_i$ for $e \in C_i$ in the inequality.
Note that $\tAA_e = \vzero$ for any $e \notin C$.
Thus, $\normop{\tAA_e} \le 25 \rho$.
\Cref{lem:mat_var_fso} gives the matrix variance bounds.
Matrix Bernstein
(\Cref{thm:bernstein}) gives
\[
    \Pr\Par{\normop{\sum_e\ss_e\tAA_e}>64\sqrt{\rho\log\frac{10n}{\delta}}\Bigm|C}
    \le2n\exp\Par{-2\log\frac{10n}{\delta}}\le\frac{\delta}{5},
\]
since $\rho\log\frac{10n}{\delta}\le1$ by assumption.
This proves \Cref{item:fso_4} for the exact update,
with slack for approximation.

It remains to prove the edge weight bounds in \Cref{item:fso_1}.
For $e \in C$, it holds always that either $\ww'_e = 0$ or $\ww'_e = 2\ww_e$.
As for edges in $E \setminus T \setminus C$,
for exact $\xx = \xx^*$, we prove
instead a stronger bound of $\ww'_e \in [\frac{3}{4}\ww_e, \frac{5}{4} \ww_e]$
to accommodate the potential slack in approximate solving.
\Cref{lem:fso_cong} with parameter $\frac{\delta}{5}$ gives this directly
with probability at least $1-\frac{\delta}{5}$, since
$2^{16}\rho\log\frac{10m}{\delta}\le1$ by our choice of $\cfso$.

It remains to discuss the effect of approximate Laplacian solving.
For each $i\in[I]$, we compute the demand
$\dd_i=\BB_{C_i}^\top\WW_{C_i}\ss$ and apply \Cref{prop:js21} to
$\LL_{\hS_i}\aa_i=\dd_i$ with error $\xi$ and failure probability
$\frac{\delta}{5I}$. The returned vector $\aa_i$ satisfies
\[
    \norm{\aa_i-\LL_{\hS_i}^\dag\dd_i}_{\LL_{\hS_i}}
    \le\xi\norm{\dd_i}_{\LL_{\hS_i}^\dag}.
\]
We then set
\[
    \xx_i=\II_{C_i}\ss-\WW_{E_i}^{-1}\BB_{S_i}\aa_i.
\]
Replacing $\aa_i$ by $\LL_{\hS_i}^\dag\dd_i$ gives $\xx_i^*$ as defined in the algorithm,
since $\PP_i=\PP_i\II_{C_i}$.
Moreover, $S_i\cap C=\emptyset$, so the entries on $C$ stay exact.
If $C_i=\emptyset$, we simply set $\aa_i=\vzero$ and $\xx_i=\vzero$.
All approximate solutions satisfy their guarantees with probability at least
$1-\frac{\delta}{5}$ by a union bound.
We condition on this event for the remainder of the proof.
First, the input demand satisfies
\[
    \norm{\dd_i}_{\LL_{\hS_i}^\dag}^2
    =\ss^\top\WW_{C_i}\BB_{C_i}\LL_{\hS_i}^\dag
    \BB_{C_i}^\top\WW_{C_i}\ss
    \le16\norm{\WW_{C_i}\ss}_2^2\le16W^2|C_i|.
\]
By the definition of approximate solutions in \Cref{prop:js21},
\[
    \norm{\WW(\xx_i-\xx_i^*)}_2
    =\norm{\BB_{S_i}(\aa_i-\LL_{\hS_i}^\dag\dd_i)}_2
    =\norm{\aa_i-\LL_{\hS_i}^\dag\dd_i}_{\LL_{\hS_i}}
    \le4\xi W\sqrt{|C_i|}.
\]
Since all positive weights are at least one and $|S_i|,|C_i|\le m$, we have
$\norm{\WW(\xx_i-\xx_i^*)}_1\le4\xi Wm$.

The $\xi$-approximate Laplacian solution satisfies
\[
    \norm{\xx_i - \xx_i^*}_\infty \le 4\xi W\sqrt m
\]
\[
    \norm{\BB^\top \WW \xx_i}_\infty
    = \norm{\BB^\top \WW (\xx_i - \xx_i^*)}_\infty
    \le 2\norm{\WW(\xx_i-\xx_i^*)}_1\le8\xi Wm.
\]

Let $\xx^*$ be the sum of the ideal updates,
with the same final sign flip
as $\xx$, and let $\zz=\WW(\xx-\xx^*)$.
Using $I\le m$ and our choice of $\xi$, we obtain
\[
    \norm{\zz}_1\le4\xi WmI\le\frac{\min\{\eps,\sqrt{\rho}\}}{25n},\qquad
    \norm{\dd}_1=\norm{\BB^\top\zz}_1\le2\norm{\zz}_1.
\]
By \Cref{lemma:rounding}, $\norm{\yy}_\infty\le\norm{\zz}_1$.
The update $\ww'=\ww+\WW\xx-\yy$ therefore satisfies
\[
    \BB^\top\ww'=\BB^\top\ww+\dd-\BB^\top\yy=\BB^\top\ww,
\]
which gives \Cref{item:fso_2} exactly.

Neither approximate routing nor tree rounding changes the updates on $C$,
so all the edges removed in the exact analysis remain removed.
For $e\notin C\cup T$, the error in its weight is at most
$|\zz_e|\le\frac{\min\{\eps,\sqrt{\rho}\}}{25n}\le\frac{1}{4}$.
For $e\in T$, its only change is $-\yy_e$,
also of magnitude at most $\frac{1}{4}$.
Together with the exact weight bounds, this gives
$\ww'_e\in[\frac12\ww_e,\frac32\ww_e]$ for $e\notin C$.
Thus, \Cref{item:fso_1,item:fso_3} continue to hold.

Finally, the difference from the ideal weight vector is $\zz-\yy$.
The third guarantee of \Cref{lemma:rounding} gives
\[
    \normop{\LL_G^{\dag/2}\BB^\top(\ZZ-\YY)\HH\LL_G^{\dag/2}}
    \le n\norm{\zz}_1\le\frac{\min\{\eps,\sqrt{\rho}\}}{25}\le\frac{\sqrt\rho}{25}.
\]
Combining with the exact spectral bound gives \Cref{item:fso_4} for our
choice of $\cfso$.

Finally, we account for the success probability.
The overall failure probability is at most $\delta$,
by a union bound over
the five events considered above: enough edges in $C$,
all subsampled graphs
spectrally approximate their certificates,
the spectral error bound, the
congestion bound, and all approximate solves succeeding.

For the runtime, disjointness within each dyadic bucket gives
$\sum_i|E_i|\le m(1+\floor{\log_2 W})$.
The solver of \Cref{prop:js21} takes expected time
$\Ob(|E_i|\log\frac{5I}{\delta\xi})$ for each system.
Forming the demands and updates takes $O(\sum_i|E_i|)$ time,
and computing
$\dd$ and routing it through $T$ takes $O(m+n)$ time.
Substituting our choice of $\xi$ and using $I\le m$ gives the stated runtime.
This completes the proof.

\end{proof}

\subsection{Complete sparsification algorithm}
\label{subsec:fast_complete}

The complete algorithm, $\FSalgo$ (Algorithm~\ref{alg:fs}), applies $\FSOalgo$
repeatedly until the number of edges drops below the target sparsity.
Within each half-sparsification step, we fix a spanning tree $T_t$ using current
edges, compute a nested ER partitioning of the rest of the graph with the algorithm of
\Cref{prop:nest_er_fast}, and call $\FSOalgo$.
We remark that we implicitly scale the edge weights before performing these
operations so that the minimum edge weight is 1 when applying $\FSOalgo$.
The rescaling is undone after the call, so all weights stay on the scale of the
input.

\begin{algorithm2e}[t!]
\caption{$\FSalgo(\vG, \eps, \delta)$}
\label{alg:fs}
\DontPrintSemicolon
\codeInput Eulerian $\vG = (V, E, \ww)$ with $\ww_e > 0$ for all $e \in E$,
$\eps, \delta \in (0, \frac{1}{100})$\;
$n \gets |V|$, $t \gets 0$, $\ww_0 \gets \ww$\;
\While{$\nnz(\ww_t) > 10^{6} \cfso^{2} \cner \cdot n \eps^{-2} \log\frac{n}{\delta}$}{\label{line:fs_while}
    $\ell_t \gets \min_{e \in \supp(\ww_t)} [\ww_t]_e$,
    $W_t \gets \max_{e \in \supp(\ww_t)} [\ww_t]_e / \ell_t$\;
    $G_t = \und((V, \supp(\ww_t), \ww_t))$, $T_t \gets$ a spanning tree of $G_t$\;
    $\{K_i,F_i,b_i\}_{i \in [I]} \gets$ a
    $\cner \cdot \frac{n}{\nnz(\ww_t) - n + 1}$-nested ER partitioning of
    $G_t \setminus T_t$ by \Cref{prop:nest_er_fast}\; \label{line:fs_nerp}
    $(V, \supp(\ww_t), \ww') \gets
    \FSOalgo(\{K_i,F_i,b_i\}_{i \in [I]}, (V, \supp(\ww_t), \ww_t / \ell_t),
    T_t, \frac{\delta}{16 \log n}, \eps, W_t)$\;
    \label{line:fs_fso}
    $\ww_{t+1} \gets \ell_t \ww'$ on $\supp(\ww_t)$ and $0$ on
    $E \setminus \supp(\ww_t)$, $t \gets t + 1$\;
}
\Return{$\vH \gets (V, \supp(\ww_t), \ww_t)$}\;
\end{algorithm2e}

We now state the guarantee of the complete algorithm.
Since the number of edges decreases geometrically,
the spectral errors of the rounds form a geometric series dominated by the
last round,
which determines the final sparsity.
\begin{theorem}
  \label{thm:fast}
Let $\vG = (V, E, \ww)$ be Eulerian with $n = |V| \ge 10$,
$m = |E| \le n^{2}$, $\ww_e > 0$ for all $e \in E$ and
$\frac{\max_{e \in E} \ww_e}{ \min_{e \in E} \ww_e} \le U$, and let
$\eps, \delta \in (0, \frac{1}{100})$.
$\FSalgo(\vG, \eps, \delta)$ (Algorithm~\ref{alg:fs}) returns an Eulerian
$\vH = (V, F, \ww_{\vH})$ with $F \subseteq E$ such that,
with probability $\ge 1 - \delta$,
$\vH$ is an $\eps$-approximate Eulerian sparsifier of $\vG$ and
$|F| = O(\eps^{-2} n \log\frac{n}{\delta})$.
The algorithm makes at most $O(\log n)$ calls to the algorithm of
\Cref{prop:nest_er_fast}, on graphs with at most $n$ vertices,
at most $O(m)$ edges in total, and weight ratio at most $n^{O(1)} U$,
and spends $\Ob(m \log(nU) \log\frac{nU}{\delta})$ expected time outside these calls.
\end{theorem}

Combining this result with our fast nested ER partitioning algorithm,
we obtain our main fast sparsification result.
\begin{theorem}
  \label{thm:fast_main}
    There is an algorithm that, given an Eulerian graph $\vG$ as input with
    a bounded edge weight ratio $U$, $n = |V|$, $m = |E|$
    and $\eps \in (0, 1)$, constructs with high probability
    an $\eps$-approximate Eulerian sparsifier $\vH$ of $\vG$ with $|E(\vH)| = O(\eps^{-2} n
    \log n)$ edges in expected time $\tO(m \log^{2}(nU))$.
\end{theorem}

\begin{proof}[Proof of \Cref{thm:fast}]
As in the proof of \Cref{thm:existentialdetailed} we assume that $G = \und(\vG)$ is connected;
otherwise we apply the algorithm to each connected component.
We assume without loss of generality that the constants of
\Cref{lem:fso_guarantee} and \Cref{prop:nest_er_fast} satisfy $\cfso, \cner \ge 1$.
Write $\vG_t \defeq (V, E, \ww_t)$, $G_t \defeq \und(\vG_t)$,
$\WW_t \defeq \diag{\ww_t}$.

Throughout, condition on the event that all of the at most $16 \log n$ calls to
$\FSOalgo$ succeed (we verify below that there are at most $16 \log n$ rounds),
which happens with probability
$\ge 1 - 16 \log n \cdot \frac{\delta}{16 \log n} = 1 - \delta$
by \Cref{lem:fso_guarantee} and a union bound.
We first check that every call satisfies the hypotheses of \Cref{lem:fso_guarantee}.
If the loop on line~\ref{line:fs_while} is executed, then $\nnz(\ww_t) > 10^{6} n$,
which gives $\nnz(\ww_t) - n + 1 \ge \frac{1}{2} \nnz(\ww_t)$.
Then, \Cref{prop:nest_er_fast} returns a nested ER partitioning with the quality $\rho_t \le \frac{2 \cner n}{\nnz(\ww_t)}$ on $G_t \setminus T_t$.
Since $n \ge 10$, $m \le n^{2}$ and $\delta < 1$,
we have $160 n m \log n \le n^{6}$ and $160 n \log n \le n^{4}$.
Hence
\[
\log\frac{10 n m \cdot 16 \log n}{\delta} \le 6 \log\frac{n}{\delta}
\quad\text{and}\quad
\log\frac{10 n \cdot 16 \log n}{\delta} \le 4 \log\frac{n}{\delta}.
\]
Therefore, by the loop condition in line~\ref{line:fs_while},
\[
\cfso \cdot \rho_t \cdot \log\frac{10 n m \cdot 16 \log n}{\delta}
\le \frac{12 \cfso \cner n \log\frac{n}{\delta}}{\nnz(\ww_t)}
< \frac{12 \eps^{2}}{10^{6} \cfso} \le 1,
\]
and the graph $(V, \supp(\ww_t), \ww_t / \ell_t)$ passed to $\FSOalgo$
has all weights in $[1, W_t]$, as required by line~\ref{line:input_fso}.

\Cref{item:fso_1} of \Cref{lem:fso_guarantee} guarantees that every
edge weight of $\ww_t / \ell_t$ moves from $[1, W_t]$ into $\{0\} \cup [\frac{1}{2}, 2 W_t]$.
Each call therefore changes the weight ratio by at most a factor $4$.
Thus, $W_t \le 4^{t} U$ throughout the algorithm's execution.
\Cref{item:fso_2} gives
$\BB_{\vG}^\top \ww_{t+1} = \ell_t \BB_{\vG}^\top (\ww_t / \ell_t) = \BB_{\vG}^\top \ww_t$.
Thus every $\vG_t$ is Eulerian, as is $\vH$.%

In every round, the loop condition on line~\ref{line:fs_while} and the bound above give
\[
65 n \log\frac{160 n \log n}{\delta}
\le 260 n \log\frac{n}{\delta} < \frac{15}{16} \nnz(\ww_t).
\]
Thus \Cref{item:fso_3} gives $\nnz(\ww_{t+1}) \le \frac{15}{16} \nnz(\ww_t)$.
Iterating this bound then gives $\nnz(\ww_t) \le \Par{\frac{15}{16}}^t m$.
If round $t$ runs, the loop condition also gives $\nnz(\ww_t) > 10^6 n$.
Since $m \le n^2$, we have
\[
n < \frac{15}{16} \nnz(\ww_t) \le \Par{\frac{15}{16}}^{t+1} n^2.
\]
Hence $t+1 < \frac{\log n}{\log(16/15)} \le 16 \log n$,
as used in the union bound above.

When the loop stops, the algorithm returns $F = \supp(\ww_t)$.
The stopping condition gives
\[
|F| = \nnz(\ww_t) \le 10^{6} \cfso^{2} \cner n \eps^{-2} \log\frac{n}{\delta}.
\]
In round $t$, we pass $G_t \setminus T_t$ to the algorithm of
\Cref{prop:nest_er_fast}.
This graph has at most $n$ vertices and at most $\nnz(\ww_t)$ edges,
and its weight ratio is at most $W_t \le 4^{16 \log n} U \le n^{32} U$.
Summing the edge counts over the rounds gives at most
$\sum_t \nnz(\ww_t) \le 16m$ edges.

Moreover, the spectral error incurred in the rounds decreases geometrically.
Scaling $\ww_t$ by $\ell_t$ does not change the normalized error.
Then \Cref{item:fso_4} gives
\[
\normsop{\LL_{G_t}^{\dagger/2} \BB_{\vG}^\top (\WW_{t+1} - \WW_t) \HH_{\vG} \LL_{G_t}^{\dagger/2}}
\le \cfso \sqrt{\rho_t \cdot 4 \log\frac{n}{\delta}}
\le \cfso \sqrt{\frac{8 \cner n \log\frac{n}{\delta}}{\nnz(\ww_t)}}.
\]
Since the current support size of $\ww_t$ shrinks by a factor of
$\frac{15}{16}$ each iteration, the right-hand side grows by a factor of at least
$\sqrt{16/15}$ from each round to the next.
Hence the sum of all such terms contributes at most
$\frac{1}{1 - \sqrt{15/16}} \le 32$ times the last spectral error before termination.
The condition on line~\ref{line:fs_while} bounds the last term by
\[
\cfso \sqrt{\frac{8 \eps^{2}}{10^{6} \cfso^{2}}} \le \frac{\eps}{350}.
\]
Thus the total contribution of these terms is at most $\frac{\eps}{10}$.
Adjusting these error terms by a factor $2$
(i.e., because \Cref{fact:dirclose_undirclose} shows, inductively over the rounds
and using $\frac{\eps}{5} \le \frac{1}{4}$,
that $\frac{1}{2} \LL_G \preceq \LL_{G_t} \preceq \frac{3}{2} \LL_G$ throughout the algorithm,
and \Cref{fact:opnorm_precondition} shows how this affects the error terms),
we have for the final round index $t$
\[
\normsop{\LL_{G}^{\dagger/2} (\vLL_{\vH} - \vLL_{\vG}) \LL_{G}^{\dagger/2}}
= \normsop{\LL_{G}^{\dagger/2} \BB_{\vG}^\top (\WW_{t} - \WW_0) \HH_{\vG} \LL_{G}^{\dagger/2}}
\le \sum_{s < t} 2 \cfso \sqrt{\frac{8 \cner n \log\frac{n}{\delta}}{\nnz(\ww_s)}}
\le \frac{\eps}{5} \le \eps,
\]
which is the claimed spectral error guarantee.

Finally, the runtime follows from \Cref{lem:fso_guarantee}.
Note that the runtime of \Cref{prop:nest_er_fast} is accounted for separately.
In every executed round the while loop condition gives
$\eps^{-2} < \frac{m}{10^{6} n} \le n$.
We also have $\rho_t \ge \frac{\cner n}{m} \ge \frac{1}{n}$.
It follows that $\min\{\eps, \sqrt{\rho_t}\} \ge n^{-1/2}$.
Using this bound together with $W_t \le n^{32} U$, $\nnz(\ww_t) \le m \le n^{2}$
and $16 \log n \le n^{2}$,
we bound the expected time of the call to $\FSOalgo$ by
\[
\Ob\Par{\nnz(\ww_t) \log(2 n^{32} U)
\log\frac{n \cdot n^{2} \cdot n^{32} U \cdot n^{2} \cdot n^{1/2}}{\delta}}
= \Ob\Par{\nnz(\ww_t) \log(nU) \log\frac{nU}{\delta}}.
\]
The remaining steps of an iteration take $O(\nnz(\ww_t))$ time.
Here we note that we do not incur an extra logarithmic factor for the number of
rounds because the edge counts $\nnz(\ww_t)$ form a geometrically decreasing
sequence with $\sum_t \nnz(\ww_t) \le 16 m$,
which gives the claimed $\Ob(m \log(nU) \log\frac{nU}{\delta})$ expected time
outside the calls to \Cref{prop:nest_er_fast}.
\end{proof}

\begin{proof}[Proof of \Cref{thm:fast_main}]
We may assume $n \ge 10$ and $m \le n^2$,
since otherwise $\vG$ has $O(1)$ vertices or parallel edges can be merged first.
We also replace $\eps$ by $\min\{\eps, \frac{1}{200}\}$, which does not change $O(\eps^{-2})$.

We run $\FSalgo(\vG, \eps, \delta)$ (Algorithm~\ref{alg:fs}) with $\delta = n^{-10}$.
By \Cref{thm:fast},
with probability $1 - n^{-10}$ the output $\vH$ is an $\eps$-approximate Eulerian sparsifier of $\vG$ with $|E(\vH)| = O(\eps^{-2} n \log n)$.
By \Cref{thm:fast}, the algorithm makes at most $O(\log n)$ calls
to the algorithm of \Cref{prop:nest_er_fast} on graphs with at most $16m$ edges
in total and weight ratio at most $n^{32} U$.
These calls take $\tO(m \cdot \polylog(n^{32} U)) = \tO(m)$ expected time.
The algorithm spends $\Ob(m \log(nU) \log\frac{nU}{\delta}) = \Ob(m \log^2(nU))$ expected time outside these calls.
\end{proof}

%% file: strongcluster.tex
\section{Strong ER Clustering by Electrical Level Sets}
\label{sec:ser_cluster}

This section presents the strong ER clustering algorithm behind
\Cref{thm:ser_clus_exist} and \Cref{lem:ner_cut},
building upon the algorithm of Alev, Anari, Lau and Oveis Gharan \cite{AlevALG18}.
Both the algorithm and the proof are conceptually similar to theirs.
We refine their analysis and tighten the ER diameter bound on each component.
In particular, we compute expansion with the $\beta$-regularized volume
$\vol_\beta$ of \Cref{sec:prelim}.
The improvement lies in the dependence on the expansion threshold $c$ in Theorem
1 of \cite{AlevALG18}: their bound involves a factor $1/c^{2}$ in the effective
resistance diameter for exponents $p$ approaching $1$,
while \Cref{thm:er_levelset} reduces this to $1/c$.

In this section, for $W\subseteq V$ and $S\subseteq W$,
$\partial_W S$ is the set of boundary edges of $S$ in the induced subgraph
$G[W]$, and $\ww(\partial_W S)$ is their total weight.
For a vector $\pp\in\R^W$ and a threshold $\theta$,
$S_{\pp}[\theta]$ is the level set of $\pp$ at $\theta$
as in \Cref{subsec:dynawalk}.
Throughout this section we assume that $G$ is connected.
Otherwise we run the algorithm on each connected component.

\subsection{Effective resistance from the boundaries of level sets}

The core idea is that
if every level set of the $s$-$t$ electrical potentials
has large boundary,
then the effective resistance between $s$ and $t$ is small.
The contrapositive implies that whenever the diameter is large,
we can find a cut using approximate electrical potentials.

\begin{theorem}
  \label{thm:er_levelset}
    Let $W\subseteq V$ be such that $G[W]$ is connected,
    let $s,t\in W$ be distinct,
    and let $\pp\in\R^W$ be the potentials of a unit current from $s$ to $t$
    in $G[W]$,
    that is, $\LL_{G[W]}\pp=\vone_s-\vone_t$.
    Let $\frac12<p<1$,
    $\beta>0$ and $c>0$.
    Suppose that every $\theta$ with $\pp(t)<\theta\le\pp(s)$ satisfies
    \begin{equation}
      \label{eq:levelset_hyp}
        \ww(\partial_W S_{\pp}[\theta])
        \ge c\cdot\min\Brace{\vol_\beta(S_{\pp}[\theta]),
        \vol_\beta(W\setminus S_{\pp}[\theta])}^{p}.
    \end{equation}
    Then
    \[
        \ER_{G[W]}(s,t)
        \le\Par{\frac{8}{1-p}+\frac{16}{2p-1}}
        \Par{\frac{1}{c\beta^{2p-1}}}^{1/p}.
    \]
\end{theorem}
\begin{proof}
We force one unit of current from $s$ to $t$ in $G[W]$,
orient the edges arbitrarily,
and let $f_{uv}$ be the resulting current on the edge $uv$,
with $f_{vu}=-f_{uv}$.
Fix $\theta$ with $\pp(t)<\theta\le\pp(s)$.
The level set $S_{\pp}[\theta]$ contains $s$ but not $t$,
and every edge $uv\in\partial_W S_{\pp}[\theta]$ with $u\in S_{\pp}[\theta]$
has $\pp(u)\ge\theta>\pp(v)$,
so the current on it flows out of $S_{\pp}[\theta]$.
Since $f$ is an $s$-$t$ flow of value $1$,
\[
    \sum_{uv\in\partial_W S_{\pp}[\theta]}|f_{uv}|=1.
\]
By Ohm's law $f_{uv}=\ww_{uv}(\pp(u)-\pp(v))$,
so
\[
    \sum_{uv\in\partial_W S_{\pp}[\theta]}\ww_{uv}|\pp(u)-\pp(v)|=1
    \qquad\text{and}\qquad
    \sum_{uv\in\partial_W S_{\pp}[\theta]}
    \frac{\ww_{uv}}{\ww(\partial_W S_{\pp}[\theta])}|\pp(u)-\pp(v)|
    =\frac{1}{\ww(\partial_W S_{\pp}[\theta])}.
\]
Sample an edge $e\in\partial_W S_{\pp}[\theta]$ with probability
$\ww_e/\ww(\partial_W S_{\pp}[\theta])$.
The identity says that the expected potential difference across $e$ is
$1/\ww(\partial_W S_{\pp}[\theta])$,
so Markov's inequality gives
\[
    \Pr\Brack{|\pp(u)-\pp(v)|\le\frac{2}{\ww(\partial_W S_{\pp}[\theta])}}
    \ge\frac12.
\]
Let $F$ be the set of edges $uv\in\partial_W S_{\pp}[\theta]$ with
$|\pp(u)-\pp(v)|\le2/\ww(\partial_W S_{\pp}[\theta])$;
the probability above equals $\ww(F)/\ww(\partial_W S_{\pp}[\theta])$,
so $\ww(F)\ge\frac12\ww(\partial_W S_{\pp}[\theta])$.
Both endpoints of every edge of $F$ lie in
$S_{\pp}[\theta-2/\ww(\partial_W S_{\pp}[\theta])]$,
so this level set contains the endpoints of $F$ outside $S_{\pp}[\theta]$,
and the regularized degrees of these endpoints add up to at least $\ww(F)$.
Here $\deg_G(v)\ge\deg_{G[W]}(v)$.
Moreover $F\neq\emptyset$ because $G[W]$ is connected,
so the level set has at least one vertex more than $S_{\pp}[\theta]$,
and each vertex contributes $\beta$ to the regularized volume.
Altogether
\begin{equation}
  \label{eq:levelset_growth}
    \vol_\beta\Par{S_{\pp}\Brack{\theta-\frac{2}{\ww(\partial_W S_{\pp}[\theta])}}}
    \ge\vol_\beta(S_{\pp}[\theta])+\frac{\ww(\partial_W S_{\pp}[\theta])}{2}
    +\beta.
\end{equation}

We now apply the hypothesis \eqref{eq:levelset_hyp}.
Let $\theta^{*}$ be the smallest $\theta$ with
$\vol_\beta(S_{\pp}[\theta])\le\frac12\vol_\beta(W)$.
For $\theta\ge\theta^{*}$ the smaller side of the cut is $S_{\pp}[\theta]$,
so \eqref{eq:levelset_hyp} reads
$\ww(\partial_W S_{\pp}[\theta])\ge c\vol_\beta(S_{\pp}[\theta])^{p}$,
and \eqref{eq:levelset_growth} gives,
because a lower threshold only enlarges the level set,
\begin{equation}
  \label{eq:levelset_growth_c}
    \vol_\beta\Par{S_{\pp}\Brack{\theta-\frac{2}{c\vol_\beta(S_{\pp}[\theta])^{p}}}}
    \ge\vol_\beta(S_{\pp}[\theta])+\frac{c\vol_\beta(S_{\pp}[\theta])^{p}}{2}
    +\beta
    \qquad\text{for }\theta\ge\theta^{*}.
\end{equation}
We use two relaxations of \eqref{eq:levelset_growth_c}.
\begin{itemize}
  \item \emph{Discrete growth}: discarding the middle term,
    \begin{equation}
      \label{eq:discrete_growth}
        \vol_\beta\Par{S_{\pp}\Brack{\theta-\frac{2}{c\vol_\beta(S_{\pp}[\theta])^{p}}}}
        \ge\vol_\beta(S_{\pp}[\theta])+\beta.
    \end{equation}
    We use \eqref{eq:discrete_growth} while $\vol_\beta(S_{\pp}[\theta])$ is small.
  \item \emph{Proportional growth}: discarding the term $\beta$,
    \begin{equation}
      \label{eq:prop_growth}
        \vol_\beta\Par{S_{\pp}\Brack{\theta-\frac{2}{c\vol_\beta(S_{\pp}[\theta])^{p}}}}
        \ge\vol_\beta(S_{\pp}[\theta])+\frac{c\vol_\beta(S_{\pp}[\theta])^{p}}{2}.
    \end{equation}
    Starting from $\theta^{(0)}=\theta$,
    set $\theta^{(i+1)}=\theta^{(i)}-2/(c\vol_\beta(S_{\pp}[\theta^{(i)}])^{p})$
    and apply \eqref{eq:prop_growth} $\frac{2}{c}\vol_\beta(S_{\pp}[\theta])^{1-p}$
    times (rounded up).
    Each application adds at least $\frac{c}{2}\vol_\beta(S_{\pp}[\theta])^{p}$ to
    the volume,
    so the volume at least doubles,
    and each application lowers the threshold by at most
    $2/(c\vol_\beta(S_{\pp}[\theta])^{p})$,
    so the threshold drops by at most
    $4/(c^{2}\vol_\beta(S_{\pp}[\theta])^{2p-1})$ in total.
    Hence,
    whenever $\theta-4/(c^{2}\vol_\beta(S_{\pp}[\theta])^{2p-1})\ge\theta^{*}$,
    \begin{equation}
      \label{eq:doubling}
        \vol_\beta\Par{S_{\pp}\Brack{\theta-\frac{4}{c^{2}\vol_\beta(S_{\pp}[\theta])^{2p-1}}}}
        \ge2\vol_\beta(S_{\pp}[\theta]).
    \end{equation}
    We use \eqref{eq:doubling} once $\vol_\beta(S_{\pp}[\theta])$ is large.
\end{itemize}

We first apply discrete growth.
Let $N$ be the smallest integer with $N\ge(\beta^{1-p}/c)^{1/p}$,
let $\theta_0=\pp(s)$,
and for $1\le i\le N$ let
$\theta_i=\theta_{i-1}-2/(c\vol_\beta(S_{\pp}[\theta_{i-1}])^{p})$,
stopping early at the first $i$ with $\theta_i<\theta^{*}$.
By \eqref{eq:discrete_growth} every step adds a vertex,
so $|S_{\pp}[\theta_i]|\ge i+1$ and
$\vol_\beta(S_{\pp}[\theta_i])\ge(i+1)\beta$.
Therefore
\begin{align*}
    \theta_0-\theta_N
    &=\sum_{i=0}^{N-1}\frac{2}{c\vol_\beta(S_{\pp}[\theta_i])^{p}}
    \le\sum_{i=0}^{N-1}\frac{2}{c((i+1)\beta)^{p}}
    \le\frac{2}{c\beta^{p}}\int_{0}^{N}x^{-p}\,dx
    =\frac{2N^{1-p}}{(1-p)c\beta^{p}}.
\end{align*}
If $(\beta^{1-p}/c)^{1/p}<1$ we skip this phase and set $N=0$.
Otherwise $N\le2(\beta^{1-p}/c)^{1/p}$ and
\begin{equation}
  \label{eq:discrete_total}
    \theta_0-\theta_N
    \le\frac{4}{(1-p)c\beta^{p}}\Par{\frac{\beta^{1-p}}{c}}^{\frac{1-p}{p}}
    =\frac{4}{1-p}\cdot c^{-\frac1p}\beta^{\frac{(1-p)^{2}-p^{2}}{p}}
    =\frac{4}{1-p}\Par{\frac{1}{c\beta^{2p-1}}}^{1/p}.
\end{equation}
The same bound holds if the phase stops early, since it then drops the threshold by less.

We then apply proportional growth from $\theta'_0=\theta_N$,
with $\theta'_{i+1}=\theta'_i-4/(c^{2}\vol_\beta(S_{\pp}[\theta'_i])^{2p-1})$.
Let $M$ be the first index with $\theta'_{M+1}<\theta^{*}$.
For $i<M$ the condition of \eqref{eq:doubling} holds at $\theta'_i$,
so $\vol_\beta(S_{\pp}[\theta'_i])\ge2^{i}\vol_\beta(S_{\pp}[\theta'_0])$ for
$i\le M$,
and
\begin{align*}
    \theta'_0-\theta'_{M+1}
    &=\sum_{i=0}^{M}\frac{4}{c^{2}\vol_\beta(S_{\pp}[\theta'_i])^{2p-1}}
    \le\frac{4}{c^{2}\vol_\beta(S_{\pp}[\theta'_0])^{2p-1}}
    \sum_{i=0}^{M}2^{-(2p-1)i}\\
    &\le\frac{4}{(1-2^{-(2p-1)})c^{2}\vol_\beta(S_{\pp}[\theta'_0])^{2p-1}}
    \le\frac{8}{(2p-1)c^{2}\vol_\beta(S_{\pp}[\theta'_0])^{2p-1}},
\end{align*}
using $1-2^{-x}\ge x/2$ for $0<x\le1$.
Since $S_{\pp}[\theta'_0]=S_{\pp}[\theta_N]$ has at least $N+1$ vertices,
$\vol_\beta(S_{\pp}[\theta'_0])\ge(N+1)\beta\ge(\beta^{1-p}/c)^{1/p}\beta
=(\beta/c)^{1/p}$,
so
\[
    c^{2}\vol_\beta(S_{\pp}[\theta'_0])^{2p-1}
    \ge c^{2}\Par{\frac{\beta}{c}}^{\frac{2p-1}{p}}
    =c^{\frac1p}\beta^{\frac{2p-1}{p}}
    =\Par{c\beta^{2p-1}}^{1/p}
\]
and
\begin{equation}
  \label{eq:prop_total}
    \theta'_0-\theta'_{M+1}\le\frac{8}{2p-1}\Par{\frac{1}{c\beta^{2p-1}}}^{1/p}.
\end{equation}
For $N=0$, we instead have $\vol_\beta(S_{\pp}[\theta'_0])\ge\beta$ and
$c\ge\beta^{1-p}$.
Thus,
\[
    c^{2}\beta^{2p-1}
    =\Par{c\beta^{2p-1}}^{1/p}\Par{\frac{c}{\beta^{1-p}}}^{\frac{2p-1}{p}}
    \ge\Par{c\beta^{2p-1}}^{1/p}
\]
which gives \eqref{eq:prop_total} as well.

To summarize,
we start from $S_{\pp}[\pp(s)]$,
apply discrete growth at most $N$ times,
then proportional growth until the threshold $\theta'_{M+1}<\theta^{*}$,
where $\vol_\beta(S_{\pp}[\theta'_{M+1}])>\frac12\vol_\beta(W)$.
By \eqref{eq:discrete_total} and \eqref{eq:prop_total},
\[
    \pp(s)-\theta'_{M+1}
    \le\Par{\frac{4}{1-p}+\frac{8}{2p-1}}\Par{\frac{1}{c\beta^{2p-1}}}^{1/p}.
\]

We repeat the argument with the $t$-$s$ level sets
$\{v\in W:\pp(v)\le\theta\}$,
which are the level sets of the potentials $-\pp$ of the unit current from $t$
to $s$.
By symmetry there is a threshold $\theta_T$ with
$\vol_\beta(\{v\in W:\pp(v)\le\theta_T\})>\frac12\vol_\beta(W)$ and
\[
    \theta_T-\pp(t)
    \le\Par{\frac{4}{1-p}+\frac{8}{2p-1}}\Par{\frac{1}{c\beta^{2p-1}}}^{1/p}.
\]
The two sets $S_{\pp}[\theta'_{M+1}]$ and $\{v\in W:\pp(v)\le\theta_T\}$ both
have more than half of the regularized volume of $W$,
so they share a vertex $r$,
and
\begin{align*}
    \ER_{G[W]}(s,t)=\pp(s)-\pp(t)
    &=(\pp(s)-\pp(r))+(\pp(r)-\pp(t))
    \le(\pp(s)-\theta'_{M+1})+(\theta_T-\pp(t))\\
    &\le\Par{\frac{8}{1-p}+\frac{16}{2p-1}}\Par{\frac{1}{c\beta^{2p-1}}}^{1/p}.
    \qedhere
\end{align*}
\end{proof}

Suppose $s,t\in W$ are chosen with $\ER_{G[W]}(s,t)=\diam_{\ER}(G[W])$.
\Cref{thm:er_levelset} says that if every $s$-$t$ level set has large
boundary relative to a threshold $c$,
then $\diam_{\ER}(G[W])=\ER_{G[W]}(s,t)$ is small.
The next corollary is its contrapositive:
if $\diam_{\ER}(G[W])$ is large relative to $c$,
then some $s$-$t$ level set has small boundary.

\begin{corollary}
  \label{cor:er_lowcut}
    Let $W\subseteq V$ be such that $G[W]$ is connected,
    let $\frac12<p<1$ and $\beta>0$,
    let $s,t\in W$ satisfy $\ER_{G[W]}(s,t)=\diam_{\ER}(G[W])$,
    and let $\pp$ be the potentials of the unit current from $s$ to $t$ in
    $G[W]$.
    Then some $\theta$ with $\pp(t)<\theta\le\pp(s)$ satisfies
    \[
        \ww(\partial_W S_{\pp}[\theta])
        \le\frac{2\Par{\frac{8}{1-p}+\frac{16}{2p-1}}^{p}}
        {\diam_{\ER}(G[W])^{p}\beta^{2p-1}}
        \cdot\min\Brace{\vol_\beta(S_{\pp}[\theta]),
        \vol_\beta(W\setminus S_{\pp}[\theta])}^{p}.
    \]
\end{corollary}
\begin{proof}
Apply \Cref{thm:er_levelset} with
\[
    c=\frac{2\Par{\frac{8}{1-p}+\frac{16}{2p-1}}^{p}}
    {\diam_{\ER}(G[W])^{p}\beta^{2p-1}}.
\]
If every $\theta$ with $\pp(t)<\theta\le\pp(s)$ satisfied
\eqref{eq:levelset_hyp} for this $c$,
the theorem would give
\begin{align*}
    \ER_{G[W]}(s,t)
    &\le\Par{\frac{8}{1-p}+\frac{16}{2p-1}}\Par{\frac{1}{c\beta^{2p-1}}}^{1/p}\\
    &=\Par{\frac{8}{1-p}+\frac{16}{2p-1}}
    \Par{\frac{\diam_{\ER}(G[W])^{p}}{2\Par{\frac{8}{1-p}+\frac{16}{2p-1}}^{p}}}^{1/p}
    =\frac{\diam_{\ER}(G[W])}{2^{1/p}}
    <\ER_{G[W]}(s,t),
\end{align*}
a contradiction.
Hence some $\theta$ violates \eqref{eq:levelset_hyp},
which is the claim.
\end{proof}

\subsection{The decomposition algorithm}

Given $s,t\in W$ and the potentials $\pp$ of the unit current from $s$ to $t$,
we sort the vertices of $W$ by potential and iterate over the $s$-$t$ level
sets $S_{\pp}[\theta]$ to find the threshold $\theta$ that minimizes
$\ww(\partial_W S_{\pp}[\theta])/\min\{\vol_\beta(S_{\pp}[\theta]),
\vol_\beta(W\setminus S_{\pp}[\theta])\}^{p}$;
\Cref{cor:er_lowcut} bounds the weight of the resulting cut.
This takes $O(|E(G[W])|+|W|\log|W|)$ time once $\pp$ is known.
The recursive algorithm $\ERDalgo$ (\Cref{alg:er_decomp}) cuts along this
level set until every part has effective resistance diameter at most $R$.

\begin{algorithm2e}[t!]
\caption{$\ERDalgo(W,R,p,\beta)$: effective resistance decomposition}
\label{alg:er_decomp}
\DontPrintSemicolon
\KwIn{vertex set $W\subseteq V$ of the weighted graph $G=(V,E,\ww)$,
  diameter bound $R>0$,
  exponent $\frac12<p<1$,
  regularization $\beta>0$}
\KwOut{partition of $W$ into sets $U$ with $\diam_{\ER}(G[U])\le R$}
Find $s,t\in W$ maximizing $\ER_{G[W]}(s,t)$\;
\If{$\ER_{G[W]}(s,t)\le R$}{\Return $\{W\}$\;}
Compute the potentials $\pp\in\R^{W}$ of a unit current from $s$ to $t$ in
$G[W]$,
that is, $\LL_{G[W]}\pp=\vone_s-\vone_t$\;
Find $\theta$ with $\pp(t)<\theta\le\pp(s)$ minimizing
$\ww(\partial_W S_{\pp}[\theta])/\min\{\vol_\beta(S_{\pp}[\theta]),
\vol_\beta(W\setminus S_{\pp}[\theta])\}^{p}$,
where $S_{\pp}[\theta]=\{v\in W:\pp(v)\ge\theta\}$ and
$\vol_\beta(S)=\sum_{v\in S}(\deg_G(v)+\beta)$\;
\Return $\ERDalgo(S_{\pp}[\theta],R,p,\beta)\cup
\ERDalgo(W\setminus S_{\pp}[\theta],R,p,\beta)$\;
\end{algorithm2e}

\subsection{Proof of \Cref{thm:ser_clus_exist} and \Cref{lem:ner_cut}}

\begin{proof}[Proof of \Cref{thm:ser_clus_exist} and \Cref{lem:ner_cut}]
We use $G=(V,E,\ww)$ for the input graph at the root of the recursion and $W$
for the vertex set of the current call of $\ERDalgo$.
Both results run $\ERDalgo(V,R,p,\beta)$ and differ only in the
parameters.
For \Cref{thm:ser_clus_exist} we set
\[
    \beta=\frac{\ww(E)}{n},
    \qquad
    p=1-\frac{1}{\log\gamma},
    \qquad
    R=\frac1\beta\Par{\frac{6\gamma\Par{\frac{8}{1-p}+\frac{16}{2p-1}}^{p}}
    {1-2^{-(1-p)}}}^{1/p};
\]
since $\gamma\ge100$, $\log\gamma\ge4$ and $p\ge\frac34>\frac12$.

For \Cref{lem:ner_cut} the graph $G$ is unweighted.
Then, $\vol_\beta(U)=\beta|U|+\vol_G(U)$.
For given parameters $\beta$ and $p$, the diameter is bounded by
\[
    R=\frac1\beta\Par{\frac{2}{(1-p)\eta}}^{1/p}
    \Par{\frac{8}{1-p}+\frac{16}{2p-1}}
    =O_{p,\eta}\Par{\frac{1}{\beta}}.
\]
Every returned part $U$ has $\diam_{\ER}(G[U])\le R$,
which is the diameter bound of \Cref{lem:ner_cut};
for \Cref{thm:ser_clus_exist} we bound $R$ at the end.

When a call on $W$ splits $W$ into $(U,W\setminus U)$,
we adopt the convention that $U$ is the side with smaller regularized volume,
$\vol_\beta(U)\le\vol_\beta(W\setminus U)$.
The call split because $\diam_{\ER}(G[W])>R$,
along the level set minimizing the ratio of \Cref{alg:er_decomp},
so \Cref{cor:er_lowcut} with the smaller side $U$ gives
\begin{equation}
  \label{eq:split_bound}
    \ww(\partial_W U)
    \le\frac{2\Par{\frac{8}{1-p}+\frac{16}{2p-1}}^{p}}{R^{p}\beta^{2p-1}}
    \vol_\beta(U)^{p}.
\end{equation}

For \Cref{lem:ner_cut}, the choice of $R$ above turns \eqref{eq:split_bound} into
$|\partial_W U|\le(1-p)\eta\beta^{1-p}\vol_\beta(U)^{p}$.
For $0<a\le b$ the mean value theorem gives
$(a+b)^{p}-b^{p}\le pab^{p-1}\le pa^{p}$,
since $b^{p-1}\le a^{p-1}$.
Thus,
\[
    |\partial_W U|
    \le\eta\beta^{1-p}\Par{\vol_\beta(U)^{p}+\vol_\beta(W\setminus U)^{p}
    -\vol_\beta(W)^{p}},
\]
which is $\eta\beta^{1-p}$ times the increase of $\sum_{U'}\vol_\beta(U')^{p}$
over the current parts $U'$ caused by the split.
Summing over all splits,
the edges cut are exactly $E\setminus\bigcup_{i\in[I]}E(G[U_i])$ for the
returned partition $\{U_i\}_{i\in[I]}$,
and the sum telescopes from $\vol_\beta(V)^{p}$ to
$\sum_{i\in[I]}\vol_\beta(U_i)^{p}$,
which is the cut bound of \Cref{lem:ner_cut}.

For \Cref{thm:ser_clus_exist} we employ an amortization argument over the
vertices to prove the loss bound.
At each split we add a charge of $\ww(\partial_W U)/\vol_\beta(U)$ to every
vertex $v\in U$.
Let $\ppsi(v)$ be the total charge on $v$ so far.
Then $\sum_{v\in V}\ppsi(v)\vol_\beta(\{v\})$ always equals the total weight
of the edges cut so far,
because the split $(U,W\setminus U)$ increases it by
\[
    \sum_{v\in U}\frac{\ww(\partial_W U)}{\vol_\beta(U)}\vol_\beta(\{v\})
    =\ww(\partial_W U).
\]
If every vertex ends with $\ppsi(v)\le\frac{1}{3\gamma}$,
the total weight of the cut edges is at most
\begin{equation}
  \label{eq:loss_from_charge}
    \sum_{v\in V}\ppsi(v)\vol_\beta(\{v\})
    \le\frac{\vol_\beta(V)}{3\gamma}
    =\frac{\vol_G(V)+n\beta}{3\gamma}
    =\frac{2\ww(E)+\ww(E)}{3\gamma}
    =\frac{\ww(E)}{\gamma},
\end{equation}
which is the loss bound.
We therefore show that the choice of $R$ gives $\ppsi(v)\le\frac{1}{3\gamma}$
for every $v$.

Fix $v\in V$ and let
\[
    (U_0,W_0\setminus U_0),\ (U_1,W_1\setminus U_1),\ \ldots,\
    (U_{k-1},W_{k-1}\setminus U_{k-1})
\]
be the splits that charge $v$,
listed from the last to the first,
so that $U_i\subseteq W_i\subseteq U_{i+1}$.
Since $v$ is only charged on the smaller side,
$v\in U_i$ for each $i$.
As $U_0$ is the smaller side of $W_0$ and $W_0\subseteq U_1$,
\[
    \vol_\beta(U_0)\le\frac12\vol_\beta(W_0)\le\frac12\vol_\beta(U_1),
\]
and iterating,
\begin{equation}
  \label{eq:charge_doubling}
    \vol_\beta(U_i)\ge2^{i}\vol_\beta(U_0)\ge2^{i}\beta
    \qquad\text{for }0\le i<k,
\end{equation}
where the last step uses $|U_0|\ge1$.
The total charge on $v$ is therefore,
by \eqref{eq:split_bound},
\begin{align*}
    \ppsi(v)
    &=\sum_{i=0}^{k-1}\frac{\ww(\partial_{W_i}U_i)}{\vol_\beta(U_i)}
    \le\frac{2\Par{\frac{8}{1-p}+\frac{16}{2p-1}}^{p}}{R^{p}\beta^{2p-1}}
    \sum_{i=0}^{k-1}\frac{1}{\vol_\beta(U_i)^{1-p}}\\
    &\le\frac{2\Par{\frac{8}{1-p}+\frac{16}{2p-1}}^{p}}{R^{p}\beta^{2p-1}\beta^{1-p}}
    \sum_{i=0}^{k-1}2^{-(1-p)i}
    \le\frac{2\Par{\frac{8}{1-p}+\frac{16}{2p-1}}^{p}}{(R\beta)^{p}}
    \cdot\frac{1}{1-2^{-(1-p)}}
    =\frac{1}{3\gamma},
\end{align*}
using \eqref{eq:charge_doubling} in the second step and the choice of $R$ in
the last.
This proves the loss bound via \eqref{eq:loss_from_charge}.

It remains to bound $R$ for \Cref{thm:ser_clus_exist}.
Substituting $\beta=\ww(E)/n$,
\[
    R=\frac{n}{\ww(E)}\cdot
    \underbrace{(6\gamma)^{1/p}}_{\text{(i)}}\cdot
    \underbrace{\Par{\frac{8}{1-p}+\frac{16}{2p-1}}}_{\text{(ii)}}\cdot
    \underbrace{\Par{\frac{1}{1-2^{-(1-p)}}}^{1/p}}_{\text{(iii)}},
\]
and we bound the three factors with $p=1-1/\log\gamma$ and
$\log\gamma\ge4$.
\begin{enumerate}
  \item[(i)] Since $\frac1p=1+\frac{1}{\log\gamma-1}$,
    \[
        (6\gamma)^{1/p}
        =6\gamma\cdot\exp\Par{\frac{\log6+\log\gamma}{\log\gamma-1}}
        \le6\gamma\cdot\exp\Par{\frac{2+4}{3}}
        \le10^{2}\gamma,
    \]
    because $\frac{\log 6+x}{x-1}$ decreases in $x$ for $x\ge4$.
  \item[(ii)] Substituting $p$,
    \[
        \frac{8}{1-p}+\frac{16}{2p-1}
        =8\log\gamma+\frac{16}{1-2/\log\gamma}
        \le8\log\gamma+32
        \le10^{2}\log\gamma.
    \]
  \item[(iii)] Since $1-2^{-x}\ge x/2$ for $0<x\le1$,
    $\frac{1}{1-2^{-(1-p)}}\le2\log\gamma$,
    and with $\frac1p=1+\frac{1}{\log\gamma-1}$,
    \[
        (2\log\gamma)^{1/p}
        =2\log\gamma\cdot\exp\Par{\frac{\log(2\log\gamma)}{\log\gamma-1}}
        \le2\log\gamma\cdot\exp\Par{\frac{\log8}{3}}
        \le10\log\gamma,
    \]
    because $\frac{\log(2x)}{x-1}$ decreases in $x$ for $x\ge4$.
\end{enumerate}
Combining (i),
(ii) and (iii),
\[
    R\le10^{5}\cdot\frac{n}{\ww(E)}\gamma\log^{2}\gamma,
\]
which is the diameter bound $\rho=O\Par{\frac{n}{\ww(E)}\gamma\log^{2}\gamma}$
of \Cref{thm:ser_clus_exist}.
\end{proof}

\begin{remark}
  \label{rem:small_gamma}
    The proof sets $p=1-1/\log\gamma$,
    which requires $\gamma$ to be large.
    For smaller $\gamma$ one can instead fix $p$ as a constant close to $1$,
    independent of $\gamma$,
    and the same proof gives $\diam_{\ER}(G[U_i])=O(\gamma^{1/p}\cdot n/\ww(E))$
    with the constant depending on $p$.
\end{remark}

%% file: fastpartition.tex
\section{Nearly-linear Time Nested ER Partitioning} \label{sec:partition_fast}
We prove in this section that a $\rho$-nested ER partitioning for any $\rho \ge
\Omega(n/m)$ is constructable in nearly-linear time.

\begin{proposition}\label{prop:nest_er_fast}
    There is an algorithm that, given any weighted graph $G=(V,E,\ww)$ with $n =
    |V|, m=|E|$, computes in time $\tO(m \cdot \polylog(W))$ for $W = \frac{\max_{e \in E}
    \ww_e}{\min_{e \in E} \ww_e}$ a $\rho$-nested ER
    partitioning for any $\rho \ge \cner \cdot \frac{n}{m}$ where $\cner$ is a universal constant.
\end{proposition}

In particular, we show that the one-level ER partitioning in \Cref{lem:ner_cut}
can be computed in nearly-linear time.
\begin{lemma} \label{lem:ner_cut_fast}
    There is an algorithm that
    given an unweighted graph $G=(V,E)$ and
    parameters $\beta\ge1$, $p\in(1/2,1)$, $\eta\in(0,1)$ and $\phi\in(0,1]$,
    runs in time
    $O\Par{\vol_\beta(V)\phi^{-30}\log^{11}\vol_\beta(V)}$
    and with high probability computes a
    partitioning $\{U_i \}_{i \in [I]}$ as defined in \Cref{lem:ner_cut}
    with
    \begin{enumerate}
        \item ER diameter:
            $\diam_{\ER}(G[U_i])\le
            1000\cdot\frac{1}{((1-p)\eta)^{1/p}(1-p)(2p-1)\beta}$,
        \item Cut size:
        \[
            |E \setminus \bigcup_{i \in [I]} E(G[U_i])| \le
            \eta \beta^{1-p} \Brack{\sum_{i \in [I]} \vol_\beta(U_i)^p
            - \sum_{C} \vol_\beta(C)^p}
            +O\Par{\phi\vol_\beta(V)\log^2\vol_\beta(V)},
        \]
        where $C$ ranges over the connected components of $G$.
    \end{enumerate}
\end{lemma}

The algorithm of \Cref{lem:ner_cut_fast} repeatedly asks a PageRank based cut
query on a component of the current graph.
The query either certifies the ER diameter of the component,
or returns a cut whose boundary is sublinear in the regularized volume of its
smaller side,
which the algorithm removes before continuing.
The additional term in the cut size accounts for the edges cut by a
decremental expander decomposition,
which keeps every component expanding so that the PageRank queries are cheap.
We state the decremental expander decomposition in \Cref{subsec:expdecomp},
whose construction and proof are deferred to \Cref{app:expdecomp}.
We give the PageRank based cut queries in \Cref{subsec:dynawalk},
and prove \Cref{lem:ner_cut_fast} and \Cref{prop:nest_er_fast} in
\Cref{subsec:ner_fast_proof}.

\subsection{Decremental Expander Decomposition}
  \label{subsec:expdecomp}

Given an undirected unweighted input graph $G$,
the expansion
shall always be measured against this original graph $G$.
For a regularization parameter $\beta$, which we will choose to be $\beta =
O(\frac{m}{n})$ as in \Cref{prop:nest_er_fast},
we use the $\beta$-regularized degrees $\deg_\beta$ and volumes
$\vol_\beta$ defined in \Cref{sec:prelim}.
In later stages of the algorithm, the graph $G$ is disconnected.
For a component $U$ and a subset $S \subsetneq U$ with $S \neq \emptyset$, we
further define the expansion with respect to the $\beta$-regularized volume to
be
\[
    \phi_\beta(S) = \frac{|\partial S|}{\min\{\vol_\beta(S), \vol_\beta(U
    \setminus S)\}}, \quad
    \phi_\beta(U) = \min_{\emptyset \ne S \subsetneq U} \phi_\beta(S)
\]
At a high level, the data structure keeps every component an expander by pruning:
after each deletion,
a local potential based routine (\Cref{lem:exp_prun}) finds and removes small sets with sparse boundaries.
Once a component has received too many deletions,
it is decomposed from scratch by a static expander decomposition
(\Cref{prop:exp_decomp_static}).
Since pruned sets are never merged back,
the decomposition only refines over time.

The quality and running time of the algorithm depend on
$\log(2+\vol_\beta(V))$,
a logarithmic factor in the $\beta$-regularized volume of the original graph
$G$.
For the choice of $\beta = O(m/n)$, this is simply $O(\log m)$.

We use the following version with single edge deletions, which is simpler to present. 
It maintains an expander decomposition under adaptive deletions that only ever refines, at the price of a polynomially weaker expansion of the components.
\begin{proposition} \label{prop:dec_exp_decomp}
    There is a data structure that, given an undirected unweighted
    graph $G$ and a parameter $\phi\in(0,1]$, maintains a graph $H$ consisting of 
    expander components $\{U_i\}_{i \in [I]}$ that supports adaptive edge
    deletions such that,
    \begin{enumerate}
        \item each $H[U_i]$ has $\phi_\beta(H[U_i]) \ge
            \frac{\phi^3}{10^{10}\log(2+\vol_\beta(V))}$,
        \item the decomposition $\{U_i\}_i$ is a refinement of all previous
            decompositions,
        \item the total number of edges cut,
        excluding given edge deletions by
            the data structure, is at most $O(\phi \vol_\beta(V) \log^2
            \vol_\beta(V))$.
    \end{enumerate}
    The algorithm initializes in the time of
    \Cref{prop:exp_decomp_static} on $G$ plus $O(\vol_\beta(V))$,
    and for $q$
    deletions has total update time $O(q\phi^{-6}\log^3\vol_\beta(V))$ plus
    the time of \Cref{prop:exp_decomp_static} on inputs of total volume
    $O(\vol_\beta(V)\log\vol_\beta(V)+q\phi^{-1})$.
    All guarantees above are correct with high probability throughout all
    operations.
\end{proposition}
The data structure in \Cref{prop:dec_exp_decomp},
and the proof of the proposition are given in \Cref{app:expdecomp}.

\subsection{Decremental PageRank on Expanders}
  \label{subsec:dynawalk}

We now give the random walk probability based routine that either
produces a cut or a diameter certificate.
This routine maintains PageRank vectors
on the expander decompositions of \Cref{prop:dec_exp_decomp}.

\begin{lemma}
  \label{lem:dyn_oracle}
    Given fixed parameters $\eta \in (0,1), p \in (1/2,1), \beta \ge 1$
    and $\phi\in(0,1]$,
    there is a deterministic data structure that maintains an unweighted
    undirected graph $H$ under adaptive batches of edge deletions with
    associated connected component splits,
    and that upon a query of a representative vertex of some component $U$
    with $\phi_\beta(H[U])\ge\phi$
    either certifies
    \[
        \diam_{\ER}(H[U])
        \le 1000\cdot\frac{1}{\eta^{1/p}(1-p)(2p-1)\beta},
    \]
    or returns a nonempty set $S \subsetneq U$
    with $\vol_\beta(S) \le \frac{1}{2} \vol_\beta(U)$,
    $|S|\le O(\phi^{-2})$ and regularized conductance satisfying
    \[
        |\partial_H S|
        \le
        \eta \beta^{1-p} \vol_\beta(S)^p.
    \]
    The total cost of $q$ queries is
    \[
        O\Par{\Par{\vol_\beta(V)\phi^{-10} + q\phi^{-6}}\log n},
    \]
    plus $O(\vol_\beta(S)\log n)$ for each returned set $S$ and
    $O(\log n)$ per vertex of each new component reported by an update.
\end{lemma}

We first define the walks.
All degrees below are the frozen degrees $\deg_\beta(v)$
of the input graph $G$,
and $\DD_\beta$ is the diagonal matrix of these degrees.
For the current graph $H$ on the fixed vertex set $V$,
define the lazy walk transition matrix
\[
    \PP_H \defeq \II_V - \frac{1}{2}\DD_\beta^{-1}\LL_H.
\]
This matrix is row-stochastic: from $v$, the walk traverses each incident edge with probability $\frac{1}{2\deg_\beta(v)}$,
and otherwise stays at $v$.
In particular, deleting an edge moves its transition probability to the self-loop at each endpoint,
while $\DD_\beta$ remains fixed.
For a restart probability $\alpha\in(0,1)$,
consider a variant of PageRank with transition matrix $\PP_H$
that stops before each step with probability $\alpha$,
so that the expected number of steps is $\frac{1}{\alpha}$.
We define the stopped-walk matrix $\KK_\alpha$ by
\[
    \KK_\alpha
    \defeq \frac{1}{2}\sum_{t=0}^{\infty}(1-\alpha)^t\PP_H^t\DD_\beta^{-1}
    = \frac{1}{2}[\II-(1-\alpha)\PP_H]^{-1}\DD_\beta^{-1},
\]
so that $\KK_\alpha(v,s)$ is the probability that the stopped walk from $v$
ends at $s$,
divided by $2\alpha\deg_\beta(s)$.
Since $H$ is undirected,
$\deg_\beta(v)\PP_H^t(v,s)=\deg_\beta(s)\PP_H^t(s,v)$ for every $t$,
so $\KK_\alpha$ is symmetric and $\KK_\alpha(v,s)$ is also the probability
that the stopped walk from $s$ ends at $v$,
divided by $2\alpha\deg_\beta(v)$.
Thus the column $\KK_\alpha\vone_s$ is the degree-normalized distribution
of the stopped walk from $s$.

For each source $s\in V$, we write $\hh_s\in\R_{\ge0}^V$ for
the sparse approximation to $\KK_\alpha\vone_s$ by our dynamic PageRank.
The data structure obtains $\hh_s$ by approximating the stopping probabilities
$2\alpha\KK_\alpha\DD_\beta\vone_s$, and dividing by $2\alpha\deg_\beta(s)$.
The entry at $v$ of this vector is the probability that the stopped walk
from $v$ ends at $s$.

\begin{definition}[Approximate PageRank vectors]
  \label{def:approx_pr}
    For a restart probability $\alpha\in(0,1)$ and the current graph $H$,
    vectors $\hh_s\in\R^V_{\ge0}$ for $s\in V$ are
    \emph{approximate PageRank vectors} if every $s\in V$ satisfies
    the following.
    \begin{enumerate}
      \item \label{item:apr_lower} Lower approximation:
        $0\le\hh_s\le\KK_\alpha\vone_s$ entrywise.
      \item \label{item:apr_err} Additive error:
        \begin{equation}
          \label{eq:dyn_pagerank}
            \norm{\hh_s - \KK_\alpha \vone_s}_\infty
            \le \frac{\alpha}{500 \beta}.
        \end{equation}
      \item \label{item:apr_mass} Bounded mass:
        $\sum_{v \in V} \deg_\beta(v) \hh_s(v)\le\frac{1}{2\alpha}$.
    \end{enumerate}
\end{definition}

The following data structure maintains approximate PageRank vectors
for all sources at once under edge deletions.
By maintaining approximations within thresholds based on $\alpha/ \beta$,
it obtains costs within small overhead of the regularized volume
and number of deletions.

\begin{lemma}
  \label{lem:dyn_pagerank}
    For a restart probability $\alpha\le\frac{1}{8}$,
    there is a deterministic data structure that maintains,
    under edge deletions to $H$,
    vectors $\hh_s$ for all $s\in V$ such that after each deletion
    \begin{itemize}
      \item every $\hh_s$ is an approximate PageRank vector with restart
        probability $\alpha$ (\Cref{def:approx_pr});
      \item every $\hh_s$ is supported on the connected component of $s$ in $H$.
    \end{itemize}
    For $q$ deletions,
    the total time is $O((\vol_\beta(V)\alpha^{-4}+q\alpha^{-5})\log n)$,
    and the vectors $\hh_s$ change in
    $O(\alpha^{-4}\vol_\beta(V)\beta^{-1}+q\alpha^{-5}\beta^{-1})$ entries
    in total.
\end{lemma}

Note that the dynamic PageRank data structure in \Cref{lem:dyn_pagerank} neither depends on the expansion nor requires the graph to be connected. 

Our algorithm is based on the reverse push PageRank algorithm by \cite{ZhangLG16}.
For a fixed target $t\in V$, reverse push maintains an estimate
$\zz_t$ and a residual $\rr_t$, initialized to $\vzero$ and $\vone_t$,
respectively, with the invariant
\begin{equation}
  \label{eq:reversepush}
    2\alpha\KK_\alpha\DD_\beta\vone_t = \zz_t+2\alpha\KK_\alpha\DD_\beta\rr_t.
\end{equation}
This is the invariant of \cite[(3)]{ZhangLG16}. 
Multiplying it by $\II-(1-\alpha)\PP_H$ gives the equivalent form in their Lemma~3:
\[
    \alpha\vone_t+(1-\alpha)\PP_H\zz_t-\zz_t=\alpha\rr_t.
\]
A reverse push at $v$ makes the simultaneous updates
\[
\begin{aligned}
    \zz_t &\leftarrow \zz_t+\alpha\rr_t(v)\vone_v,\\
    \rr_t &\leftarrow \rr_t-\rr_t(v)\vone_v
        +(1-\alpha)\rr_t(v)\PP_H\vone_v.
\end{aligned}
\]
where each edge $e = (u,v)$ contributes
$\frac{(1-\alpha)\rr_t(v)}{2\deg_\beta(u)}$ to $\rr_t(u)$.
The update preserves \eqref{eq:reversepush} since $2\alpha\KK_\alpha\DD_\beta[\II-(1-\alpha)\PP_H]=\alpha\II$.
As $2\alpha\KK_\alpha\DD_\beta$ is nonnegative and row-stochastic,
the invariant
also gives $\norm{2\alpha\KK_\alpha\DD_\beta\vone_t-\zz_t}_\infty
    \le \norm{\rr_t}_\infty$.
When $\rr_t$ is nonnegative, $\zz_t$ is an entrywise lower approximation
to the reverse PageRank column.

We maintain all vectors for all targets together in sparse matrices
$\ZZ_\alpha,\YY_\alpha\in\R_{\ge0}^{V\times V}$, with
$\ZZ_\alpha\vone_t=\zz_t$ and
\begin{equation}
  \label{eq:pageranktarget}
    \YY_\alpha
    \defeq \alpha\II+(1-\alpha)\PP_H\ZZ_\alpha,
    \qquad
    \hh_t(v)=\frac{\ZZ_\alpha(v,t)}{2\alpha\deg_\beta(t)}.
\end{equation}
Thus $\ZZ_\alpha(v,t)$ estimates the probability that the stopped walk
from $v$ ends at $t$.
The entry $\YY_\alpha(v,t)$ gives the estimation for one extra step.
In particular, the residual of $t$ is $(\YY_\alpha-\ZZ_\alpha)\vone_t=\alpha\rr_t.$
Initially $\ZZ_\alpha=\vzero$ and $\YY_\alpha=\alpha\II$.
We preserve \eqref{eq:pageranktarget} exactly during updates, so
\[
    2\alpha\KK_\alpha\DD_\beta-\ZZ_\alpha
    = 2\KK_\alpha\DD_\beta(\YY_\alpha-\ZZ_\alpha).
\]
Consequently, once the residual is nonnegative, we have
$\vzero\le\ZZ_\alpha\le2\alpha\KK_\alpha\DD_\beta$ and
$\vzero\le\hh_t\le\KK_\alpha\vone_t$, entrywise.
During edge deletions the residual can have either sign.
Our dynamic algorithm uses buffered downward and upward corrections to restore its nonnegativity and accuracy.
The algorithm is presented in Algorithm~\ref{alg:dyn_pagerank}.

\begin{algorithm2e}[t!]
\caption{Decremental PageRank}
\label{alg:dyn_pagerank}
\DontPrintSemicolon
\Pro{\textsc{Initialize}}{
    $\tau \gets \frac{\alpha^4}{1000}$, $\ZZ \gets 0$, $\YY \gets \alpha \II$\;
    $\textsc{RevPush}$\;
}
\Pro{\textsc{Delete(e=(u,v))}}{
    \For{each $t$ with $\ZZ(u,t) \ne 0$ or $\ZZ(v,t) \ne 0$}{
        \[
        \YY(a,t)\gets\YY(a,t)+\frac{1-\alpha}{2\deg_\beta(a)}(\ZZ(a,t)-\ZZ(b,t))
        \quad\text{for }(a,b)\in\{(u,v),(v,u)\}.
        \]
        \;
    }
    Update walk matrix $\PP_H$ and $\textsc{RevPush}$\;
}
\Pro{$\textsc{RevPush}$}{
    \While{exists $v,t$ with $\ZZ_{\alpha}(v,t) > \YY_{\alpha}(v,t)$}{
        \begin{equation} \label{eq:z_update}
        \ZZ(v,t) \gets
        \begin{cases}
            0 & (\YY_{\alpha}(v,t) < 2\tau), \\
            \YY_{\alpha}(v,t) - \tau & (\YY_{\alpha}(v,t) \ge 2\tau)
        \end{cases}
        \end{equation}
        \;
        $\YY_\alpha \gets (1-\alpha)\PP_H \Delta \ZZ(v,t)$ and update $\hh_t(v)$ by \eqref{eq:pageranktarget}\;
    }
    \While{exists $v,t$ with $\YY_{\alpha}(v,t) - \ZZ_{\alpha}(v,t) > 4\tau / \alpha$}{
        Perform the same updates as in the loop above\;
    }
}
\end{algorithm2e}

We first state the invariants of dynamic PageRank
(Algorithm~\ref{alg:dyn_pagerank}).

\begin{lemma} \label{lem:pr_z}
    For a restart probability $0<\alpha\le\frac{1}{8}$ and regularization
    $\beta\ge1$,
    Algorithm~\ref{alg:dyn_pagerank} maintains the following invariants
    under edge deletions to $H$.
    \begin{itemize}
      \item the residual relation \eqref{eq:pageranktarget} between $\YY$,
        $\ZZ$ and the vectors $\hh_t$;
      \item $\ZZ\vone\le\vone$ and $\vone^\top\DD_\beta\ZZ\le\vone^\top\DD_\beta$;
      \item the same two bounds for $\YY$.
    \end{itemize}
\end{lemma}

\begin{proof}
Set $\tau=\frac{\alpha^4}{1000}$.
At the start,
$\ZZ=\vzero$ and $\YY=\alpha\II$ satisfy \eqref{eq:pageranktarget} and the
four bounds.

The bounds on $\YY$ follow from those on $\ZZ$ and \eqref{eq:pageranktarget}.
Since $\PP_H\ge\vzero$,
$\PP_H\vone=\vone$ and $\vone^\top\DD_\beta\PP_H=\vone^\top\DD_\beta$,
\eqref{eq:pageranktarget} gives
\[
    \YY\ge\vzero
    \qquad\text{whenever}\qquad
    \ZZ\ge\vzero,
\]
and
\[
    \YY\vone=\alpha\vone+(1-\alpha)\PP_H\ZZ\vone,
\]
\[
    \vone^\top\DD_\beta\YY=\alpha\vone^\top\DD_\beta+(1-\alpha)\vone^\top\DD_\beta\ZZ,
\]
so $\ZZ\vone\le\vone$ gives
\[
    \YY\vone\le\vone,
\]
and $\vone^\top\DD_\beta\ZZ\le\vone^\top\DD_\beta$ gives
\[
    \vone^\top\DD_\beta\YY\le\vone^\top\DD_\beta.
\]
It remains to check \eqref{eq:pageranktarget} and the bounds on $\ZZ$ after
each step.

Every step preserves \eqref{eq:pageranktarget}.
\begin{itemize}
  \item Changing $\ZZ(v,t)$ by $\Delta$ changes $(1-\alpha)\PP_H\ZZ$ by
    $(1-\alpha)\Delta\PP_H\vone_v\vone_t^\top$,
    which is exactly the update of $\YY$ in \textsc{RevPush}.
  \item Deleting $e=(u,v)$ moves $\frac{1}{2\deg_\beta(u)}$
    from the transition $u\to v$ to the self loop at $u$,
    and symmetrically at $v$,
    so $\PP_H$ changes by
    \[
        \frac{1}{2\deg_\beta(u)}(\vone_u\vone_u^\top-\vone_u\vone_v^\top)
        +\frac{1}{2\deg_\beta(v)}(\vone_v\vone_v^\top-\vone_v\vone_u^\top),
    \]
    and $(1-\alpha)$ times this change applied to $\ZZ$ is exactly the
    update of rows $u$ and $v$ of $\YY$ in \textsc{Delete}.
\end{itemize}

Every step preserves the bounds on $\ZZ$.
\begin{itemize}
  \item \textsc{Delete} does not change $\ZZ$.
  \item In the first loop of \textsc{RevPush},
    \eqref{eq:z_update} replaces $\ZZ(v,t)>\YY(v,t)\ge0$ by $0$ or by
    $\YY(v,t)-\tau<\ZZ(v,t)$,
    so $\ZZ$ decreases entrywise and stays nonnegative,
    which preserves both bounds.
    When the first loop ends,
    $\ZZ\le\YY$ entrywise.
  \item In the second loop,
    the case $\YY(v,t)<2\tau$ of \eqref{eq:z_update} does not happen because
    \[
        \YY(v,t)>\ZZ(v,t)+\frac{4\tau}{\alpha}\ge4\tau.
    \]
    So the step replaces $\ZZ(v,t)$ by $\YY(v,t)-\tau$,
    below the current $\YY(v,t)$;
    the propagation only increases $\YY$ and changes no other entry of $\ZZ$,
    so $\ZZ\le\YY$ persists.
    Entrywise $\ZZ\le\YY$ and \eqref{eq:pageranktarget} give
    \[
        \ZZ\vone\le\YY\vone=\alpha\vone+(1-\alpha)\PP_H\ZZ\vone,
    \]
    so at a vertex $v$ maximizing $(\ZZ\vone)_v$ we get
    \[
        (\ZZ\vone)_v\le\alpha+(1-\alpha)(\ZZ\vone)_v,
    \]
    that is $\ZZ\vone\le\vone$;
    in the same way
    \[
        \vone^\top\DD_\beta\ZZ\le\vone^\top\DD_\beta\YY
        =\alpha\vone^\top\DD_\beta+(1-\alpha)\vone^\top\DD_\beta\ZZ
    \]
    gives $\vone^\top\DD_\beta\ZZ\le\vone^\top\DD_\beta$.
\end{itemize}
\end{proof}

The invariants give the correctness of the maintained vectors.

\begin{lemma} \label{lem:pr_corr}
 Run Algorithm~\ref{alg:dyn_pagerank} under edge deletions to $H$
 with restart probability $0<\alpha\le\frac{1}{8}$ and regularization
 $\beta\ge1$.
 The vectors $\hh_s$ are approximate PageRank vectors (\Cref{def:approx_pr})
 for every $s \in V$
 upon termination of each of the subroutines.
\end{lemma}

\begin{proof}
Set $\tau=\frac{\alpha^4}{1000}$.
By \eqref{eq:z_update},
every entry of $\ZZ$ is $0$ or at least $\tau$
after each assignment.

In the first loop,
$\ZZ(v,t)$ drops to $0$ from a value at least $\tau$,
or drops by $\ZZ(v,t)-\YY(v,t)+\tau>\tau$;
in the second loop it rises by
$\YY(v,t)-\tau-\ZZ(v,t)>(\frac{4}{\alpha}-1)\tau$.
By \Cref{lem:pr_z},
$\sum_{v,t}\deg_\beta(v)\ZZ(v,t)$
stays between $0$ and $\vol_\beta(V)$,
and $\deg_\beta(v)\ge1$,
so each loop runs at most $\vol_\beta(V)/\tau$ times.

At the return of \textsc{RevPush},
$\ZZ$ is close to $2\alpha\KK_\alpha\DD_\beta$,
and none of its entries satisfies either loop condition, so
\[
    \vzero\le\YY-\ZZ\le\frac{4\tau}{\alpha}\vone\vone^\top.
\]
By \eqref{eq:pageranktarget},
$\YY-\ZZ=\alpha\II-[\II-(1-\alpha)\PP_H]\ZZ$,
and $2\alpha\KK_\alpha\DD_\beta=\alpha[\II-(1-\alpha)\PP_H]^{-1}$,
so
\[
    2\alpha\KK_\alpha\DD_\beta-\ZZ=2\KK_\alpha\DD_\beta(\YY-\ZZ).
\]
The matrix $2\KK_\alpha\DD_\beta=\sum_{k\ge0}(1-\alpha)^k\PP_H^k$ is
nonnegative with all row sums $\frac{1}{\alpha}$,
hence
\[
    \vzero\le2\alpha\KK_\alpha\DD_\beta-\ZZ\le\frac{4\tau}{\alpha^{2}}\vone\vone^\top.
\]

The three items of \Cref{def:approx_pr} follow.
Dividing column $t$ by $2\alpha\deg_\beta(t)$,
and using $\hh_t(v)=\frac{\ZZ(v,t)}{2\alpha\deg_\beta(t)}$,
gives $\KK_\alpha(v,t)\ge\hh_t(v)$ and
\[
    \KK_\alpha(v,t)-\hh_t(v)
    \le
\frac{\frac{4\tau}{\alpha^{2}}}{2\alpha\deg_\beta(t)}
    =
\frac{2\tau}{\alpha^{3}\deg_\beta(t)}
    \le
\frac{\alpha}{500\beta}
\]
for all $v,t$,
by the choice of $\tau$ and $\deg_\beta(t)\ge\beta$;
these are the first two items with $s=t$.
For the third item,
\Cref{lem:pr_z} gives
\[
    \sum_{v\in V}\deg_\beta(v)\hh_t(v)
    =
\frac{(\vone^\top\DD_\beta\ZZ)_t}{2\alpha\deg_\beta(t)}
    \le
\frac{\deg_\beta(t)}{2\alpha\deg_\beta(t)}
    =
\frac{1}{2\alpha}.
\]
\end{proof}

Next we bound the number of changes to $\ZZ$ and $\YY$,
and in turn the total runtime.
We start by showing that $\ZZ$ changes at most about as much as $\YY$ does.

\begin{lemma} \label{lem:pr_entry}
    Run Algorithm~\ref{alg:dyn_pagerank} under edge deletions to $H$
    with restart probability $0<\alpha\le\frac{1}{8}$ and regularization
    $\beta\ge1$.
    Let $\ZZ^{(k)}$, $\YY^{(k)}$ be the matrices after the $k$-th change
    of an entry of $\ZZ$ or of $\YY$,
    where $\ZZ^{(0)}=\YY^{(0)}=\vzero$ and
    the assignment $\YY\gets\alpha\II$
    in \textsc{Initialize} counts as the first change (so $\YY^{(1)} = \alpha \II$).
    Then for all $v,t\in V$
    \[
        \sum_{k \ge 1}  |\ZZ^{(k)}(v,t) - \ZZ^{(k-1)}(v,t)|
        \le \frac{2}{2-\alpha} \sum_{k \ge 1}  |\YY^{(k)}(v,t) - \YY^{(k-1)}(v,t)|.
    \]
\end{lemma}

\begin{proof}
Set $\tau=\frac{\alpha^4}{1000}$.
Let $z_0=0,z_1,\dots,z_N$ be the successive values of $\ZZ(v,t)$,
and let $w_i$ be the value of $\YY(v,t)$ right before $z_i$ is assigned,
with $w_0=0$.
By \eqref{eq:z_update},
$z_i=0$ if $w_i<2\tau$ and $z_i=w_i-\tau$ otherwise.
Since the $w_i$ are a subsequence of the values taken by $\YY(v,t)$,
the triangle inequality gives
\[
    \sum_{i=1}^{N}|w_i-w_{i-1}|
    \le\sum_{k\ge1}|\YY^{(k)}(v,t)-\YY^{(k-1)}(v,t)|.
\]

Each step of $z$ is at most the step of $w$ plus $\tau$ at a change of sign.
If $z_{i-1}$ and $z_i$ are both $0$ or both positive,
then $|z_i-z_{i-1}|\le|w_i-w_{i-1}|$.
If exactly one of them is $0$,
the $w$ belonging to it is below $2\tau$ and the other $z$ is its $w$ minus
$\tau$,
so
\[
    |z_i-z_{i-1}|
    =\max\{w_{i-1},w_i\}-\tau
    <|w_i-w_{i-1}|+\tau.
\]

The changes of sign are paid by the steps of $w$ that start them.
An index $i$ with $z_{i-1}=0<z_i$ comes from the second loop of
\textsc{RevPush},
since the first loop needs $\YY(v,t)<\ZZ(v,t)=0$,
which \Cref{lem:pr_z} excludes by $\YY\ge\vzero$.
This means $w_i>\frac{4\tau}{\alpha}$ and $w_{i-1}<2\tau$,
so
\[
    |w_i-w_{i-1}|>\Bigl(\frac{4}{\alpha}-2\Bigr)\tau.
\]
Every index with $z_{i-1}>0=z_i$ is preceded by such an index,
so the number of sign changes is at most twice the
number of indices with $z_{i-1}=0<z_i$.
Summing then gives
\[
    \sum_{i=1}^{N}|z_i-z_{i-1}|
    \le\Bigl(1+\frac{2}{4/\alpha-2}\Bigr)\sum_{i=1}^{N}|w_i-w_{i-1}|
    =\frac{2}{2-\alpha}\sum_{i=1}^{N}|w_i-w_{i-1}|.
\]
\end{proof}

\begin{proof}[Proof of \Cref{lem:dyn_pagerank}]
Set $\tau=\frac{\alpha^4}{1000}$.
\Cref{lem:pr_corr} gives that the $\hh_s$ are approximate PageRank vectors
(\Cref{def:approx_pr}),
and that at the return of \textsc{Initialize} or \textsc{Delete},
$\vzero\le\ZZ\le2\alpha\KK_\alpha\DD_\beta$.
Also, as $\PP_H$ and in turn $\KK_\alpha$ are block-diagonal on the
connected components of $H$,
$\ZZ(v,s)=0$ if $v$ and $s$ are in different components.

Let $\zeta$ be the total weighted variation of $\ZZ$ over the whole run,
\[
\zeta
\defeq
\sum_{v,t}\deg_\beta(v)\sum_{k\ge1}|\ZZ^{(k)}(v,t)-\ZZ^{(k-1)}(v,t)|,
\]
with $\ZZ^{(k)},\YY^{(k)}$ as in \Cref{lem:pr_entry}.
Multiplying \Cref{lem:pr_entry} by $\deg_\beta(v)$
and summing over $v,t$ gives that $\zeta$ is at most
$\frac{2}{2-\alpha}$ times the weighted variation of $\YY$.

The changes to $\YY$ in turn happen in three ways:
\begin{itemize}
\item
The assignment $\YY\gets\alpha\II$ contributes
$\alpha\sum_t\deg_\beta(t)=\alpha\vol_\beta(V)$.
\item
A change of $\ZZ(v,t)$ by $\Delta$ changes $\YY(u,t)$ by
$(1-\alpha)\PP_H(u,v)\Delta$ for $u=v$ and for each neighbor $u$ of $v$,
which contributes in total
\[
    (1-\alpha)|\Delta|\sum_u\deg_\beta(u)\PP_H(u,v)
    =(1-\alpha)\deg_\beta(v)|\Delta|
\]
by $\vone^\top\DD_\beta\PP_H=\vone^\top\DD_\beta$;
summed over all changes this is $(1-\alpha)\zeta$.
\item
The deletion of an edge $uv$ changes $\YY(u,t)$ by
$\frac{(1-\alpha)(\ZZ(u,t)-\ZZ(v,t))}{2\deg_\beta(u)}$
and $\YY(v,t)$ by the opposite quantity with $\deg_\beta(v)$,
so it contributes in total
\[
    (1-\alpha)\sum_t|\ZZ(u,t)-\ZZ(v,t)|\le2
\]
by $\ZZ\vone\le\vone$ (\Cref{lem:pr_z}).
\end{itemize}

Hence
\[
    \zeta\le\frac{2}{2-\alpha}\bigl(\alpha\vol_\beta(V)+(1-\alpha)\zeta+2q\bigr),
\]
and $1-\frac{2}{2-\alpha}(1-\alpha)=\frac{\alpha}{2-\alpha}$ gives
\[
    \zeta\le2\vol_\beta(V)+\frac{4q}{\alpha}.
\]
Since every change of an entry $\ZZ(v,t)$ has magnitude at least $\tau$,
and $\deg_\beta(v)\ge\beta$,
the number of changes to $\ZZ$ is at most
\[
    \frac{\zeta}{\tau\beta}
    \le\frac{1000\alpha^{-4}}{\beta}\Bigl(2\vol_\beta(V)+\frac{4q}{\alpha}\Bigr).
\]

The running time follows similarly.
We store the nonzero entries of $\ZZ$ and $\YY$,
and the entries violating a loop condition of \textsc{RevPush},
in balanced search trees,
so every access costs $O(\log n)$.
A change of $\ZZ(v,t)$ updates at most $\deg_\beta(v)$ entries of $\YY$,
so all the work of \textsc{RevPush} is $O(\frac{\zeta}{\tau}\log n)
=O((\vol_\beta(V)\alpha^{-4}+q\alpha^{-5})\log n)$;
a deletion additionally touches the at most $\frac{1}{\tau}=1000\alpha^{-4}$
nonzero entries of two rows of $\ZZ$ (by $\ZZ\vone\le\vone$),
and \textsc{Initialize} costs $O(n\log n)$ beyond its \textsc{RevPush}.
\end{proof}

We now use the potentials to certify either cuts or diameter.
For a vector $\gg$ on a vertex set $U$ and a threshold $\theta$, write
\[
    S_{\gg}[\theta]\defeq\{a\in U:\gg(a)\ge\theta\}
\]
for the upper level set.
We first show some unconditional statements that do not depend on expansion.

\begin{lemma}
  \label{lem:pr_flux}
The matrix $\KK_\alpha$ is block diagonal on the connected components of $H$,
and the block of a connected component $U$ is
$[(1-\alpha)\LL_{H[U]}+2\alpha\DD_\beta]^{-1}$.
    For every $s\in V$ and every $S\subseteq V$,
    \[
        \Bigl|\sum_{\substack{ab\in\partial_H S\\a\in S}}
            \bigl(\KK_\alpha(a,s)-\KK_\alpha(b,s)\bigr)\Bigr|
        \le\frac{1}{1-\alpha}.
    \]
\end{lemma}

\begin{proof}
Substituting $\PP_H=\II-\frac12\DD_\beta^{-1}\LL_H$ into
$\KK_\alpha=\frac12[\II-(1-\alpha)\PP_H]^{-1}\DD_\beta^{-1}$ gives
\[
    \KK_\alpha=[(1-\alpha)\LL_H+2\alpha\DD_\beta]^{-1}.
\]
The matrix $(1-\alpha)\LL_H+2\alpha\DD_\beta$ is block diagonal on the
connected components of $H$,
so its inverse $\KK_\alpha$ is,
with the stated blocks.

Multiplying $[(1-\alpha)\LL_H+2\alpha\DD_\beta]\KK_\alpha\vone_s=\vone_s$ out
gives
\[
    \LL_H\KK_\alpha\vone_s
    =\frac{1}{1-\alpha}\bigl(\vone_s-2\alpha\DD_\beta\KK_\alpha\vone_s\bigr).
\]
Sum the entries $a\in S$ of both sides:
on the left,
edges inside $S$ cancel and only the boundary edges remain,
so
\[
    \sum_{\substack{ab\in\partial_H S\\a\in S}}
        \bigl(\KK_\alpha(a,s)-\KK_\alpha(b,s)\bigr)
    =\frac{1}{1-\alpha}\Bigl(\vone_s(S)-\sum_{a\in S}2\alpha\deg_\beta(a)\KK_\alpha(a,s)\Bigr),
\]
where $\vone_s(S)\in\{0,1\}$ indicates $s\in S$.

Since $\KK_\alpha\ge\vzero$
and $2\alpha\vone^\top\DD_\beta\KK_\alpha=\vone^\top$,
\[
    0\le\sum_{a\in S}2\alpha\deg_\beta(a)\KK_\alpha(a,s)\le1,
\]
so the bracket on the right lies in $[-1,1]$,
and the sum has absolute value at most $\frac{1}{1-\alpha}$.
\end{proof}

On a connected graph whose conductance is at least $2\sqrt{\alpha}$,
quadratic forms in $\KK_\alpha$ provide effective resistance estimates.

\begin{lemma}
  \label{lem:pr_er}
    Let $H$ be a connected graph with $\phi_\beta(H)\ge2\sqrt{\alpha}$.
    Then for all $u,v\in V$
    \[
        \ER_{H}(u,v)
        \le2\bigl(\KK_\alpha(u,u)+\KK_\alpha(v,v)-2\KK_\alpha(u,v)\bigr).
    \]
\end{lemma}

\begin{proof}
Cheeger's inequality (\Cref{lem:cheeger}, with regularized degrees)
and $\phi_\beta(H)\ge2\sqrt{\alpha}$
give,
on the subspace $\{\yy:\vone^\top\DD_\beta\yy=0\}$,
\[
    2\alpha\DD_\beta
    \preceq\frac{\phi_\beta(H)^2}{2}\DD_\beta
    \preceq\LL_H,
\]
and therefore,
on the same subspace,
\[
    (1-\alpha)\LL_H+2\alpha\DD_\beta
    \preceq2\LL_H.
\]

Now consider the vector $\cchi_{u,v}=\vone_u-\vone_v$,
which is orthogonal to the all-ones vector $\vone$.
By \Cref{lem:pr_flux},
$\KK_\alpha=[(1-\alpha)\LL_H+2\alpha\DD_\beta]^{-1}$.
For a positive definite matrix $\MM$,
the quadratic form of its inverse has the variational form
\[
    \cchi_{u,v}^\top\MM^{-1}\cchi_{u,v}
    =\max_{\yy}\bigl(2\cchi_{u,v}^\top\yy-\yy^\top\MM\yy\bigr),
\]
and for $\MM=2\LL_H$ the same maximum,
over all $\yy$,
equals $\frac12\cchi_{u,v}^\top\LL_H^{\dagger}\cchi_{u,v}$
and is attained at $\yy=\frac12\LL_H^{\dagger}\cchi_{u,v}$ up to multiples
of $\vone$,
which may be chosen to satisfy $\vone^\top\DD_\beta\yy=0$.
Restricting the maximum for $\MM=(1-\alpha)\LL_H+2\alpha\DD_\beta$ to this
subspace and applying the previous display,
we get
\[
    \cchi_{u,v}^\top\KK_\alpha\cchi_{u,v}
    \ge\frac12\cchi_{u,v}^\top\LL_H^{\dagger}\cchi_{u,v},
\]
which expanded gives the desired inequality.
\end{proof}

The query finds the cut by sweeping the level sets of a stored potential.
The following sweep argument is that of \Cref{thm:er_levelset} in
\Cref{sec:ser_cluster}.

\begin{lemma}
  \label{lem:sweep}
    For a connected component $U$ of $H$ and a vector $\gg$ on $U$,
    if for a sweep lower bound $\theta_0<\max_{a\in U}\gg(a)$ we have
    \begin{itemize}
      \item $\vol_\beta(S_{\gg}[\hat\theta])\le\frac{1}{2}\vol_\beta(U)$
        for every $\hat\theta$ with $\theta_0<\hat\theta\le\max_{a\in U}\gg(a)$;
      \item for every $\hat\theta$ with $\theta_0<\hat\theta\le\max_{a\in U}\gg(a)$
        \[
            \sum_{\substack{ab\in\partial_H S_{\gg}[\hat\theta]\\a\in S_{\gg}[\hat\theta]}}
            \bigl(\gg(a)-\gg(b)\bigr)\le3;
        \]
      \item for a norm parameter $\frac{1}{2}<p<1$ and a threshold $0<\eta\le1$,
        \[
        \max_{a\in U}\gg(a)-\theta_0>100\cdot\frac{1}{\eta^{1/p}(1-p)(2p-1)\beta},
        \]
    \end{itemize}
    then some $\theta$ with $\theta_0<\theta\le\max_{a\in U}\gg(a)$ has
    $|\partial_H S_{\gg}[\theta]|\le\eta\beta^{1-p}\vol_\beta(S_{\gg}[\theta])^p$.
\end{lemma}

\begin{proof}
We sweep downwards from $\theta=\max_{a\in U}\gg(a)$ toward $\theta_0$,
and show that the sweep meets a threshold with the required boundary before
it reaches $\theta_0$.

A level set with a large boundary grows when the threshold drops a little.
Fix $\theta_0<\hat\theta\le\max_{a\in U}\gg(a)$ with
\[
    |\partial_H S_{\gg}[\hat\theta]|>\eta\beta^{1-p}\vol_\beta(S_{\gg}[\hat\theta])^p,
\]
so $|\partial_H S_{\gg}[\hat\theta]|>0$.
Every boundary edge $ab$ with $a\in S_{\gg}[\hat\theta]$ has $\gg(a)-\gg(b)>0$,
and these differences sum to at most $3$,
so fewer than $\frac12|\partial_H S_{\gg}[\hat\theta]|$ of them exceed
$\frac{6}{|\partial_H S_{\gg}[\hat\theta]|}$,
and at least $\frac12|\partial_H S_{\gg}[\hat\theta]|$ boundary edges,
counted with multiplicity,
have $\gg(b)\ge\hat\theta-\frac{6}{|\partial_H S_{\gg}[\hat\theta]|}$.
Their outer endpoints lie in
\[
    S_{\gg}\Bigl[\hat\theta-\frac{6}{|\partial_H S_{\gg}[\hat\theta]|}\Bigr]
    \setminus S_{\gg}[\hat\theta],
\]
and carry at least $\frac12|\partial_H S_{\gg}[\hat\theta]|$ edges of $H$.
So by $\deg_\beta(a)\ge\deg_H(a)+\beta$,
\[
    \vol_\beta\Bigl(S_{\gg}\Bigl[\hat\theta-\frac{6}{|\partial_H S_{\gg}[\hat\theta]|}\Bigr]\Bigr)
    \ge\vol_\beta(S_{\gg}[\hat\theta])+\frac12|\partial_H S_{\gg}[\hat\theta]|+\beta.
\]

The sweep produces a sequence of such drops:
starting from $\theta=\max_{a\in U}\gg(a)$,
as long as the current $\theta$ has $\theta>\theta_0$ and
$|\partial_H S_{\gg}[\theta]|>\eta\beta^{1-p}\vol_\beta(S_{\gg}[\theta])^p$,
replace $\theta$ by $\theta-\frac{6}{|\partial_H S_{\gg}[\theta]|}$;
each drop adds at least $\beta$ to a volume bounded by $\vol_\beta(U)$,
so there are finitely many drops.
We bound the total size of the drops by grouping them by the volumes of the
level sets.
We place a drop at scale $j\ge0$ if
$\vol_\beta(S_{\gg}[\theta])\in[2^j\beta,2^{j+1}\beta)$
at the threshold $\theta$ before the drop.

A drop at scale $j$ has boundary size
\[
    |\partial_H S_{\gg}[\theta]|
    >\eta\beta^{1-p}(2^j\beta)^p
    =\eta\beta2^{jp},
\]
so its size is less than $\frac{6}{\eta\beta2^{jp}}$.
By the growth bound above,
the drop increases the volume by at least
\[
    \frac12|\partial_H S_{\gg}[\theta]|+\beta
    \ge\beta\Bigl(1+\frac{\eta}{2}2^{jp}\Bigr).
\]
As this volume is nondecreasing along the sweep,
the drops of a scale are consecutive,
and all but the last of them leave the volume below $2^{j+1}\beta$,
so there are at most
\[
    1+\frac{2^j}{1+\frac{\eta}{2}2^{jp}}
\]
such drops.
Multiplying the count by the size bound and summing over the scales
gives that the drops total less than
\[
    \frac{6}{\eta\beta}\sum_{j\ge0}
    \Bigl(2^{-jp}+\frac{2^{j(1-p)}}{1+\frac{\eta}{2}2^{jp}}\Bigr).
\]

We now bound the sums of these two series,
using $1-2^{-x}\ge\frac{x}{2}$ and $2^{x}-1\ge\frac{x}{2}$ for $0<x\le1$:
\begin{enumerate}
\item
The first is $\frac{1}{1-2^{-p}}\le\frac{2}{p}\le4$.
\item For the second,
let $j_0$ be the least $j$ with $\frac{\eta}{2}2^{jp}\ge1$,
so that $\frac{2}{\eta}\le2^{j_0p}<\frac{4}{\eta}$.
The terms with $j<j_0$ are at most $2^{j(1-p)}$ and sum to at most
\[
    \frac{2^{j_0(1-p)}}{2^{1-p}-1}
    \le\frac{2}{1-p}\Bigl(\frac{4}{\eta}\Bigr)^{\frac{1-p}{p}}
    \le\frac{8}{1-p}\eta^{-\frac{1-p}{p}}.
\]
The terms with $j\ge j_0$ are at most $\frac{2}{\eta}2^{j(1-2p)}$ and sum to
at most
\[
    \frac{2}{\eta}\cdot\frac{2^{j_0(1-2p)}}{1-2^{1-2p}}
    \le\frac{4}{(2p-1)\eta}\Bigl(\frac{2}{\eta}\Bigr)^{\frac{1-2p}{p}}
    \le\frac{4}{2p-1}\eta^{-\frac{1-p}{p}}.
\]
\end{enumerate}
Since $\eta\le1$ and $(1-p)(2p-1)\le\frac{1}{8}$,
the drops sum to less than
\[
    \frac{6}{\eta\beta}\,\eta^{-\frac{1-p}{p}}
    \Bigl(4+\frac{8}{1-p}+\frac{4}{2p-1}\Bigr)
    \le\frac{96}{\eta^{1/p}(1-p)(2p-1)\beta}
    <\max_{a\in U}\gg(a)-\theta_0.
\]
So every threshold the sweep visits exceeds $\theta_0$,
and the sweep stops only because the current $\theta$,
with $\theta_0<\theta\le\max_{a\in U}\gg(a)$,
meets the requirement.
\end{proof}

\begin{algorithm2e}[t!]
\caption{Cut query on dynamic PageRank}
\label{alg:dyn_oracle}
\DontPrintSemicolon
\Pro{$\textsc{Query}(U)$}{
    $\rho = 1000 / \eta^{1/p}(1-p)(2p-1)\beta$\;
    If $|U|=1$, \Return{\textsc{Diameter}}\;
    \If{$\vol_\beta(U) \ge \frac{\beta}{2\alpha}$}{
        \If{there is $s \in U$ with $\hh_s(s) \ge \frac{1}{5} \cdot \rho$}{
            Sweep in decreasing order of $\hh_s$ till $2/\beta$\;
        }
    }
    \Else{
        Compute the entries $\KK_\alpha(a,b)$, $a,b\in U$, as the inverse of
        $(1-\alpha)\LL_{H[U]}+2\alpha\DD_\beta$ restricted to $U$, by Gaussian
        elimination\;
        \If{$\max_{u,v \in U} (\KK_\alpha(u,u) - \KK_\alpha(u,v) - \KK_\alpha(v,u) +\KK_\alpha(v,v)) > \frac{1}{2} \cdot \rho$}
        {
            Let $u,v$ be a maximizing pair, let $\gg = \KK_\alpha\vone_u - \KK_\alpha\vone_v$ on $U$,
            and let $\theta$ be the largest value
            of $\gg$ with $\vol_\beta(S_{\gg}[\theta]) \ge \frac{1}{2}
            \vol_\beta(U)$\;
            Flip the signs $\gg \gets -\gg,\theta \gets -\theta$, if $\theta$ is closer to
            the maximum value of $\gg$ than the minimum\;
            Sweep in decreasing order of $\gg$ till $\theta$\;
        }
    }
    In both cases, if a sweep is performed, \Return{$S$ with $|\partial_H
    S|\le\eta\beta^{1-p}\vol_\beta(S)^p$};
    otherwise \Return{\textsc{Diameter}}\;
}
\end{algorithm2e}

The data structure keeps, for every current component,
a max-heap of the diagonal entries of the stored potentials,
so that a query can find the source with the largest one right away.
A query on a component is answered based on the volume of the component:
\begin{itemize}
\item
A large component is handled through the single source at the top of the
heap.
If its diagonal entry is small, every pair of vertices is close in effective
resistance (\Cref{lem:pr_er}), and the diameter is certified.
If it is large, the potential of that source is high at the source and low
on most of the component, so sweeping its level sets downward finds one with
a sparse boundary (\Cref{lem:sweep}).
\item
In a small component the stopped walk mixes before it stops, so every
diagonal entry is large and says nothing about distances.
Such a component has few vertices, so the stored potentials are not needed:
the stopped-walk matrix of the component is computed exactly, and we look at
the pair of vertices that are furthest apart in the sense of the quadratic
form of \Cref{lem:pr_er}.
If even this pair is close, the diameter is certified.
Otherwise we sweep the difference of their two columns, starting from its
median level set and going toward whichever end is further away, so that the
swept sets stay on the smaller side; the sweep again finds a sparse level set
(\Cref{lem:sweep}), which has few vertices because the component itself is
small.
\end{itemize}
The next lemma states the guarantees of one query.

\begin{lemma}
  \label{lem:dyn_query}
    Let $U$ be a connected component of $H$ with $\phi_\beta(H[U])\ge\phi$,
    and let the vectors $\hh_s$ be approximate PageRank vectors
    (\Cref{def:approx_pr}) with restart probability $\alpha=\frac{\phi^2}{10}$.
    Then $\textsc{Query}(U)$ of Algorithm~\ref{alg:dyn_oracle} returns,
    in time $O(\alpha^{-3}+\log n)$,
    plus $O(\vol_\beta(S)\log n)$ if it returns a set $S$,
    either
    \begin{enumerate}
      \item \label{item:dq_diam} \textsc{Diameter}, only if
        $\diam_{\ER}(H[U])\le\frac{1000}{\eta^{1/p}(1-p)(2p-1)\beta}$, or
      \item \label{item:dq_cut} $S\subsetneq U$ with $1\le|S|<\frac{1}{2\alpha}=5\phi^{-2}$
        and $\vol_\beta(S)\le\frac{1}{2}\vol_\beta(U)$ whose boundary satisfies
        \[
            |\partial_H S|
            \le
            \eta\beta^{1-p}\vol_\beta(S)^p.
        \]
    \end{enumerate}
\end{lemma}

\begin{proof}
\Cref{item:dq_diam} holds trivially for singletons,
which have ER diameter $0$.

Since every $\hh_s$ is an approximate PageRank vector with restart
probability $\alpha\le\frac{1}{10}$,
\Cref{item:apr_err} of \Cref{def:approx_pr}
applied to $s$ and $a\in U$ gives
\[
    0\le\KK_\alpha(a,s)-\hh_s(a)\le\frac{\alpha}{500\beta}\le\frac{1}{5000\beta}
\]
for all $a,s\in U$.

Since $H[U]$ is connected with
$\phi_\beta(H[U])\ge\phi\ge2\sqrt{\alpha}$ by $\alpha=\frac{\phi^2}{10}$,
\Cref{lem:pr_er} (to the graph $H[U]$ and $u,v\in U$) gives
\[
    \ER_{H[U]}(u,v)\le2\bigl(\KK_\alpha(u,u)+\KK_\alpha(v,v)-2\KK_\alpha(u,v)\bigr).
\]

In the large branch,
the heap top $s$ maximizes $\hh_a(a)$ over $a\in U$.
The test on $\hh_s(s)$ gives, for every $a\in U$,
\[
    \KK_\alpha(a,a)
    \le
\hh_a(a)+\frac{1}{5000\beta}
    \le
\frac{200}{\eta^{1/p}(1-p)(2p-1)\beta}+\frac{1}{5000\beta},
\]

and with $\KK_\alpha(u,v)\ge0$,
for all $u,v\in U$,
\[
    \ER_{H[U]}(u,v)
    \le2(\KK_\alpha(u,u)+\KK_\alpha(v,v))
    \le\frac{800}{\eta^{1/p}(1-p)(2p-1)\beta}+\frac{1}{1250\beta}
    \le\frac{1000}{\eta^{1/p}(1-p)(2p-1)\beta},
\]
using $\frac{1}{\eta^{1/p}(1-p)(2p-1)\beta}\ge\frac{8}{\beta}$,
which holds since $(1-p)(2p-1)\le\frac{1}{8}$ and $\eta\le1$.

In the small branch,
the entries $\KK_\alpha(a,b)$ for $a,b\in U$ are exact by \Cref{lem:pr_flux},
so the test on the maximizing pair gives \Cref{item:dq_diam}:
for all $u,v\in U$,
\[
    \ER_{H[U]}(u,v)
    \le\frac{1000}{\eta^{1/p}(1-p)(2p-1)\beta}.
\]

The large branch satisfies the hypotheses of \Cref{lem:sweep}.
Here $\gg=\hh_s$ and $\theta_0=\frac{2}{\beta}$.
Since $U$ is the connected component of $s$,
\Cref{lem:dyn_pagerank} gives that $\hh_s$ is supported on $U$,
so $\gg$ is a vector on $U$.
For the first hypothesis,
fix $\theta>\frac{2}{\beta}$.
\Cref{item:apr_mass} of \Cref{def:approx_pr} (applied to $s$) gives
\[
    \frac{2}{\beta}\vol_\beta(S_{\gg}[\theta])
    <\sum_a\deg_\beta(a)\hh_s(a)
    \le\frac{1}{2\alpha},
\]
so $\vol_\beta(S_{\gg}[\theta])<\frac{\beta}{4\alpha}\le\frac{1}{2}\vol_\beta(U)$
by the branch condition $\vol_\beta(U)\ge\frac{\beta}{2\alpha}$,
and $|S_{\gg}[\theta]|<\frac{1}{4\alpha}$ by $\deg_\beta\ge\beta$.
For the second hypothesis,
fix such a level set $S=S_{\gg}[\theta]$.
Since $\alpha\le\frac{1}{10}$ gives $\frac{1}{1-\alpha}\le\frac{10}{9}$,
we apply \Cref{lem:pr_flux} (to this $s$ and $S$),
together with the additive error $\frac{\alpha}{500\beta}$ on every entry
(\Cref{item:apr_err}),
and get
\[
    \sum_{\substack{ab\in\partial_H S\\a\in S}}\bigl(\hh_s(a)-\hh_s(b)\bigr)
    \le\sum_{\substack{ab\in\partial_H S\\a\in S}}
        \bigl(\KK_\alpha(a,s)-\KK_\alpha(b,s)\bigr)+\frac{\alpha|\partial_H S|}{500\beta}
    \le\frac{10}{9}+\frac{1}{2000}
    <3,
\]
using $|\partial_H S|\le\vol_\beta(S)<\frac{\beta}{4\alpha}$.
For the third hypothesis,
with the norm parameter $p$ and the threshold $\eta$ of the statement,
the test on $\hh_s(s)$ gives
\[
    \max_{a\in U}\gg(a)-\theta_0
    \ge\hh_s(s)-\frac{2}{\beta}
    >\frac{200}{\eta^{1/p}(1-p)(2p-1)\beta}-\frac{2}{\beta}
    \ge\frac{100}{\eta^{1/p}(1-p)(2p-1)\beta},
\]
which also shows $\theta_0<\max_{a\in U}\gg(a)$.

The small branch satisfies the hypotheses of \Cref{lem:sweep}.
Here the branch condition $\vol_\beta(U)<\frac{\beta}{2\alpha}$ gives
$|U|<\frac{1}{2\alpha}$ by $\deg_\beta\ge\beta$,
$\gg=\pm(\KK_\alpha\vone_u-\KK_\alpha\vone_v)$ restricted to $U$ is a vector
on $U$,
and $\theta_0$ is the final $\theta$.
For the first hypothesis,
by the choice of $\theta$,
every $\theta'>\theta$ has $\vol_\beta(S_{\gg}[\theta'])<\frac{1}{2}\vol_\beta(U)$,
and every $\theta'<\theta$ has
$\vol_\beta(\{a:\gg(a)\le\theta'\})\le\frac{1}{2}\vol_\beta(U)$
since $\{a:\gg(a)\le\theta'\}$ is the complement of a level set
$S_{\gg}[\theta'']$ with $\theta''\le\theta$;
the latter sets are the upper level sets of $-\gg$ above $-\theta$,
so the hypothesis holds for the pair $(\gg,\theta)$ finally used.
For the second hypothesis,
fix a level set $S$ above $\theta$.
Since $\frac{1}{1-\alpha}\le\frac{10}{9}$,
we apply \Cref{lem:pr_flux} twice (to $s=u$ and to $s=v$, both with this $S$),
and get an outward sum of at most $\frac{20}{9}<3$.
For the third hypothesis,
with the norm parameter $p$ and the threshold $\eta$ of the statement,
the sign choice gives
$\max_a\gg(a)-\theta\ge\frac{1}{2}(\max_a\gg(a)-\min_a\gg(a))$,
and $\max_a\gg(a)-\min_a\gg(a)\ge\gg(u)-\gg(v)$,
so the test on the maximizing pair gives
\[
    \max_a\gg(a)-\theta
    \ge\frac{\KK_\alpha(u,u)+\KK_\alpha(v,v)-2\KK_\alpha(u,v)}{2}
    >\frac{250}{\eta^{1/p}(1-p)(2p-1)\beta},
\]
which also shows $\theta_0<\max_a\gg(a)$.

The returned set has the guarantees of \Cref{item:dq_cut}.
In either branch we apply \Cref{lem:sweep}
(to $U$, $\gg$, $\theta_0$ as above and the $p,\eta$ of the statement)
and get a level set $S=S_{\gg}[\theta']$ with $\theta'>\theta_0$
and $|\partial_H S|\le\eta\beta^{1-p}\vol_\beta(S)^p$;
\textsc{Sweep} returns the first such set along the distinct values of $\gg$,
which are exactly the level sets $S_{\gg}[\theta']$ with $\theta'>\theta_0$.
It is nonempty,
has $\vol_\beta(S)\le\frac{1}{2}\vol_\beta(U)$,
hence $S\ne U$,
and $|S|<\frac{1}{4\alpha}$ or $|S|\le|U|<\frac{1}{2\alpha}$.

The time is as stated.
The large branch reads the top of the heap of $U$ and enumerates the entries
of $\hh_s$ in decreasing order from the value-ordered tree of column $s$,
stopping at the returned set $S$,
and scans the edges of the vertices added to $S$,
at most $\vol_\beta(S)$ of them,
so it costs $O(1+\vol_\beta(S)\log n)$.
The small branch inverts a matrix of order $|U|<\frac{1}{2\alpha}$,
which has at most $\vol_\beta(U)<\frac{\beta}{2\alpha}$ nonzero off-diagonal
entries that are read from the adjacency lists of $H$,
scans the $O(\alpha^{-2})$ pairs,
sorts fewer than $\frac{1}{2\alpha}$ values,
computes the volumes of the level sets along the sorted order,
and scans the edges of the vertices added to $S$,
so it costs $O(\alpha^{-3}+\vol_\beta(S)\log n)$.
\end{proof}

\begin{proof}[Proof of \Cref{lem:dyn_oracle}]
The data structure is Algorithm~\ref{alg:dyn_oracle} with
$\alpha=\frac{\phi^2}{10}\le\frac{1}{10}$.
Each update applies its deletions to Algorithm~\ref{alg:dyn_pagerank},
so by \Cref{lem:dyn_pagerank} the vectors $\hh_s$ are approximate PageRank
vectors (\Cref{def:approx_pr}) whenever a query is made,
and \Cref{lem:dyn_query} gives the guarantees of every query,
with $|S|<\frac{1}{2\alpha}=5\phi^{-2}$.

The heap of a component $U$ contains exactly the $s\in U$ with their
current $\hh_s(s)$:
a vertex enters the heap of its component when that component is reported as new,
leaves its old heap at the same time,
and every change of $\hh_s(s)$ updates its handle.
Hence the top of the heap maximizes $\hh_s(s)$ over $U$.
The deletions and insertions cost $O(\log n)$ per vertex of a reported component,
and handle updates cost $O(\log n)$ per change of an entry of some $\hh_s$,
which is within the work of \Cref{lem:dyn_pagerank}.

Since the total number of deletions is at most $m\le\vol_\beta(V)$,
\Cref{lem:dyn_pagerank} bounds the work of Algorithm~\ref{alg:dyn_pagerank} by
$O(\vol_\beta(V)\alpha^{-5}\log n)=O(\vol_\beta(V)\phi^{-10}\log n)$,
and \Cref{lem:dyn_query} bounds the work of the queries by
$O(q(\alpha^{-3}+\log n))=O(q\phi^{-6}\log n)$
plus $O(\vol_\beta(S)\log n)$ for each returned set $S$.

\end{proof}

\subsection{Proof of nearly-linear time nested ER partitioning}
  \label{subsec:ner_fast_proof}

We prove first \Cref{lem:ner_cut_fast}.

\begin{proof}[Proof of \Cref{lem:ner_cut_fast}]
    We start by describing the algorithm.
    In particular, we show how to combine the two data structures from above to
    generate small ER cuts satisfying the conditions in
    \Cref{lem:ner_cut,lem:ner_cut_fast}.
    Throughout, we write
    \[
        \rho\defeq 1000 \cdot\frac{1}{((1-p)\eta)^{1/p}(1-p)(2p-1)\beta}
    \]
    for the diameter bound of \Cref{lem:dyn_oracle} with threshold $(1-p)\eta$
    in place of $\eta$.

    \paragraph{The full data structure and algorithm.}
    We maintain a decremental expander decomposition from
    \Cref{prop:dec_exp_decomp} with expansion parameter $\phi$, which
    maintains a graph $H \subseteq G$ under edge deletions.
    By \Cref{prop:dec_exp_decomp},
    every component $U$ of $H$ has $\phi_\beta(H[U])\ge\frac{\phi^3}{10^{10}\log(2+\vol_\beta(V))}$
    at all times.
    Thus, on the same graph $H$ we maintain the ER cut query data structure of
    \Cref{lem:dyn_oracle} with parameters $(1-p)\eta$, $p$, $\beta$ and
    expansion $\frac{\phi^3}{10^{10}\log(2+\vol_\beta(V))}$ in place of $\phi$ and set
    the restart probability by $\alpha=\frac{\phi^6}{10^{21}\log^2(2+\vol_\beta(V))}$.

    After the initialization of \Cref{prop:dec_exp_decomp},
    we pass its cut edges to the cut query data structure and query every
    component of $H$.
    An edge update only affects a single component $U$ of the graph $H$.
    Suppose a query on $U$ returns an ER cut with set $S \subsetneq U$.
    The data structure in \Cref{prop:dec_exp_decomp} processes edge deletions from
    $\partial_H S$ one by one.
    The edges removed by an update and further removed by the decremental expander
    data structure are propagated to the cut query data structure, together with
    the resulting components of $H$.
    In particular, if a component $U$ is refined into multiple components after
    the update by the expander data structure, we query for ER cuts for all these
    affected components.
    Once a component is certified to have diameter $\rho$, we no longer
    touch this component.
    Otherwise, this process is continued on each uncertified component in the
    expander decomposition.
    The algorithm stops when every component of $H$ is certified and
    returns the components $\{U_i\}_{i\in[I]}$ of $H$.

    The algorithm is guaranteed to terminate, since a query either certifies its
    component, which is never queried again, or deletes at least one edge.

    \paragraph{ER diameter bound.}
    Since every returned component $U_i$ was certified by a query,
    \Cref{lem:dyn_oracle} gave $\diam_{\ER}(H[U_i])\le\rho$ at the time.
    We claim that $G[U_i] = H[U_i]$.
    Every deleted edge crosses, at the time of its deletion,
    a cut of the component containing it.
    Since the decomposition only refines afterwards by
    \Cref{prop:dec_exp_decomp}, no deleted edge lies inside a final component.
    Thus, the deleted edges are exactly $E\setminus\bigcup_{i\in[I]}E(G[U_i])$
    and $H[U_i]=G[U_i]$ at the end.

    \paragraph{Number of cut edges.}
    There are two types of cut edges: edges cut by the expander data structure,
    and edges in $\partial_H S$ for a set $S$ returned by an ER cut query.

    By \Cref{prop:dec_exp_decomp}, the total number of expander partitioning cut
    edges is at most
    \[
        O(\phi\vol_\beta(V)\log^2\vol_\beta(V)),
    \]
    giving us the second term in the bound.

    For the other, we follow the proof of \Cref{lem:ner_cut} in \Cref{sec:ser_cluster}.
    A set $S$ returned by a query on the component $U$ has
    $\vol_\beta(S)\le\frac12\vol_\beta(U)$ and,
    by \Cref{lem:dyn_oracle} with threshold $(1-p)\eta$,
    $|\partial_H S|\le(1-p)\eta\beta^{1-p}\vol_\beta(S)^{p}$.
    For $0<a\le b$ the mean value theorem gives
    $(a+b)^{p}-b^{p}\le pab^{p-1}\le pa^{p}$,
    since $b^{p-1}\le a^{p-1}$.
    Thus,
    \[
        |\partial_H S|
        \le\eta\beta^{1-p}\Par{\vol_\beta(S)^{p}+\vol_\beta(U\setminus S)^{p}
        -\vol_\beta(U)^{p}}.
    \]
    Consider the same potential $\Phi(H) = \beta^{1-p}
    \sum_{U'}\vol_\beta(U')^{p}$ over the current components $U'$ of $H$ as used
    in the proof of \Cref{prop:nest_er_exist}.
    We shall bound the number of cut edges through the total increase of the
    potential.
    Since $p<1$, the potential never decreases when the components are refined,
    and the components after the deletion of $\partial_H S$,
    including the cuts that the expander data structure makes during these
    deletions, refine $\{S,U\setminus S\}$.
    Hence each returned set $S$ increases the potential by at least
    \[
        \beta^{1-p} \cdot \Par{\vol_\beta(S)^{p}+\vol_\beta(U\setminus
        S)^{p}-\vol_\beta(U)^{p}}.
    \]
    Since the expander decomposition data structure also gives refinements, the
    cuts from this data structure do not decrease the potential.
    Summing over all returned sets,
    the potential telescopes and gives, for the final $H$ with components
    $\{U_i\}_{i \in [I]}$,
    the total potential change of 
    \[
        \Phi(H) - \Phi(G) \le \beta^{1-p} (\sum_{i \in [I]} \vol_\beta(U_i)^p - \sum_C\vol_\beta(C)^{p}),
    \]
    where $C$ ranges over the initial connected components of $G$.
    Thus, after multiplying by $\eta$, we obtain the first term in the cut size
    bound.

    \paragraph{Total work.}
    For each set $S$ returned by the algorithm, at least $|\partial_H S| \ge 1$
    edges are deleted from $H$ at the time.
    Thus, there can be at most $m$ cut queries where a set is returned.
    At every given time, there can be at most $m+1$ non-trivial
    components.
    Each component can be certified at most once.
    Thus, the total number of cut queries is bounded by $q \le 2m+1 \le
    \vol_\beta(V)$ for $\beta \ge 1$.
    Since there are $m \le \vol_\beta(V)$ edges, both the dynamic expander
    partitioning and cut query data structures receive at most $m$ deletions.

    By \Cref{prop:dec_exp_decomp} and the running time of
    \Cref{prop:exp_decomp_static}, the expander data structure takes time
    \begin{align*}
        &O\Par{\vol_\beta(V)\phi^{-1}\log^4\vol_\beta(V)}
        +O\Par{m\phi^{-6}\log^3\vol_\beta(V)}
        \\
        &+O\Par{\Par{\vol_\beta(V)\log\vol_\beta(V)+m\phi^{-1}}
            \phi^{-1}\log^4\vol_\beta(V)}
        \\
        =& O\Par{\vol_\beta(V)\phi^{-6}\log^5\vol_\beta(V)}.
    \end{align*}
    Note that the cut query data structure runs with expansion
    $\frac{\phi^3}{10^{10}\log(2+\vol_\beta(V))}$.
    Then, \Cref{lem:dyn_oracle} bounds the running time for the deletions and the
    $q\le\vol_\beta(V)$ queries by
    \[
        O\Par{\vol_\beta(V)\phi^{-30}\log^{11}\vol_\beta(V)},
    \]
    plus $O(\vol_\beta(S)\log n)$ per returned set $S$ and $O(\log n)$ per
    vertex moved into a new heap.

    As a returned set $S$ always has smaller $\beta$-regularized volume, it
    follows that a vertex can appear in such a set at most
    $\log_2\vol_\beta(V)$ times.
    Thus, $\sum_S\vol_\beta(S)\le\vol_\beta(V)\log_2\vol_\beta(V)$.

    For every new component,
    the cut query data structure moves the vertices of the component from the
    max-heap of their old component into a new max-heap
    (see the proof of \Cref{lem:dyn_oracle}).
    For a cut of a component,
    only the vertices of the side of smaller $\beta$-regularized volume are
    moved into a new heap, while the other side keeps its heap.
    Thus, a vertex can be moved to a new heap at most $\log_2 \vol_\beta(V)$
    times by updates caused by cut queries.
    The total number of vertices moved to a new heap by a static expander
    decomposition is at most the volume of its input,
    which totals $O(\vol_\beta(V)\log\vol_\beta(V)+m\phi^{-1})$ over all static
    expander decompositions by the proof of \Cref{prop:dec_exp_decomp}.
    Thus, the heap updates cost
    $O(\vol_\beta(V)\phi^{-1}\log^2\vol_\beta(V))$ in total.

    All the remaining bookkeeping work is subsumed by the total work above.
    Therefore, the total time is $O\Par{\vol_\beta(V)\phi^{-30}\log^{11}\vol_\beta(V)}$.

    \paragraph{High probability guarantee.}
    The cut query data structure of \Cref{lem:dyn_oracle} is
    deterministic.
    The only randomized steps are the calls of \Cref{prop:exp_decomp_static}
    inside \Cref{prop:dec_exp_decomp}.
    By the proof of \Cref{prop:dec_exp_decomp} there are at most
    $n+2m\le\vol_\beta(V)$ such calls.
    Each of them is correct with high probability.
    Thus a union bound gives that
    all guarantees of \Cref{prop:dec_exp_decomp},
    and all the hypotheses of \Cref{lem:dyn_oracle} at every query,
    hold with high probability.
    This completes the proof.
\end{proof}

\begin{proof}[Proof of \Cref{prop:nest_er_fast}]
We run Algorithm~\ref{alg:nerp_exist} with \Cref{lem:ner_cut_fast} in
place of \Cref{lem:ner_cut}, and follow the proofs of \Cref{prop:nest_er_exist}
and \Cref{lem:ner_cut_fast}.
We assume $n \le m$, so that $\beta = \frac{m}{n} \ge 1$.

\paragraph{The full algorithm.}

We follow the notation of the proof of \Cref{prop:nest_er_exist}:
$\hG_0 \defeq \hG$ is the unit weight copy of $G$.
At iteration $j$ of Algorithm~\ref{alg:nerp_exist}, for $j = 1, \ldots, \floor{\log_2 W} + 1$,
it first turns $\hG_{j-1}$ into $\hG'_j$ by removing the edges crossing the partition,
and then into $\hG_j$ by removing the sets $F_i$ inserted in this iteration with
$f_j \defeq \sum_i |F_i|$.

The partition of iteration $j$ is computed by one call of
\Cref{lem:ner_cut_fast} on the unweighted graph $\hG_{j-1}$ with parameters
\[
    \beta = \frac{m}{n}, \quad
    p = \frac{3}{4}, \quad
    \eta = \frac{1}{100}, \quad
    \phi = \frac{c_0}{\log(2W) \log^2(3m)},
\]
where $c_0 \le 1$ is a universal constant, which we fix below.
The $\beta$-regularized volumes are measured in $\hG_{j-1}$.
Let $\gP_j$ be the partition of $V$ into the connected components of $\hG_j$,
and let $\gP'_j$ be the partition returned in iteration $j$.
Note that $\gP_j$ refines $\gP'_j$, which also refines $\gP_{j-1}$.

The algorithm differs from Algorithm~\ref{alg:nerp_exist} only in how the
partition of an iteration is computed.
Thus, the same proof of \Cref{prop:nest_er_exist} shows all required conditions
of nested ER partitioning except the ER diameter bound and the total number of
cut edges.

\paragraph{ER diameter bound.}
\Cref{lem:ner_cut_fast} with $p = \frac{3}{4}$ and $\eta =
\frac{1}{100}$ gives for every part
\[
    \diam_{\ER}(\hK_i)
    \le 1000 \cdot \frac{400^{4/3} \cdot 8}{\beta}
    \le 10^{8} \cdot \frac{n}{m}.
\]
Thus, the quality $\rho \ge \cner \frac{n}{m}$ for sufficiently large $\cner$,
provided that $|\bigcup_{i \in [I]} F_i| \ge \frac{1}{2} m$.
Every edge that is never cut is inserted into some $F_i$ as in the proof of
\Cref{prop:nest_er_exist},
so it suffices to show that at most $\frac{1}{2} m$ edges are cut in total.

\paragraph{Number of cut edges.}
In every iteration there are two types of cut edges:
edges cut by the expander data structure inside \Cref{lem:ner_cut_fast},
which is the second term of its cut size bound,
and edges cut by ER cut queries, which is the first term.
Let $c_j$ be the number of edges cut in iteration $j$ and $C \defeq \sum_j c_j$.

Since $\vol_\beta(V) = \beta n + 2|E(\hG_{j-1})| \le 3m$ in every iteration,
the second terms sum over the $\floor{\log_2 W} + 1 \le \log_2(2W)$ iterations to
at most $O(\phi \cdot m \log(2W) \log^2(3m)) \le \frac{1}{8} m$ for a small
enough universal constant $c_0$ in the choice of $\phi$.

For the first terms,
consider the same potential
\[
    \Phi_j(\gP) = \beta^{1/4} \sum_{U \in \gP} \vol_\beta(U)^{3/4}
\]
as used in the proof of \Cref{prop:nest_er_exist},
where in $\Phi_j$ the regularized volume $\vol_\beta(U) = \beta|U| +
\vol_{\hG_j}(U)$ is measured in $\hG_j$.

By \Cref{lem:ner_cut_fast} applied to $\hG_{j-1}$,
whose components are $\gP_{j-1}$,
with $\eta = \frac{1}{100}$ and $\beta^{1-p} = \beta^{1/4}$,
the first term of iteration $j$ is
$\frac{1}{100} \Par{\Phi_{j-1}(\gP'_j) - \Phi_{j-1}(\gP_{j-1})}$.
We shall bound the sum of these terms through the total change of the
potential.
Since $\gP_j$ refines $\gP'_j$ and $p < 1$, $\Phi_{j-1}(\gP'_j) \le \Phi_{j-1}(\gP_j)$.
Going from $\hG_{j-1}$ to $\hG_j$ removes $c_j + f_j$ edges.
This lowers the regularized volumes of the parts of $\gP_j$ by $2(c_j + f_j)$
in total.
Since $x^{3/4} - (x')^{3/4} \le \frac{3}{4}(x - x')(x')^{-1/4}$ for $0 < x' \le
x$ and $\vol_\beta(U) \ge \beta$,
\[
    \Phi_{j-1}(\gP_j) - \Phi_j(\gP_j)
    \le \beta^{1/4} \cdot \frac{3}{4} \beta^{-1/4} \cdot 2(c_j + f_j)
    = \frac{3}{2}(c_j + f_j).
\]
Hence, with $\Phi_j(\gP) \le \beta^{1/4} \sum_{v \in V} (\beta + \deg_G(v))^{3/4} \le
3m$ for every $j$ and $\gP$ as in the proof of \Cref{prop:nest_er_exist},
and $\sum_j f_j \le m$ by the disjointness of $F_i$'s,
\begin{align*}
    \sum_j \Par{\Phi_{j-1}(\gP'_j) - \Phi_{j-1}(\gP_{j-1})}
    &\le \sum_j \Par{\Phi_j(\gP_j) - \Phi_{j-1}(\gP_{j-1})}
    + \frac{3}{2} \sum_j (c_j + f_j)
    \\
    &\le 3m + \frac{3}{2}(C + m).
\end{align*}

Altogether,
\[
    C \le \frac{1}{100} \Par{\frac{9}{2} m + \frac{3}{2} C} + \frac{1}{8} m,
    \quad\text{so}\quad
    C \le \frac{0.17}{0.985} m \le \frac{1}{2} m,
\]
and $|\bigcup_{i \in [I]} F_i| = m - C \ge \frac{1}{2} m$.

\paragraph{Total work.}
The run time of each iteration is dominated by the call of
\Cref{lem:ner_cut_fast} on $\hG_{j-1}$.
Since $\vol_\beta(V) \le 3m$, each iteration takes time 
\[
    O\Par{m \phi^{-30} \log^{11}(3m)}
    = O\Par{m \log^{30}(2W) \log^{71} m}.
\]
Over the $\floor{\log_2 W} + 1$ iterations the total time is
$O\Par{m \log^{31}(2W) \log^{71} m} = \tO(m \cdot \polylog(W))$.
The factor $\log^{31}(2W)$ comes from the choice of $\phi$,
which charges the cuts of the expander data structure of every iteration
against the same cut size budget $\frac{1}{8} m$.

\paragraph{High probability guarantee.}
Each call of \Cref{lem:ner_cut_fast} succeeds with high probability.
Thus a union bound over the $\max\{m,\floor{\log_2 W} + 1\}$ calls gives that all of them
succeed with high probability.
\end{proof}

%% file: appendix_expdecomp.tex
\section{Decremental Expander Decomposition}
  \label{app:expdecomp}

Here we state the modified expander pruning
data structure of \Cref{prop:dec_exp_decomp} and its proof.
Throughout, $\phi_\beta$ is as in \Cref{subsec:expdecomp},
the expansion is measured against the original graph $G$,
and we write $L=10^{9}\log(2+\vol_\beta(V))$ for the scale of the potentials
of the pruning data structure.
We first record, for reference, an earlier version of the statement that
supports batch deletions with component splits.

\begin{proposition} %
    There is a data structure that, given an undirected unweighted
    graph $G$ that is a $\phi$-expander, maintains a graph $H$ consisting of 
    expander components $\{U_i\}_{i \in [I]}$ under the following supported
    decremental operations
    \begin{enumerate}
        \item \textsc{Delete}($F$): delete a set of edges $F$ from $H$, where
            each edge counts as one operation.
        \item \textsc{Split}($U,S$): for a component $U$ in the decomposition,
            and $U \supsetneq S \neq \emptyset$ with $\vol_\beta(S) \le
            \vol_\beta(U)/2$, delete $\partial_{H} S$.
            Each edge deletion in $\partial_H S$ counts as one operation.
    \end{enumerate}
    such that
    \begin{enumerate}
        \item each $H[U_i]$ has $\phi_\beta(H[U_i]) =
            \Omega(\phi^3/\log(\vol_\beta(V)))$,
        \item the total number of edges cut,
        excluding given edge deletions by
            the data structure is at most $O(\phi \vol_\beta(V)
            \log^3(\vol_\beta(V)))$.
    \end{enumerate}
    The algorithm works against adaptive updates,
    initializes in time $O(\vol_\beta(V)\phi^{-1}\log^4\vol_\beta(V))$,
    has total update time $O(q\phi^{-6}\log^3\vol_\beta(V)
    + \vol_\beta(V)\phi^{-1}\log^5 \vol_\beta(V)+q\phi^{-2}\log^4\vol_\beta(V))$
    for $q$ operations.
    The algorithm is correct with high probability throughout all operations.
\end{proposition}

For the data structure in \Cref{prop:dec_exp_decomp},
we are using a static
expander decomposition algorithm for initialization on each new component for
restoring a full expander decomposition.
\begin{proposition}[{\cite{SaranurakW19}}] \label{prop:exp_decomp_static}
    There is an algorithm that, for an unweighted graph $G = (V,E)$ and a
    connected subgraph $H$ supported on $U \subseteq V$,
    parameters $\beta \ge
    1$ and $0<\phi\le1$,
    computes in time $O(\vol_\beta(U) \phi^{-1}\log^4\vol_\beta(U))$ a $\phi$-expander
    decomposition of $H$ and its associated sequence of cuts
    $\{(S_i,T_i)\}$ each of a component with $\vol_\beta(S_i) \le \vol_\beta(T_i)$
    satisfying $|\partial_i S_i| \le O(\phi \log \vol_\beta(V)) \cdot 
    \vol_\beta(S_i)$.
    This algorithm is correct with high probability in the size of
    the original graph $G$.
\end{proposition}
We treat this statement as a black box:
The expander partitioning algorithm of \cite{SaranurakW19} runs on the graph with $\beta$ self-loops at every vertex,
and the sequence of cuts is the one their recursion produces.

The data structure of \Cref{prop:dec_exp_decomp} differs from that of
\cite{SaranurakW19} in three ways.
First, \cite{SaranurakW19} is static:
it decomposes one fixed graph,
whereas \Cref{prop:dec_exp_decomp} maintains the decomposition under
adaptive edge deletions and only ever refines it (Item~2),
so that every component at every time is a $\phi$-expander in the sense of
Item~1.
Second, expansion is measured against the $\beta$-regularized volume of
the original graph $G$ rather than against the degrees of the current graph,
which is what the random walk arguments of \Cref{subsec:dynawalk} need
and what keeps the number of cut edges of Item~3 bounded by
$O(\phi\vol_\beta(V)\log^2\vol_\beta(V))$ over all deletions.
Third, the static algorithm is used only as a black box:
Algorithm~\ref{alg:dec_exp_decomp} calls it at initialization,
on every pruned set,
and on a piece whose pruning data structure has received
$\frac{\phi}{100}\vol_\beta(U_0)$ deletions,
while the deletions in between are handled by the deterministic expander
pruning of \Cref{lem:exp_prun},
whose analysis (\Cref{lem:prun_pot_perturb,lem:prun_expansion,lem:prun_sweep,lem:prun_ap})
is the new part of this appendix.
We pay a price in the expansion ($\Omega(\phi^3/ L)$, instead of $\Omega(\phi)$) and in the update time with an additional factor of $O(q\phi^{-6}\log^3\vol_\beta(V))$.

\subsection{Deterministic expander pruning}

\begin{lemma} \label{lem:exp_prun}
    There is a deterministic data structure that, given as input an unweighted
    $\phi$-expander $H$ (a subgraph of the original graph $G$ supported on $U_0$)
    and a parameter $\beta$, maintains $H$ and a set $U$ under edge
    deletions.
    After each edge deletion, it returns a sequence of pruned sets
    $(P_{i,j})_{j \le t_i}$ with $P_{i,j} \subseteq U_{i,j-1}$ satisfying
    \begin{enumerate}
        \item after all pruning steps, set $U_i=U_{i+1,0}$ and $H_i$ satisfies
            \[
                \phi_\beta(H_i)\ge
                \frac{\phi^3}{10^{10}\log(2+\vol_\beta(V))}.
            \]
        \item if $P_{i,j} \ne \emptyset$, then
            $\vol_\beta(P_{i,j}) \le \frac{1}{2}
            \vol_\beta(U_{i,j-1})$ and
            \begin{equation} \label{eq:prun_cut}
                |\partial_{H_{i,j-1}} P_{i,j}|
                \le\frac{\phi}{1000}\cdot
                \vol_\beta(P_{i,j}).
            \end{equation}
            Here $H_{i,j-1}$ is the graph immediately before
            pruning $P_{i,j}$.
    \end{enumerate}
    The data structure supports $O(\phi \vol_\beta(U_0))$ edge deletions in total.
    It initializes in time $O(\vol_\beta(U_0))$ and has total update time
    $O(q\phi^{-6} \log^3 \vol_\beta(G))$ for $q$ edge deletions.
\end{lemma}

For each vertex, let $\delta_v = \deg_{H_0}(v) - \deg_{H}(v)$ be the change in
the degree of $v$.
We associate each $v$ with a potential $\psi_v$.
We define the residual imbalance using the potential $\ppsi$ as follows
\begin{equation} \label{eq:res_def}
    r_v(\ppsi) = \delta_v - \frac{\phi}{4} \deg_\beta(v) - [\LL_H \ppsi]_v -
    \frac{\phi^3}{16 \cdot L} \deg_\beta(v) \psi_v.
\end{equation}

Intuitively, as in the expander pruning of \cite{SaranurakW19},
the potentials $\ppsi$ accounts for a flow problem that routes the lost degree $\delta_v$ of every vertex to vertices with spare capacity
$\frac{\phi}{4}\deg_\beta(v)$ along the edges of $H$.
The term $[\LL_H\ppsi]_v$ is the net flow out of $v$ induced by the potentials,
and the last term is a small leak at every vertex that keeps the potentials
bounded.
Since a vertex with positive residual still has unrouted demand,
its potential rises.
The vertices whose potentials reach the cap $\frac{L}{2\phi^2}$ are the
ones the pruning cuts off.

\begin{lemma}
  \label{lem:prun_pot_exist}
    For the current graph $H$ and degree difference $\ddelta$,
    there is a unique solution
    $\ppsi^*\in[0,\frac{L}{2\phi^2}]^{U}$ of the
    potential satisfying
    \begin{equation} \label{eq:prun_pot_equi}
        r_v(\ppsi^*) 
        \begin{cases}
            \le 0 & (\psi_v^* = 0), \\
            = 0 & (0<\psi_v^*<\frac{L}{2\phi^2}), \\
            \ge 0 & (\psi_v^*=\frac{L}{2\phi^2}).
        \end{cases}
    \end{equation}
    This $\ppsi^*$ is the true potential of $H$ and $\ddelta$.
\end{lemma}

\begin{proof}

The function
\[
    \frac12\sum_{uv\in E(H)}(x_u-x_v)^2
    +\frac{\phi^3}{32L}\sum_{v\in U}\deg_\beta(v)x_v^2
    -\sum_{v\in U}\left(\delta_v-\frac{\phi}{4}\deg_\beta(v)\right)x_v.
\]
is strictly convex due to the sum over $x_v^2$ terms weighted
by the positive degrees.

So it has a unique minimizer on $[0,\frac{L}{2\phi^2}]^U$.

The conditions in \eqref{eq:prun_pot_equi} are exactly the
derivative conditions of the optimum,
so the minimizer of this strictly convex function is the unique solution.
\end{proof}

\begin{algorithm2e}[t!]
\caption{Expander pruning data structure}
\label{alg:prun}
\DontPrintSemicolon
\Pro{\textsc{Initialize}}{
    $\psi_v \gets 0$ for all $v \in U_0$\;
}
\Pro{\textsc{Delete(e)}}{
    Remove $e$ from $H$ and update current $\ddelta$\;
    \AP($H,\ddelta,\ppsi,\frac{\phi}{1000}$)\; \label{line:prun_ap}

    \If{$\psi_v < \frac{L}{2\phi^2}$ for all $v \in U$}{
        Terminate\; \label{line:psi_bound}
    }
    Sweep $\psi$ in decreasing order and let $P$ be the set satisfying
    \eqref{eq:prun_cut}\;
    Prune $P$ from $U$, update $H$, and output $P$\;
    Go back to Line~\ref{line:prun_ap}\;
}
\end{algorithm2e}

\begin{algorithm2e}[t!]
\caption{$\APalgo(H,\ddelta,\ppsi,\eps)$}
\label{alg:ap}
\While{there is $v \in U$ s.t. \eqref{eq:res_ap} is false}{ \label{line:ap_while_start}
\begin{equation} \label{eq:prun_psi_update}
    \psi_v \gets \clip_{L/2\phi^2}\left( \psi_v + \frac{r_v}{\deg_H(v)
    + \frac{\phi^3}{16 \cdot L}\deg_\beta(v)} \right)
\end{equation}\;
}
\Return{$\ppsi$}\;
\end{algorithm2e}

We say that $\ppsi\in[0,\frac{L}{2\phi^2}]^U$ is a
$\eps$-approximate potential if
\begin{equation} \label{eq:res_ap}
    r_v(\ppsi)
    \begin{cases}
        \le \eps \deg_\beta(v) & (\psi_v = 0) \\
        \in [-\eps\deg_\beta(v),\eps\deg_\beta(v)] &
        (0<\psi_v<\frac{L}{2\phi^2}) \\
        \ge -\eps\deg_\beta(v) &
        (\psi_v= \frac{L}{2\phi^2})
    \end{cases}
\end{equation}

We further define the signed residual error and the total error magnitude by
\[
    g_v(\ppsi)=
    \begin{cases}
        \max\{r_v(\ppsi),0\},&\psi_v=0,\\
        r_v(\ppsi),&0<\psi_v<\frac{L}{2\phi^2},\\
        \min\{r_v(\ppsi),0\},&\psi_v=\frac{L}{2\phi^2},
    \end{cases}
    \qquad
    \mathcal V(\ppsi)=\sum_{v\in U}|g_v(\ppsi)|.
\]

The potentials computed by Algorithm~\ref{alg:ap} are only approximate.
The next lemma shows that they are exact potentials of a slightly perturbed
degree difference,
and hence close to the true potentials.
\begin{lemma} \label{lem:prun_pot_perturb}
    For the current graph $H$ and $\ddelta$, $\ppsi$ is a $\eps$-approximate
    potential if and only if there exists a vector $\xxi$ with
    $|\xi_v|\le\eps\deg_\beta(v)$
    for every $v\in U$ such that $\ppsi$ is the true potential
    (as defined at the end of the statement of \Cref{lem:prun_pot_exist})
    of $H$ and $(\ddelta+\xxi)$.
    Moreover,
    an $\eps$-approximate potential $\ppsi$ and the true potential $\ppsi^*$
    of $H$ and $\ddelta$ satisfy
    \[
        \norm{\ppsi - \ppsi^*}_\infty \le \frac{16\eps L}{\phi^3}.
    \]
\end{lemma}

\begin{proof}

For the forward implication,
let $\ppsi$ be an $\eps$-approximate potential,
and take
\[
    \xi_v=
    \begin{cases}
        -\max\{r_v(\ppsi),0\} & (\psi_v=0), \\
        -r_v(\ppsi) & (0<\psi_v<\frac{L}{2\phi^2}), \\
        -\min\{r_v(\ppsi),0\} & (\psi_v=\frac{L}{2\phi^2}).
    \end{cases}
\]
The residual of $\ppsi$ for $H$ and $\ddelta+\xxi$ is $r_v(\ppsi)+\xi_v$,
which satisfies \eqref{eq:prun_pot_equi},
and \eqref{eq:res_ap} gives $|\xi_v|\le\eps\deg_\beta(v)$.

In the reverse direction,
for $\xxi$ with $|\xi_v|\le\eps\deg_\beta(v)$ for every $v\in U$,
consider the true potential $\ppsi$ of $H$ and $(\ddelta+\xxi)$.
Since $r_v(\ppsi)+\xi_v$ satisfies \eqref{eq:prun_pot_equi},
$r_v(\ppsi)=(r_v(\ppsi)+\xi_v)-\xi_v$ lies within $\eps\deg_\beta(v)$
of the range that \eqref{eq:prun_pot_equi} allows for $\psi_v$,
which is \eqref{eq:res_ap}.

For stability, choose $v$ maximizing $\psi_v-\psi_v^*$.
If this difference is positive, then $\psi_v>0$ and
$\psi_v^*<\frac{L}{2\phi^2}$.
Thus $r_v(\ppsi)\ge-\eps\deg_\beta(v)$ and $r_v(\ppsi^*)\le0$.
The Laplacian of $\ppsi-\ppsi^*$ is nonnegative at its maximum, so
\[
    \frac{\phi^3}{16L}\deg_\beta(v)(\psi_v-\psi_v^*)
    \le r_v(\ppsi^*)-r_v(\ppsi)
    \le\eps\deg_\beta(v).
\]
The other side follows from using
$r_v(\ppsi)\le\eps\deg_\beta(v)$
and $r_v(\ppsi^*)\ge0$ at a positive maximum of $\psi_v^*-\psi_v$.
The overall bound follows from combining them.
\end{proof}

If no potential reaches the cap,
we get an expansion certificate
since all of the lost degree is routed with bounded congestion.

\begin{lemma}\label{lem:prun_expansion}
    For the current graph $H$ and degree difference $\ddelta$,
    let $\ppsi$ be a
    $\eps$-approximate potential
    with $0<\eps\le\frac{\phi}{1000}$.
    Suppose $\max_{v \in U} \psi_v < \frac{L}{2\phi^2}$.
    Then, $H$ satisfies $\phi_\beta(H) \ge \frac{\phi^3}{4L}$.
\end{lemma}

\begin{proof}

Consider some nonempty vertex subset $S$ with at most half the volume.
The given expansion conditions give
\[
    \phi\vol_\beta(S)\le|\partial_{H_0}S|
    \le|\partial_HS|+\sum_{v\in S}\delta_v.
\]

Summing the upper residual bound in \eqref{eq:res_ap} over $S$
and incorporating the max bound on $\ppsi_u$ gives
\[
    \sum_{v\in S}\delta_v
    \le\left(\frac{\phi}{4}+\eps+\frac{\phi}{32}\right)\vol_\beta(S)
        +\frac{L}{2\phi^2}|\partial_HS|
    \le\frac{\phi}{2}\vol_\beta(S)
        +\frac{L}{2\phi^2}|\partial_HS|.
\]

Adding these and canceling out the $\sum_{v \in S} \delta_v$ terms gives
\[
\phi\vol_\beta(S)
\le
\frac{\phi}{2}\vol_\beta(S)
        +\left(1+\frac{L}{2\phi^2}\right)|\partial_HS|,
\]
which together with $\frac{L}{\phi^2}\ge1$ gives
\[
    |\partial_HS|
    \ge\frac{\phi}{2+\frac{L}{\phi^2}}\vol_\beta(S)
    \ge\frac{\phi^3}{4L}\vol_\beta(S).
\]
\end{proof}

Otherwise, some potential reaches the cap,
and we get a sparse cut from a level set based on those potentials.

\begin{lemma} \label{lem:prun_sweep}
    Under the same assumptions as \Cref{lem:prun_expansion},
    suppose instead that there is a $v \in U$ with $\psi_v \ge
    \frac{L}{2\phi^2}$.
    Then, there is a threshold $p \in [\frac{L}{4\phi^2}, \frac{L}{2\phi^2}]$
    where the level set $P= \{v \in U : \psi_v \ge p \}$ satisfies
    \eqref{eq:prun_cut}.
\end{lemma}

\begin{proof}

Summing \eqref{eq:res_def} over $P_p \defeq \{v \in U : \psi_v \ge p\}$ gives
\[
    \sum_{v\in P_p}r_v(\ppsi)
    =\sum_{v\in P_p}\delta_v
        -\frac{\phi}{4}\vol_\beta(P_p)
        -\sum_{\substack{uv\in\partial_HP_p\\u\in P_p}}(\psi_u-\psi_v)
        -\frac{\phi^3}{16L}\sum_{v\in P_p}\deg_\beta(v)\psi_v,
\]
Canceling difference terms inside,
and incorporating $r_v(\ppsi)\ge-\eps\deg_\beta(v)$ from \eqref{eq:res_ap}
along with the fact that $P_p$ is an upper level set gives
\begin{equation}
  \label{eq:prun_flux}
    0\le\sum_{\substack{uv\in\partial_HP_p\\u\in P_p}}(\psi_u-\psi_v)
    \le\sum_{v\in P_p}\delta_v
        -\left(\frac{\phi}{4}-\eps\right)\vol_\beta(P_p).
\end{equation}
This rearranges to
\begin{equation}
  \label{eq:prun_level_volume}
    \vol_\beta(P_p)\le
    \frac{\sum_{v\in U}\delta_v}{\frac{\phi}{4}-\eps}.
\end{equation}

If no threshold in $[\frac{L}{4\phi^2},\frac{L}{2\phi^2}]$ gives such a cut,
then $|\partial_HP_p|>\frac{\phi}{1000}\vol_\beta(P_p)$ for every
such $p$, while \eqref{eq:prun_flux} and $\delta_v\le\deg_\beta(v)$ bound
the total potential drop across $\partial_HP_p$ by $\vol_\beta(P_p)$, so
at most $\frac{\phi}{2000}\vol_\beta(P_p)$ boundary edges
have potential drop at least $\frac{2000}{\phi}$.
So more than $\frac{\phi}{2000}\vol_\beta(P_p)$ boundary edges have
their outside endpoint in $P_{p-2000/\phi}\setminus P_p$;
as a vertex meets at most $\deg_\beta(v)$ of them, we have
\[
    \vol_\beta(P_{p-2000/\phi})
    >\left(1+\frac{\phi}{2000}\right)\vol_\beta(P_p).
\]

Iterating this $\frac{4000}{\phi}\log(2+\vol_\beta(V))$ times
starting from $p=\frac{L}{2\phi^2}$ gives
\[
    \vol_\beta(V)
    \ge\vol_\beta\left(P_{\frac{L}{2\phi^2}-\frac{8\cdot10^{6}}{\phi^2}\log(2+\vol_\beta(V))}\right)
    >\left(1+\frac{\phi}{2000}\right)^{\frac{4000}{\phi}\log(2+\vol_\beta(V))}
    \ge2+\vol_\beta(V),
\]
which gives a contradiction.
\end{proof}

Finally, we show that the local update routine $\APalgo$ computes
approximate potentials in time proportional to the number of removed edges.

\begin{lemma} \label{lem:prun_ap}
    For the current graph $H$, degree difference $\ddelta$,
    any starting
    potential $\ppsi_0\in[0,\frac{L}{2\phi^2}]^U$,
    and $0<\eps<1$, the
    while loop on Line~\ref{line:ap_while_start} of
    Algorithm~\ref{alg:ap} ($\APalgo$) terminates
    and returns an $\eps$-approximate potential $\ppsi$.

    Furthermore, if a total of $D$ edges are removed from $H$
during the execution of Algorithm~\ref{alg:prun}
(counting edge deletions and pruned cuts,
not edges in pruned interiors),
the total running time is $O\Par{\frac{DL^3}{\phi^5\eps}}$.
\end{lemma}

\begin{proof}

A vertex $v$ violates \eqref{eq:res_ap} iff
$|g_v(\ppsi)|>\eps\deg_\beta(v)$.
Let $\ppsi^{\mathrm{new}}$ be the result of updating such a
coordinate $v$ by minimizing the energy at $v$,
or equivalently, changing $\ppsi$ to $\ppsi^{\mathrm{new}}$
at only coordinate $v$ to get
\[
g_v(\ppsi^{\mathrm{new}})=0.
\]

Since clipping can only restrict the changes, we have
\[
    |\psi_v^{\mathrm{new}}-\psi_v|
    \le\frac{|g_v(\ppsi)|}
        {\deg_H(v)+\frac{\phi^3}{16L}\deg_\beta(v)}.
\]

We now bound the effect of this change on the neighbors of $v$.
The total increase of $\sum_{u\sim v}|g_u|$ is at most
$\deg_H(v)|\psi_v^{\mathrm{new}}-\psi_v|$,
so we have
\[
\begin{aligned}
    \mathcal V(\ppsi)-\mathcal V(\ppsi^{\mathrm{new}})
    &\ge |g_v(\ppsi)|
        -\deg_H(v)|\psi_v^{\mathrm{new}}-\psi_v|\\
    &\ge\frac{\frac{\phi^3}{16L}\deg_\beta(v)}
        {\deg_H(v)+\frac{\phi^3}{16L}\deg_\beta(v)}|g_v(\ppsi)|
    >\frac{\eps\phi^3}{100L}\deg_\beta(v).
\end{aligned}
\]
As $\deg_\beta(v)\ge1$,
each update decreases $\mathcal V$ by at least $\frac{\eps\phi^3}{100L}$.
As it stays non-negative,
this loop terminates under the conditions given by \eqref{eq:res_ap}.

For the total cost of $D$ deletions,
we continue with this potential.
Initially it is $0$ since $\ppsi=\ddelta=0$ and all residuals are negative.
Deleting an edge $uv$ keeps the potentials the same,
while the residuals change by
\[
    r_u\gets r_u+1+\psi_u-\psi_v,
    \qquad r_v\gets r_v+1+\psi_v-\psi_u
\]
so the change in $\mathcal{V}$ is at most
\[
    |1+\psi_u-\psi_v|+|1+\psi_v-\psi_u|
    =2\max\{1,|\psi_u-\psi_v|\}\le\frac{10L}{\phi^2}.
\]

For a pruning boundary, only the surviving endpoint needs this update:
discarding the removed coordinates decreases $\mathcal V$.
Edges internal to the pruned set have no effect on surviving residuals.
Thus the total increase is at most $\frac{10DL}{\phi^2}$.
Charging the decrease against the increases gives
\[
    \sum_{\text{coordinate updates at }v}\deg_\beta(v)
    \le\frac{1000DL^2}{\phi^5\eps}.
\]

Implementing the changing graph using adjacency lists,
while maintaining a priority queue of the potentials gives
that the cost of updating $v$ is $O(\deg_\beta(v)\log{n})$.

Since every pruned set contains a positive-potential vertex,
disjoint pruned sets charge distinct such updates.
The total work is therefore $O(\frac{DL^3}{\phi^5\eps})$.
\end{proof}

\begin{proof}[Proof of \Cref{lem:exp_prun}]

We start with $H=H_0$, $U=U_0$, and $\ppsi=\ddelta=0$.
\Cref{lem:prun_ap} shows that every call of $\APalgo$ returns an approximate potential.
If all potentials are below $\frac{L}{2\phi^2}$, then
\Cref{lem:prun_expansion} certifies the claimed expansion.
Otherwise \Cref{lem:prun_sweep} supplies a nonempty set with the required
boundary bound.

We now bound the number of cut edges.
First we show that each pruned set has at most half the volume.
Let:
\begin{itemize}
\item $S$ be the union of sets already pruned,
\item $m_{\mathrm{del}}$ count requested deletions so far,
\item $m_{\mathrm{pruned}}$ count pruning boundary edges when cut.
\end{itemize}
Summing over the pruned sets gives
\[
    m_{\mathrm{pruned}}\le\frac{\phi}{1000}\vol_\beta(S)
\]
while the total size of the pruned sets gives
$|\partial_{H_0}S|\le m_{\mathrm{del}}+m_{\mathrm{pruned}}$
and 
we also have
\[
\sum_{v\in U}\delta_v\le2m_{\mathrm{del}}+m_{\mathrm{pruned}}
\]
from counting endpoints of pruned edges.

As $m_{\mathrm{del}}\le\frac{\phi}{100}\vol_\beta(U_0)$ throughout,
whenever $\vol_\beta(S)\le\frac{1}{2}\vol_\beta(U_0)$,
the expansion of $H_0$ and the two bounds above give
\[
    \phi\vol_\beta(S)\le|\partial_{H_0}S|
    \le m_{\mathrm{del}}+m_{\mathrm{pruned}}
    \le m_{\mathrm{del}}+\frac{\phi}{1000}\vol_\beta(S),
    \quad\text{so}\quad
    \vol_\beta(S)\le\frac{2m_{\mathrm{del}}}{\phi}\le\frac{1}{50}\vol_\beta(U_0).
\]
We show that $\vol_\beta(S)\le\frac{1}{5}\vol_\beta(U_0)$ at all times.
Initially $S=\emptyset$, and $S$ only grows at prunings,
so otherwise there
is a first pruning after which $\vol_\beta(S)>\frac{1}{5}\vol_\beta(U_0)$.
Just before it, the display applies, so
$m_{\mathrm{pruned}}\le\frac{\phi}{1000}\vol_\beta(S)\le\frac{m_{\mathrm{del}}}{100}$,
and \eqref{eq:prun_level_volume} bounds the pruned set $P$ by
\[
    \vol_\beta(P)\le
    \frac{2m_{\mathrm{del}}+m_{\mathrm{pruned}}}{\frac{\phi}{4}-\frac{\phi}{1000}}
    <\frac{10m_{\mathrm{del}}}{\phi}\le\frac{1}{10}\vol_\beta(U_0).
\]
After the pruning, $\vol_\beta(S)\le\frac{1}{50}\vol_\beta(U_0)+\frac{1}{10}\vol_\beta(U_0)
<\frac{1}{5}\vol_\beta(U_0)$, a contradiction.
Hence the display holds at all times.
Every pruned set has
$\vol_\beta(P)<\frac{1}{10}\vol_\beta(U_0)$ while the remainder has at least
$\frac{4}{5}\vol_\beta(U_0)$, so every pruned set is a smaller side, and the
remainder never becomes empty.

The relaxation work is $O(m_{\mathrm{del}}L^3\phi^{-6})$ because
$D=m_{\mathrm{del}}+m_{\mathrm{pruned}}\le2m_{\mathrm{del}}$.
Extracting vertices from a max-heap given by the adjacency list
ensures that the sweep and interior reporting cost $O(\vol_\beta(P)\log n)$,
so summing gives $O(m_{\mathrm{del}}\phi^{-1}\log n)$, which is
absorbed in the relaxation bound.
The choice of $L=10^{9}\log(2+\vol_\beta(V))$ gives
the stated update bound $O(m_{\mathrm{del}}\phi^{-6}\log^3(2+\vol_\beta(V)))$
and an expansion guarantee of
\[
\frac{\phi^3}{4L}=\frac{\phi^3}{4\cdot10^{9}\log(2+\vol_\beta(V))}
\ge\frac{\phi^3}{10^{10}\log(2+\vol_\beta(V))}.
\]
\end{proof}

\subsection{Expander decomposition by pruning}

Repeatedly calling the expander pruning data structure of \Cref{lem:exp_prun}
leads to the full decremental expander decomposition algorithm.
Its pseudocode is below in Algorithm~\ref{alg:dec_exp_decomp}.

\begin{algorithm2e}[t!]
\caption{Decremental expander decomposition}
\label{alg:dec_exp_decomp}
\DontPrintSemicolon
\Pro{\textsc{Initialize}}{
    Compute static $\phi$-expander decomposition $\{U_i\}_i$ using
    \Cref{prop:exp_decomp_static} and delete the crossing edges from
    $H$\;
    For each non-singleton $U_i$, initialize a pruning data structure from
    \Cref{lem:exp_prun}\;
}
\Pro{\textsc{Delete($e$)}}{
    Let $U$ be the component of $H$ that has $e$\;
    \If{the pruning data structure of $U$ has received at least
    $\frac{\phi}{100}\vol_\beta(U_0)$ deletions, where $U_0$ is the set it was
    initialized on}{
        Discard this pruning data structure and delete $e$ from $H$\;
        Compute static $\phi$-expander decomposition on each component of $H[U]$
        using \Cref{prop:exp_decomp_static}, delete the crossing
        edges, and include each resulting component in the decomposition\;
        For each new non-singleton component, initialize a pruning
        data structure\;
    }
    \Else{
        Delete $e$ from $H[U]$ by the pruning data structure\;
        Let $U'$ be the remaining set, which keeps its pruning data
        structure, and let $\{P_j\}$ be the returned pruned
        disjoint vertex sets\;
        For each non-singleton $P_j$, compute a static
        $\phi$-expander decomposition of $H[P_j]$ using
        \Cref{prop:exp_decomp_static}, delete the crossing edges, and
        initialize a pruning data structure on each resulting
        non-singleton component\;
    }
}
\end{algorithm2e}

\begin{proof} [Proof of \Cref{prop:dec_exp_decomp}]
We follow the notation of Algorithm~\ref{alg:dec_exp_decomp}:
the vertex sets containing the pruning data structures and
final singletons are pieces, and the crossing edges that get deleted are internal cuts.

We first check that after every call,
the pieces are exactly the connected components of $H$,
and that every non-singleton piece is a pruning structure that has
received at most $\frac{\phi}{100}$ times its volume in deletions.
The pieces start as the components of an expander partition.
A call of \textsc{Delete}($e$) with $e$ in the component $U$ can go to one of
the two branches:
in the first case, fresh $\phi$-expanders replace $U$;
in the second case, the deletion count stays within the budget of
$\frac{\phi}{100}\vol_\beta(U_0)$ set in the proof of \Cref{lem:exp_prun}.
The pruned pieces are then replaced by static decompositions,
and also satisfy the guarantees of the initialization.

We now turn to the main guarantees.
For the expansion bound (Item~1), a remainder has
\[
    \phi_\beta(H[U_i])\ge\frac{\phi^3}{10^{10}\log(2+\vol_\beta(V))}
\]
by \Cref{lem:exp_prun},
and a fresh piece has $\phi_\beta(H[U_i])\ge\phi$,
which is at least this bound.
Also, the decremental property of $H$ gives the refinement property (Item~2).

It remains to bound the number of internal cut edges (Item~3): the crossing edges deleted after each call of
\Cref{prop:exp_decomp_static} and the boundaries of pruned sets.
Every cut separates a current component $W$ of $H$ into a charged side $S$ and
$W\setminus S$ with $\vol_\beta(S)\le\frac12\vol_\beta(W)$:
the cuts $(S_i,T_i)$ of \Cref{prop:exp_decomp_static} have
$\vol_\beta(S_i)\le\vol_\beta(T_i)$, and a pruned set has
$\vol_\beta(P)\le\frac12\vol_\beta(U)$ by \Cref{lem:exp_prun}.
The number of edges of the cut is $O(\phi\log\vol_\beta(V))\vol_\beta(S_i)$
in the first case and $\frac{\phi}{1000}\vol_\beta(P)$ in the second, so it
is $O(\phi\log(2+\vol_\beta(V)))\vol_\beta(S)$ in both cases.
A vertex $v$ lies in the charged side at most $\log_2\vol_\beta(V)$ times
because the volume of its component at least halves each time, which sums to the desired bound.

We now bound the running time.
One pruning data structure receives each requested deletion, and the
data structures live on disjoint pieces, so by \Cref{lem:exp_prun} their
total update time is $O(q\phi^{-6}\log^3\vol_\beta(V))$.
The algorithm calls \Cref{prop:exp_decomp_static} on $G$ at initialization,
on each non-singleton pruned set,
and on each component of a piece in the first branch.
Since pruned sets are charged, their total volume is at most
$\vol_\beta(V)\log_2\vol_\beta(V)$.
A piece $U\subseteq U_0$ enters the first branch only after its data
structure received at least $\frac{\phi}{100}\vol_\beta(U_0)$ deletions,
so the total volume of these pieces is at most $\frac{100q}{\phi}$
and the total volume of inputs to reinitializations
(\Cref{prop:exp_decomp_static}) is at most $O(\vol_\beta(V)\log\vol_\beta(V)+q\phi^{-1})$.
Incorporating the costs of low-level operations gives the total.

Finally, the only randomized steps above are the static expander decomposition calls in \Cref{prop:exp_decomp_static}.
The number of calls is at most $n + 2q$:
each prune increases the number of components,
and a piece entering the first branch has at most two components after
deleting $e$.
So the overall success probability follows from each of them holding with high probability.
\end{proof}

%% file: ref.bib
@inproceedings{AlevALG18,
  author       = {Alev, Vedat Levi and
                  Anari, Nima and
                  Lau, Lap Chi and
                  Oveis Gharan, Shayan},
  title        = {Graph Clustering using Effective Resistance},
  booktitle    = {9th Innovations in Theoretical Computer Science Conference, {ITCS}
                  2018},
  series       = {LIPIcs},
  volume       = {94},
  pages        = {41:1--41:16},
  publisher    = {Schloss Dagstuhl - Leibniz-Zentrum f{\"{u}}r Informatik},
  year         = {2018}
}

@inproceedings{BansalJM23,
  author       = {Nikhil Bansal and
                  Haotian Jiang and
                  Raghu Meka},
  title        = {Resolving Matrix Spencer Conjecture Up to Poly-logarithmic Rank},
  booktitle    = {Proceedings of the 55th Annual {ACM} Symposium on Theory of Computing,
                  {STOC} 2023},
  pages        = {1814--1819},
  publisher    = {{ACM}},
  year         = {2023}
}

@inproceedings{JambulapatiS21,
  author       = {Arun Jambulapati and
                  Aaron Sidford},
  title        = {Ultrasparse Ultrasparsifiers and Faster Laplacian System Solvers},
  booktitle    = {Proceedings of the 2021 {ACM-SIAM} Symposium on Discrete Algorithms,
                  {SODA} 2021},
  pages        = {540--559},
  publisher    = {{SIAM}},
  year         = {2021}
}

@inproceedings{PengS22,
  author       = {Richard Peng and
                  Zhuoqing Song},
  title        = {Sparsified block elimination for directed laplacians},
  booktitle    = {{STOC} '22: 54th Annual {ACM} {SIGACT} Symposium on Theory of Computing},
  pages        = {557--567},
  publisher    = {{ACM}},
  year         = {2022}
}

@article{ReisR23,
  title={Vector balancing in Lebesgue spaces},
  author={Reis, Victor and Rothvoss, Thomas},
  journal={Random Structures \& Algorithms},
  volume={62},
  number={3},
  pages={667--688},
  year={2023},
  publisher={Wiley Online Library}
}

@article{Tropp15,
  author       = {Joel A. Tropp},
  title        = {An Introduction to Matrix Concentration Inequalities},
  journal      = {Found. Trends Mach. Learn.},
  volume       = {8},
  number       = {1-2},
  pages        = {1--230},
  year         = {2015}
}

@book{Vershynin18,
    title = {High-Dimensional Probability: An Introduction with Applications in Data Science},
    author = {Roman Vershynin},
    publisher = {Cambridge University Press},
    year = {2018}
}

@inproceedings{CohenKPPRSV17,
  title={Almost-linear-time algorithms for markov chains and new spectral primitives for directed graphs},
  author={Cohen, Michael B and Kelner, Jonathan and Peebles, John and Peng, Richard and Rao, Anup B and Sidford, Aaron and Vladu, Adrian},
  booktitle={Proceedings of the 49th Annual ACM SIGACT Symposium on Theory of Computing},
  pages={410--419},
  year={2017}
}

@inproceedings{CohenKPPSV16,
  title={Faster algorithms for computing the stationary distribution, simulating random walks, and more},
  author={Cohen, Michael B and Kelner, Jonathan and Peebles, John and Peng, Richard and Sidford, Aaron and Vladu, Adrian},
  booktitle={2016 IEEE 57th Annual Symposium on Foundations of Computer Science (FOCS)},
  pages={583--592},
  year={2016},
  organization={IEEE}
}

@INPROCEEDINGS{ChuGPSSW18,
  author={Chu, Timothy and Gao, Yu and Peng, Richard and Sachdeva, Sushant and Sawlani, Saurabh and Wang, Junxing},
  booktitle={2018 IEEE 59th Annual Symposium on Foundations of Computer Science (FOCS)}, 
  title={Graph Sparsification, Spectral Sketches, and Faster Resistance Computation, via Short Cycle Decompositions}, 
  year={2018},
  volume={},
  number={},
  pages={361-372},
  doi={10.1109/FOCS.2018.00042}
}

@inproceedings{LiuSY19,
  title={Short cycles via low-diameter decompositions},
  author={Liu, Yang P and Sachdeva, Sushant and Yu, Zejun},
  booktitle={Proceedings of the Thirtieth Annual ACM-SIAM Symposium on Discrete Algorithms},
  pages={2602--2615},
  year={2019},
  organization={SIAM}
}

@inproceedings{ParterY19,
  title={Optimal short cycle decomposition in almost linear time},
  author={Parter, Merav and Yogev, Eylon},
  booktitle={46th International Colloquium on Automata, Languages, and Programming (ICALP 2019)},
  year={2019},
  organization={Schloss Dagstuhl-Leibniz-Zentrum fuer Informatik}
}

@inproceedings{SpielmanT04,
    author = {Spielman, Daniel A. and Teng, Shang-Hua},
    title = {Nearly-Linear Time Algorithms for Graph Partitioning, Graph Sparsification, and Solving Linear Systems},
    year = {2004},
    isbn = {1581138520},
    publisher = {Association for Computing Machinery},
    url = {https://doi.org/10.1145/1007352.1007372},
    doi = {10.1145/1007352.1007372},
    booktitle = {Proceedings of the Thirty-Sixth Annual ACM Symposium on Theory of Computing},
    pages = {81–90},
    numpages = {10},
    series = {STOC '04}
}

@article{SpielmanS08,
    author = {Spielman, Daniel and Srivastava, Nikhil},
    title = {Graph Sparsification by Effective Resistances},
    journal = {SIAM Journal on Computing},
    volume = {40},
    number = {6},
    pages = {1913-1926},
    year = {2011},
    doi = {10.1137/080734029},
    url = {http://arxiv.org/abs/0803.0929}
}

@inproceedings{AhmadinejadKMPS20,
	author       = {AmirMahdi Ahmadinejad and
	Jonathan A. Kelner and
	Jack Murtagh and
	John Peebles and
	Aaron Sidford and
	Salil P. Vadhan},
	title        = {High-precision Estimation of Random Walks in Small Space},
	booktitle    = {61st {IEEE} Annual Symposium on Foundations of Computer Science, {FOCS}},
	pages        = {1295--1306},
	publisher    = {{IEEE}},
	year         = {2020}
}

@inbook{AhmadinejadJSS19,
    author = {AmirMahdi Ahmadinejad and Arun Jambulapati and Amin Saberi and Aaron Sidford},
    title = {Perron-Frobenius Theory in Nearly Linear Time: Positive Eigenvectors, M-matrices, Graph Kernels, and Other Applications},
    booktitle = {Proceedings of the 2019 Annual ACM-SIAM Symposium on Discrete Algorithms (SODA)},
    chapter = {},
    year = {2019},
    pages = {1387-1404},
    doi = {10.1137/1.9781611975482.85},
    URL = {https://epubs.siam.org/doi/abs/10.1137/1.9781611975482.85}
}

@inproceedings{AhmadinejadPPSV23,
	author       = {AmirMahdi Ahmadinejad and
	John Peebles and
	Edward Pyne and
	Aaron Sidford and
	Salil P. Vadhan},
	title        = {Singular Value Approximation and Sparsifying Random Walks on Directed
	Graphs},
	booktitle    = {64th {IEEE} Annual Symposium on Foundations of Computer Science, {FOCS} 2023},
	pages        = {846--854},
	publisher    = {{IEEE}},
	year         = {2023}
}

@inproceedings{LeeS17,
  title={An sdp-based algorithm for linear-sized spectral sparsification},
  author={Lee, Yin Tat and Sun, He},
  booktitle={Proceedings of the 49th annual acm sigact symposium on theory of computing},
  pages={678--687},
  year={2017},
}

@article{LeeS18,
  title={Constructing linear-sized spectral sparsification in almost-linear time},
  author={Lee, Yin Tat and Sun, He},
  journal={SIAM Journal on Computing},
  volume={47},
  number={6},
  pages={2315--2336},
  year={2018},
  publisher={SIAM}
}

@inbook{JambulapatiRT23,
author = {Arun Jambulapati and Victor Reis and Kevin Tian},
title = {Linear-Sized Sparsifiers via Near-Linear Time Discrepancy Theory},
booktitle = {Proceedings of the 2024 Annual ACM-SIAM Symposium on Discrete Algorithms (SODA)},
chapter = {},
pages = {5169-5208},
year = {2024},
doi = {10.1137/1.9781611977912.186},
URL = {https://epubs.siam.org/doi/abs/10.1137/1.9781611977912.186}
}

@InProceedings{SachdevaTZ24,
  author =	{Sachdeva, Sushant and Thudi, Anvith and Zhao, Yibin},
  title =	{{Better Sparsifiers for Directed Eulerian Graphs}},
  booktitle =	{51st International Colloquium on Automata, Languages, and Programming (ICALP 2024)},
  pages =	{119:1--119:20},
  series =	{Leibniz International Proceedings in Informatics (LIPIcs)},
  ISBN =	{978-3-95977-322-5},
  ISSN =	{1868-8969},
  year =	{2024},
  volume =	{297},
  editor =	{Bringmann, Karl and Grohe, Martin and Puppis, Gabriele and Svensson, Ola},
  publisher =	{Schloss Dagstuhl -- Leibniz-Zentrum f{\"u}r Informatik},
  address =	{Dagstuhl, Germany},
  URL =		{https://drops.dagstuhl.de/entities/document/10.4230/LIPIcs.ICALP.2024.119},
  URN =		{urn:nbn:de:0030-drops-202628},
  doi =		{10.4230/LIPIcs.ICALP.2024.119}
}

@inproceedings{SaranurakW19,
  author       = {Thatchaphol Saranurak and
                  Di Wang},
  editor       = {Timothy M. Chan},
  title        = {Expander Decomposition and Pruning: Faster, Stronger, and Simpler},
  booktitle    = {Proceedings of the Thirtieth Annual {ACM-SIAM} Symposium on Discrete
                  Algorithms, {SODA} 2019},
  pages        = {2616--2635},
  publisher    = {{SIAM}},
  year         = {2019}
}

@inbook{LauWZ24,
author = {Lap Chi Lau and Robert Wang and Hong Zhou},
title = {Spectral Sparsification by Deterministic Discrepancy Walk},
booktitle = {2025 Symposium on Simplicity in Algorithms (SOSA)},
chapter = {},
pages = {315-340},
year = {2025},
doi = {10.1137/1.9781611978315.24},
URL = {https://epubs.siam.org/doi/abs/10.1137/1.9781611978315.24}
}

@INPROCEEDINGS{MurtaghRSV17,
  author={Murtagh, Jack and Reingold, Omer and Sidford, Aaron and Vadhan, Salil},
  booktitle={2017 IEEE 58th Annual Symposium on Foundations of Computer Science (FOCS)}, 
  title={Derandomization Beyond Connectivity: Undirected Laplacian Systems in Nearly Logarithmic Space}, 
  year={2017},
  volume={},
  number={},
  pages={801-812},
  doi={10.1109/FOCS.2017.79}}

@article{BatsonSS09,
  author       = {Joshua D. Batson and
                  Daniel A. Spielman and
                  Nikhil Srivastava},
  title        = {Twice-Ramanujan Sparsifiers},
  journal      = {{SIAM} J. Comput.},
  volume       = {41},
  number       = {6},
  pages        = {1704--1721},
  year         = {2012}
}

@InProceedings{BernsteinvdBPGNSSS22,
  author =	{Bernstein, Aaron and van den Brand, Jan and Probst Gutenberg, Maximilian and Nanongkai, Danupon and Saranurak, Thatchaphol and Sidford, Aaron and Sun, He},
  title =	{{Fully-Dynamic Graph Sparsifiers Against an Adaptive Adversary}},
  booktitle =	{49th International Colloquium on Automata, Languages, and Programming (ICALP 2022)},
  pages =	{20:1--20:20},
  series =	{Leibniz International Proceedings in Informatics (LIPIcs)},
  ISBN =	{978-3-95977-235-8},
  ISSN =	{1868-8969},
  year =	{2022},
  volume =	{229},
  editor =	{Boja\'{n}czyk, Miko{\l}aj and Merelli, Emanuela and Woodruff, David P.},
  publisher =	{Schloss Dagstuhl -- Leibniz-Zentrum f{\"u}r Informatik},
  address =	{Dagstuhl, Germany},
  URL =		{https://drops.dagstuhl.de/entities/document/10.4230/LIPIcs.ICALP.2022.20},
  URN =		{urn:nbn:de:0030-drops-163611},
  doi =		{10.4230/LIPIcs.ICALP.2022.20}
}

@inbook{JambulapatiSSTZ25,
author = {Arun Jambulapati and Sushant Sachdeva and Aaron Sidford and Kevin Tian and Yibin Zhao},
title = {Eulerian Graph Sparsification by Effective Resistance Decomposition},
booktitle = {Proceedings of the 2025 Annual ACM-SIAM Symposium on Discrete Algorithms (SODA)},
year = {2025},
chapter = {},
pages = {1607-1650},
doi = {10.1137/1.9781611978322.50},
URL = {https://epubs.siam.org/doi/abs/10.1137/1.9781611978322.50}
}

@inproceedings{CohenKKPPRSV18,
  title={Solving directed Laplacian systems in nearly-linear time through sparse LU factorizations},
  author={Cohen, Michael B and Kelner, Jonathan and Kyng, Rasmus and Peebles, John and Peng, Richard and Rao, Anup B and Sidford, Aaron},
  booktitle={2018 IEEE 59th Annual Symposium on Foundations of Computer Science (FOCS)},
  pages={898--909},
  year={2018},
  organization={IEEE}
}

@INPROCEEDINGS{KyngSPG22,
  author={Kyng, Rasmus and Meierhans, Simon and Probst Gutenberg, Maximilian},
  booktitle={2022 IEEE 63rd Annual Symposium on Foundations of Computer Science (FOCS)},
  title={Derandomizing Directed Random Walks in Almost-Linear Time},
  year={2022},
  volume={},
  number={},
  pages={407-418},
  doi={10.1109/FOCS54457.2022.00046}
}

@InProceedings{Zhao26,
  author =	{Zhao, Yibin},
  title =	{{Fully Dynamic Spectral and Cut Sparsifiers for Directed Graphs}},
  booktitle =	{53rd International Colloquium on Automata, Languages, and Programming (ICALP 2026)},
  pages =	{157:1--157:24},
  series =	{Leibniz International Proceedings in Informatics (LIPIcs)},
  ISBN =	{978-3-95977-428-4},
  ISSN =	{1868-8969},
  year =	{2026},
  volume =	{374},
  editor =	{Bhattacharya, Sayan and Nanongkai, Danupon and Benedikt, Michael and Puppis, Gabriele},
  publisher =	{Schloss Dagstuhl -- Leibniz-Zentrum f{\"u}r Informatik},
  address =	{Dagstuhl, Germany},
  URL =		{https://drops.dagstuhl.de/entities/document/10.4230/LIPIcs.ICALP.2026.157},
  URN =		{urn:nbn:de:0030-drops-265468},
  doi =		{10.4230/LIPIcs.ICALP.2026.157}
}

@inproceedings{ZhangLG16,
author = {Zhang, Hongyang and Lofgren, Peter and Goel, Ashish},
title = {Approximate Personalized PageRank on Dynamic Graphs},
year = {2016},
isbn = {9781450342322},
publisher = {Association for Computing Machinery},
address = {New York, NY, USA},
url = {https://doi.org/10.1145/2939672.2939804},
doi = {10.1145/2939672.2939804},
booktitle = {Proceedings of the 22nd ACM SIGKDD International Conference on Knowledge Discovery and Data Mining},
pages = {1315–1324},
numpages = {10},
location = {San Francisco, California, USA},
series = {KDD '16}
}

@misc{AkbasS26,
  author        = {Emrullah Akbas and Suvrit Sra},
  title         = {A Proof of the Matrix Spencer Conjecture},
  year          = {2026},
  eprint        = {2608.28816},
  archiveprefix = {arXiv},
  primaryclass  = {math.FA},
  url           = {https://arxiv.org/abs/2608.28816},
  note          = {arXiv:2608.28816, submitted August 28, 2026}
}

@inproceedings{AndersenCL06,
  author    = {Reid Andersen and Fan Chung and Kevin Lang},
  title     = {Local Graph Partitioning using {PageRank} Vectors},
  booktitle = {47th Annual IEEE Symposium on Foundations of Computer Science (FOCS 2006)},
  pages     = {475--486},
  year      = {2006},
  publisher = {IEEE Computer Society},
  doi       = {10.1109/FOCS.2006.44}
}

@article{SpielmanT11,
  author  = {Daniel A. Spielman and Shang-Hua Teng},
  title   = {Spectral Sparsification of Graphs},
  journal = {SIAM Journal on Computing},
  volume  = {40},
  number  = {4},
  pages   = {981--1025},
  year    = {2011},
  doi     = {10.1137/08074489X}
}
